\documentclass[12pt]{article}
\usepackage[margin=2.5cm]{geometry}
\usepackage{amsmath,amssymb,amsthm,bm,mathtools,graphicx,dsfont}
\usepackage[numbers,sort&compress]{natbib}
\usepackage{authblk}
\usepackage{hyperref}

\hypersetup{hidelinks,pdftitle={Finite-mode approximation of the regional quantum Fisher information in the Rindler wedge},pdfauthor={Leonardo A. M. Souza}}

\newtheorem{theorem}{Theorem}
\newtheorem{proposition}[theorem]{Proposition}
\newtheorem{lemma}[theorem]{Lemma}
\newtheorem{corollary}[theorem]{Corollary}
\theoremstyle{remark}
\newtheorem{remark}[theorem]{Remark}

\newcommand{\M}{\mathcal{M}}
\newcommand{\N}{\mathcal{N}}
\newcommand{\R}{\mathcal{R}}
\newcommand{\Hone}{\mathcal{H}_1}
\newcommand{\HW}{H_{W}}
\newcommand{\FQ}{F^{\mathrm{SLD}}}
\newcommand{\re}{\operatorname{Re}}
\newcommand{\im}{\operatorname{Im}}

\title{Finite-mode approximation of the regional quantum Fisher information in the Rindler wedge}
\author[1,2]{Leonardo A. M. Souza\thanks{leonardoamsouza@ufv.br}}
\affil[1]{Universidade Federal de Vi\c{c}osa, Campus Florestal, LMG 818 Km6 S/N, Florestal, 35690-000, Minas Gerais, Brazil}
\affil[2]{Dipartimento di Ingegneria, Universit\`a degli Studi di Palermo, Viale delle Scienze, 90128 Palermo, Italy}
\date{}

\begin{document}

\maketitle

\begin{abstract}
How many field modes does an observer confined to a spacetime region need in order to reach the ultimate precision allowed by quantum field theory? Precision limits in relativistic quantum metrology are usually computed for one or a few modes, while the relevant benchmark is the regional quantum Fisher information, recently defined on the local algebra of the region, which is of type III and is not generated by any finite set of modes. We answer this question for a local squeezing of the vacuum of the free massive scalar field in the Rindler wedge. We show that the regional quantum Fisher information and that of every finite-mode subalgebra of the wedge containing the excitation are given by the same explicit functional, evaluated on a continuous and on a discrete probability measure, respectively. For modes built from bands of boost frequency the information loss becomes a Jensen gap, and bands adapted to the purity of the modes yield nested hierarchies with $N$ modes whose error decreases as $1/N^{2}$, an order that cannot be improved for this construction. A single mode already recovers more than $8/9$ of the regional value, and the better of homodyne and heterodyne detection of this mode, which is its optimal general-dyne measurement, recovers more than $1/(2\sqrt{2} - 1)\approx0.55$, both constants being sharp. For a uniformly accelerated observer, all errors are controlled by the Unruh temperature.
\end{abstract}

\section{Introduction}
\label{sec:intro}

Estimation theory is concerned with the best possible inference of an unknown parameter from the outcomes of measurements on a physical system. Its quantum version was developed in the 1970s by Helstrom and Holevo \cite{Helstrom1976,Holevo2011}, who identified the quantum Fisher information as the central quantity. It quantifies how sensitive the state of the system is to small changes of the parameter and, through the quantum Cram\'er-Rao bound, provides a lower bound on the variance of any locally unbiased estimator. The geometric meaning of this quantity, as a measure of the distinguishability of neighboring states, was later clarified by Braunstein and Caves \cite{BraunsteinCaves1994}, and it became the basis of quantum metrology, whose goal is to identify the states and measurements that exploit quantum features, such as squeezing and entanglement, to improve the precision of a measurement \cite{Giovannetti2006,Paris2009,Giovannetti2011}. For continuous-variable systems, Gaussian states play a central role. Their quantum Fisher information can be written in terms of first and second moments \cite{Monras2013,Banchi2015}, which allowed the analysis of multimode probes \cite{Pinel2012,Safranek2015} and the systematic study of the estimation of squeezing parameters with Gaussian states \cite{Rigovacca2017,Souza2024}.

In parallel, the interplay between quantum information and relativity gave rise to the field of relativistic quantum information. Early works showed that the entanglement and the fidelity of quantum protocols depend on the motion of the observers, as a consequence of the Unruh effect \cite{Unruh1976,Crispino2008}, with teleportation \cite{AlsingMilburn2003} and entanglement in non-inertial frames \cite{FuentesSchullerMann2005} as paradigmatic examples. The tools of quantum metrology were soon applied in this context, for instance to the optimal estimation of the Unruh temperature \cite{Aspachs2010} and, more generally, to the estimation of parameters encoded in relativistic quantum fields \cite{Ahmadi2014PRD,Ahmadi2014}. In these works, as in most of relativistic quantum metrology, the field is described through one or a few modes, often global or cavity modes, and precision limits are obtained from the quantum Fisher information of the corresponding finite-mode Gaussian state. This description is natural when the modes are prepared and read out by a suitable apparatus. It does not, however, answer by itself a more basic question, namely which precision is available to an observer who has access only to the observables of a given spacetime region.

This question belongs naturally to algebraic quantum field theory, in which the observables of a region generate a von Neumann algebra \cite{HaagKastler1964,Haag1996}. For the regions of physical interest these algebras are of type III, so that they are not generated by finitely many modes and their states admit no intrinsic description by density operators \cite{Yngvason2005,Witten2018}. In recent years, modular theory has made it possible to compute information-theoretic quantities directly at the level of such algebras. Entanglement measures in quantum field theory have been studied systematically \cite{HollandsSanders2018,Witten2018}, and the vacuum relative entropy of coherent excitations has been computed in terms of standard subspaces \cite{Longo2019,CiolliLongoRuzzi2020}. At the same time, a framework for local measurements of quantum fields has been developed by Fewster and Verch \cite{FewsterVerch2020}. Building on these developments, Fr\"ob and Much recently defined the quantum Fisher information of a region through Uhlmann's fidelity on the local algebra, and showed that it coincides with the best signal-to-noise ratio attainable with observables of the region \cite{FrobMuch2026}. For coherent excitations of the free scalar field in the Rindler wedge they obtained the closed form $4\|\tanh(\pi K)h\|^{2}$, where $K$ is the boost generator and $h$ the smearing function of the excitation. They also pointed out that the quantum Fisher information of a few global modes is in general neither an upper nor a lower bound for the regional value, because the algebra generated by such modes is not contained in the regional algebra. The present work relies on this framework and, in particular, on the modular formula for the regional quantum Fisher information established in Ref. \cite{FrobMuch2026}, whose hypotheses we check for the family of states considered here.

The observation of Fr\"ob and Much leaves open whether finite-mode descriptions can be recovered as controlled approximations of the regional benchmark. It is worth noting that the question becomes meaningful once the mode algebras are chosen inside the regional algebra, since monotonicity of the fidelity then turns their quantum Fisher information into a lower bound. The question becomes quantitative only if the distance to the regional value can be estimated. A natural test case is an excitation whose information is carried by the covariance of the field rather than by its mean, as in the case of squeezing, which is beyond the coherent case treated in Ref. \cite{FrobMuch2026}. Locally squeezed states of free fields have recently been studied from the point of view of relative entropy \cite{Guimaraes2025,Cadamuro2025}, and measurements of smeared fields admit a local operational description \cite{FewsterVerch2020,MandryschNavascues2025}. To our knowledge, however, the regional quantum Fisher information of such excitations and its relation to finite-mode subalgebras of the local algebra have not been analyzed.

The physical origin of the difficulty can be anticipated with the Unruh effect \cite{Unruh1976,Crispino2008}. For a uniformly accelerated observer, whose causal domain is the Rindler wedge, the vacuum behaves as a thermal bath at a temperature proportional to the acceleration. Field modes whose frequency is low compared with this temperature are strongly populated and therefore highly mixed, while modes of high frequency are almost unoccupied and close to pure. The band-mode approximations studied below group frequencies with different degrees of mixedness, and part of the information about a parameter can be lost in this coarse graining. The question is how much is lost, and how fast the loss decreases as the grouping is refined.

\begin{figure*}[h]
\centering
\includegraphics[width=\textwidth]{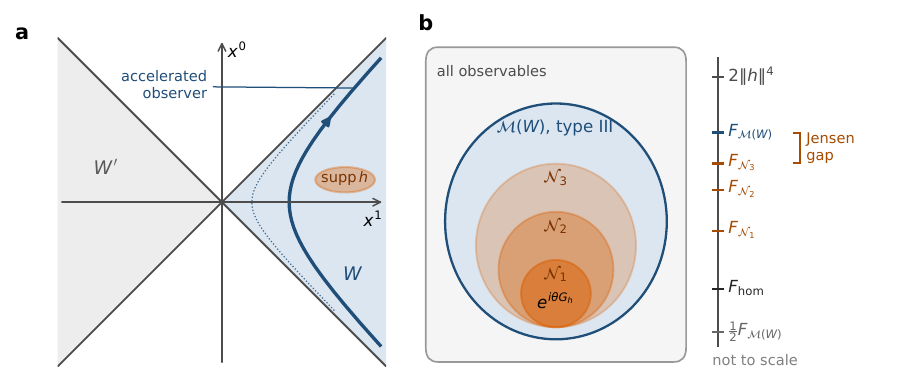}
\caption{Schematic representation of the problem. (a) Spacetime picture. The right Rindler wedge $W$ (shaded) is the causal domain of a uniformly accelerated observer, whose worldline is an orbit of the boosts (solid curve, a second orbit is dotted). The excitation is generated by a field smeared with a test function $h$, whose support $\operatorname{supp}h$ (ellipse) lies inside $W$, so that $G_h$ is affiliated with the wedge algebra and the encoding unitaries $e^{i\theta G_h}$ belong to $\mathcal M(W)$. (b) Inclusions of algebras and ordering of the corresponding quantum Fisher information, denoted $F$ in the figure. The wedge algebra $\M(W)$ is a type III factor and is contained in the algebra of all observables, whose quantum Fisher information is $2\|h\|^{4}$. The nested type I subalgebras $\N_1\subset\N_2\subset\N_3\subset\cdots$ built from bands of boost frequency, such as those of Corollary \ref{cor:nested} and Theorem \ref{thm:purity}, all contain the encoding unitaries $e^{i\theta G_h}$, and their quantum Fisher information increases towards the regional value $\FQ_{\M(W)}$, with a Jensen gap at most of order $N^{-2}$ for $N$ purity-adapted modes. The optimal single-field homodyne measurement lies between $\tfrac12\FQ_{\M(W)}$ and the value of $\N_1$. The vertical axis is not to scale.}
\label{fig:schematic}
\end{figure*}

To answer these questions quantitatively, we need a family of states for which the regional quantum Fisher information can be computed explicitly and compared with that of finite sets of modes. In this work we consider the family generated by $G_h=\tfrac12{:}\phi(h)^{2}{:}$, the normally ordered square of a field smeared with a function $h$ localized in the wedge, which describes a local squeezing of the vacuum. Our first result is that the regional quantum Fisher information can be written as $2\|h\|^{4}\iint g\,dp_h\,dp_h$, where $g$ is an explicit function of two variables and $p_h$ is a probability measure on the unit interval that describes how the excitation is distributed over boost frequencies. We then show that the quantum Fisher information of every finite set of modes localized in the wedge, provided that the modes contain the excitation, has exactly the same form, with $p_h$ replaced by a finite sum of point masses. In the language of the previous paragraph, the local algebra resolves the whole distribution of frequencies, while a finite set of modes sees only a finite number of averaged values. When the modes are built from bands of boost frequency, these point masses sit at the conditional means of $p_h$ on the bands, and the information lost in the grouping is a Jensen gap. The setting and the structure of the problem are illustrated in Fig. \ref{fig:schematic}.

This common structure turns the comparison between the local algebra and its finite-mode subalgebras into a comparison between two probability measures, and it leads to three main consequences. First, the regional value can be approached by finite sets of modes at an explicit rate. Grouping boost frequencies into bands defines nested families of subalgebras whose information loss is bounded in terms of the width of the bands. With bands adapted to the purity of the modes, the error decreases as $1/N^{2}$ for $N$ modes, uniformly in $h$ for the relative error, and we show that this order cannot be improved for this construction. Second, very few modes are already sufficient for most of the information. The one-mode subalgebra generated by $h$ and its partner in the wedge is the best one-mode Weyl subalgebra containing the excitation, and it recovers more than $8/9$ of the regional value for every $h$, a sharp constant. Third, a large part of this information is accessible with elementary Gaussian measurements. A sharp measurement of a single local field, that is, a homodyne measurement of one local mode, always recovers more than one half of the regional value. Heterodyne detection does better when the mode is strongly mixed, and the better of the two, which is the optimal general-dyne measurement of the mode, always recovers more than $1/(2\sqrt2-1)\approx0.547$ of the regional value, again a sharp constant. These results also have a direct thermal interpretation, since for a uniformly accelerated observer the width of the bands is measured in units of the Unruh temperature.

The paper is organized as follows. In Sec. \ref{sec:overview} we give an overview of the tools used in this work and of how they fit together. In Sec. \ref{sec:preliminaries} we review the basic notions of quantum parameter estimation and of local algebras in quantum field theory, and we formulate the problem addressed in this work. In Sec. \ref{sec:framework} we describe the setting, namely the free scalar field in the Rindler wedge, the regional quantum Fisher information, and the finite-mode subalgebras that will be compared with it. In Sec. \ref{sec:results} we state the main results, and in Sec. \ref{sec:interpretation} we discuss their physical interpretation in terms of the Unruh temperature. In Sec. \ref{sec:gaussian} we relate the results to Gaussian measurements. In Sec. \ref{sec:discussion} we discuss the mechanism behind the convergence, compare our results with the literature, and list the limitations of the present analysis. Our conclusions are presented in Sec. \ref{sec:conclusion}. For the sake of readability, all proofs are collected in the appendices. Throughout this manuscript our analysis is restricted to the free scalar field, to the Rindler wedge, and to generators that are squares of a single smeared field.

\section{Overview of the approach}
\label{sec:overview}

The analysis of this work combines tools from several areas, namely quantum estimation theory, quantum field theory, its algebraic formulation, modular theory and Gaussian quantum information. Since the technical details may obscure the role of each of them, it is useful to explain at the outset why they are needed and how they fit together. The guiding idea is that each tool answers one of four questions that arise naturally when one asks how precisely an observer confined to a region can estimate a parameter.

The first question is what is meant by the best precision. This is answered by quantum estimation theory, which identifies the quantum Fisher information as the quantity that, through the quantum Cramér-Rao bound, determines a lower bound on the variance of any locally unbiased estimator \cite{Helstrom1976, Holevo2011, BraunsteinCaves1994}. Two of its properties will be used throughout. It can be written in terms of the fidelity between neighboring states, without reference to density operators, and it can only decrease when the set of accessible observables is reduced. These properties are reviewed in Sec. \ref{subsec:estimation}.

The second question is what the observer can actually measure. A quantum field has infinitely many degrees of freedom, and a field averaged with a smooth test function, called a smeared field, behaves as a quadrature of a single bosonic mode, so that the language of continuous-variable quantum optics applies to it \cite{Weedbrook2012, Serafini2017}. The observables accessible in a region, however, are not those of a finite set of modes. They form a von Neumann algebra, the local algebra of the region, and the algebraic formulation of quantum field theory is the framework in which this restriction is made precise \cite{HaagKastler1964,Haag1996}. Its main lesson for our purposes is that local algebras are of type III, so that the state of a region cannot be described by a reduced density operator \cite{Yngvason2005,Witten2018}. It is worth stressing that the obstruction does not come from the infinite dimension of the Hilbert space, since a single bosonic mode already lives in an infinite-dimensional space and is nevertheless described by density operators. It comes from the infinitely many degrees of freedom contained in a region, which are entangled with those of its complement. This is discussed in Secs. \ref{subsec:freefield} and \ref{subsec:aqft}.

The third question is how the precision of a region can be computed if no reduced density operator is available. The answer is provided by modular theory \cite{Takesaki1970,BratteliRobinson1987}. In a bipartite system $\mathcal{H}_A\otimes\mathcal{H}_B$ with finitely many degrees of freedom, such as a collection of bosonic modes, consider a pure state whose reduced density operators $\rho_A$ and $\rho_B$ are faithful. The modular operator of the algebra of $A$ is then $\Delta=\rho_A\otimes\rho_B^{-1}$, which is unbounded when the Hilbert spaces are infinite-dimensional \cite{Witten2018}. It therefore encodes the reduced state through ratios of its eigenvalues. In quantum field theory $\rho_A$ and $\rho_B$ cease to exist separately, but the modular operator is still defined, and it is the object through which the regional quantum Fisher information is computed. For the Rindler wedge, the modular operator is given by the Lorentz boosts \cite{BisognanoWichmann1975}, so that the restricted vacuum is formally a thermal state with respect to the boost generator. This is the algebraic form of the Unruh effect \cite{Unruh1976,Crispino2008}, and it makes the regional quantum Fisher information explicitly computable \cite{FrobMuch2026}. These ingredients are introduced in Secs. \ref{subsec:local} and \ref{subsec:regionalQFI}.

The fourth question is how the regional value compares with the finite-mode descriptions used in practice. For finitely many modes localized in the region, the relevant algebra is again of type I, the restricted states are Gaussian, and the quantum Fisher information follows from the covariance matrix formalism \cite{Monras2013,Banchi2015}. The finite-mode subalgebras are introduced in Sec. \ref{subsec:modal}, and the comparison between the two descriptions is the subject of Sec. \ref{sec:results}, where both values turn out to be averages of the same function, taken with respect to a continuous probability distribution in the regional case and a discrete one in the finite-mode case. For the band modes of Sec. \ref{subsec:bands}, the discrete distribution is obtained from the continuous one by averaging over bands, and the difference between the two values is then controlled by Jensen's inequality, a basic result of probability theory.

The correspondence between the notions familiar from systems with finitely many degrees of freedom and their counterparts in the present setting is summarized in Table \ref{tab:dictionary}. The left column contains the objects one would use for a subsystem in ordinary quantum mechanics, and the right column the objects that replace them for a region of spacetime.

\begin{table}[h]
\centering
\caption{Correspondence between notions for a subsystem with finitely many degrees of freedom and their counterparts for a spacetime region in quantum field theory, with the section in which each is introduced.}\vspace*{0.1cm}
\label{tab:dictionary}
\begin{tabular}{lll}
\hline
Finitely many degrees of freedom & Region in quantum field theory & Section\\
\hline
Algebra $\mathcal{B}(\mathcal{H}_A)$, type I & Local algebra $\M(\mathcal{O})$, type III & \ref{subsec:aqft}\\
Reduced density operator $\rho_A$ & Restricted state, no density operator & \ref{subsec:aqft}\\
$\Delta=\rho_A\otimes\rho_B^{-1}$ & Modular operator $\Delta$ & \ref{subsec:local}\\
Full modular Hamiltonian, $-\ln\Delta$ & Boost generator, $-\ln\Delta_W=2\pi\,d\Gamma(K)$ & \ref{subsec:local}\\
Quantum Fisher information of $\rho_A$ & Regional quantum Fisher information & \ref{subsec:regionalQFI}\\
Fewer observables, less information & Isotony and monotonicity & \ref{subsec:aqft}\\
Thermal mode with a given purity & Band mode at the Unruh temperature & \ref{subsec:thermalbands}\\
\hline
\end{tabular}
\end{table}

\begin{figure*}[t]
\centering
\includegraphics[width=\textwidth]{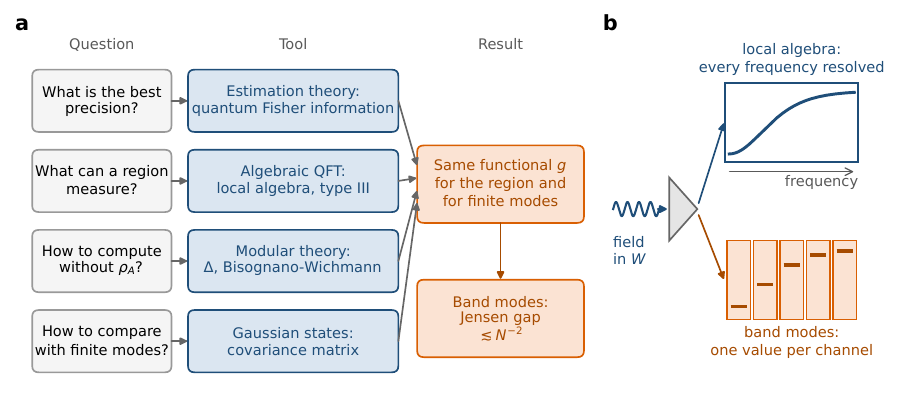}
\caption{Overview of the approach. (a) Each of the four questions raised in Sec. \ref{sec:overview} is answered by one tool. Estimation theory, the algebraic formulation of quantum field theory and modular theory determine the regional quantum Fisher information, while the Gaussian formalism determines its finite-mode counterpart. Both turn out to be averages of the same function $g$, and for the band subalgebras the difference is a Jensen gap, which for the purity-adapted subalgebras with $N$ modes is at most of order $N^{-2}$. (b) Cartoon of the analogy of Sec. \ref{sec:overview}. The local algebra acts as an ideal spectrometer that resolves the squared purity of every frequency, while a finite set of band modes acts as an instrument with finitely many channels, each reporting a single averaged value. The picture is heuristic, and the information lost in the averaging is quantified by Theorems \ref{thm:jensen}, \ref{thm:bands} and \ref{thm:purity}.}
\label{fig:overview}
\end{figure*}

The central result admits an analogy that may help to visualize it, illustrated in Fig. \ref{fig:overview}(b). Consider a spectrometer that analyzes light with a continuous spectrum. An ideal instrument resolves every frequency, while a real one has a finite number of channels, and each channel reports a single value averaged over the frequencies it collects. In the present problem the role of the spectrum is played by the distribution of the excitation over boost frequencies, and the quantity attached to each frequency is the squared purity of the corresponding mode, which by the Unruh effect is lower for low frequencies and higher for high ones. The local algebra plays the role of the ideal instrument, since it resolves the whole continuous distribution. The band modes constructed in Sec. \ref{subsec:bands} play the role of the channels of a finite-resolution spectrometer, and each such mode is characterized by the conditional mean of the squared purity over its band. Since the information carried by the modes depends on their squared purity in a convex way, this averaging loses information, and the loss is small when each band is narrow compared with the scale on which the purity varies, which is set by the Unruh temperature. The hierarchies of Corollary \ref{cor:nested} and Theorem \ref{thm:purity} correspond to refining the channels. In the first one the channels have equal width in frequency and their range is extended step by step. In the second one the width of each channel is matched to the purity of the modes it collects, and the highest frequencies, whose modes are almost pure, share a single channel. For a general finite set of modes the discrete distribution is not obtained in this way from the continuous one, and the comparison with the regional value rests only on monotonicity. Like any analogy, this picture is only heuristic. Its precise content is the Jensen representation of Theorem \ref{thm:jensen} together with the bounds of Theorems \ref{thm:bands} and \ref{thm:purity}.

\section{Preliminaries}
\label{sec:preliminaries}

In this section we make precise the first two questions raised in Sec. \ref{sec:overview}, namely what is meant by the best precision and what an observer confined to a region can measure. Since this work lies at the interface between quantum metrology and quantum field theory, we try to keep the presentation accessible to readers from both communities. We start with the basic elements of quantum parameter estimation \cite{Helstrom1976, Holevo2011, BraunsteinCaves1994, Paris2009}, with emphasis on the properties of the quantum Fisher information that will be used later. We then review the free scalar field \cite{StreaterWightman2000,Peskin1995,BirrellDavies1982}, stressing the aspects that connect it with the continuous-variable systems familiar from quantum optics, and the description of its observables in terms of local algebras \cite{HaagKastler1964,Haag1996,BratteliRobinson1987}. With these ingredients at hand, we formulate the problem addressed in this work.

\subsection{Quantum parameter estimation}
\label{subsec:estimation}

Let us consider a family of quantum states $\rho_\theta$ that depends smoothly on an unknown real parameter $\theta$. The goal of an estimation strategy is to infer the value of $\theta$ from the outcomes of measurements performed on the system. A measurement is described by a positive operator-valued measure $\{E_x\}$, which produces the outcome $x$ with probability $p(x|\theta)=\operatorname{Tr}(\rho_\theta E_x)$. If the measurement is repeated $N_{\mathrm{r}}$ times and the data are processed by an unbiased estimator $\hat\theta$, its variance satisfies the Cram\'er-Rao bound \cite{Helstrom1976,Holevo2011}
\begin{equation}
\operatorname{Var}(\hat\theta)\ge\frac{1}{N_{\mathrm{r}}F_{C}(\theta)},\qquad F_{C}(\theta)=\int\frac{\big[\partial_\theta p(x|\theta)\big]^{2}}{p(x|\theta)}\,dx,
\label{eq:CR}
\end{equation}
where $F_{C}$ is the classical Fisher information of the chosen measurement. Under the usual regularity and identifiability conditions on the family $p(x|\theta)$, the bound is asymptotically attainable for large $N_{\mathrm{r}}$, for instance by maximum likelihood estimation \cite{Paris2009}, so that $F_{C}$ quantifies how much information about $\theta$ the measurement extracts from each copy of the state.

The ultimate precision allowed by quantum mechanics is obtained by optimizing over all measurements. Braunstein and Caves showed that this optimization yields the quantum Fisher information \cite{BraunsteinCaves1994}, which can be written in terms of the symmetric logarithmic derivative $L_\theta$, defined implicitly by
\begin{equation}
\begin{split}
\partial_\theta\rho_\theta&=\tfrac12\big(\rho_\theta L_\theta+L_\theta\rho_\theta\big),\\
\FQ(\theta)&=\operatorname{Tr}\big(\rho_\theta L_\theta^{2}\big)=\sup_{\{E_x\}}F_{C}(\theta).
\end{split}
\label{eq:SLD}
\end{equation}
In finite dimensions the supremum is attained by the projective measurement in the eigenbasis of $L_\theta$ \cite{BraunsteinCaves1994,Paris2009}, while in infinite dimensions this requires additional regularity of $L_\theta$. For general von Neumann algebras, the corresponding statements, namely that the quantum Fisher information is the supremum of the classical Fisher information over measurements in the algebra and that the quantum Cram\'er-Rao bound is attainable asymptotically, are established in Ref. \cite[Lemma~3.7 and Theorems~3.9 and 3.10]{FrobMuch2026}. Theorem~3.10 of that reference is formulated for faithful normal states whose canonical implementing vectors, that is, their representatives in the natural positive cone, are continuously differentiable in norm. These hypotheses are checked for the families of this work in Sec. \ref{subsec:regionalQFI}. For a pure-state family $\rho_\theta=|\psi_\theta\rangle\langle\psi_\theta|$ generated by a unitary, $|\psi_\theta\rangle=e^{i\theta G}|\psi\rangle$, Eq. \eqref{eq:SLD} reduces to $\FQ=4\operatorname{Var}_\psi(G)$, so that the precision is set by the fluctuations of the generator.

The quantum Fisher information also has a geometric meaning, since it measures how distinguishable the state $\rho_\theta$ is from its neighbors $\rho_{\theta+\epsilon}$. Denoting by $P(\rho,\sigma)=\big(\operatorname{Tr}|\sqrt{\rho}\sqrt{\sigma}|\big)^{2}$ the Uhlmann fidelity \cite{Uhlmann1976,Jozsa1994}, one has \cite{Hubner1992,BraunsteinCaves1994}
\begin{equation}
\FQ(\theta)=8\lim_{\epsilon\to0}\frac{1-\sqrt{P(\rho_\theta,\rho_{\theta+\epsilon})}}{\epsilon^{2}}.
\label{eq:QFIfidelity}
\end{equation}
This form has two advantages for our purposes. First, it does not require the explicit solution of Eq. \eqref{eq:SLD}, since it involves only the overlap between neighboring states, and it can therefore be generalized to situations in which the states are not described by density operators. Second, the fidelity cannot decrease under quantum channels, which implies that the quantum Fisher information cannot increase under them \cite{BraunsteinCaves1994,Paris2009}. In particular, an observer who has access only to a subset of the observables, such as those of a subsystem, can never achieve a better precision than an observer with access to all of them. Both properties will be essential in what follows.

To apply these notions to an observer in spacetime, three ingredients must be specified, namely the physical system, the family of states and the set of measurements available to the observer. For a quantum field the first two are provided by the field and its vacuum, which we describe in Sec. \ref{subsec:freefield} in a language close to that of continuous-variable quantum optics. The third one is more subtle, since it depends on the region to which the observer has access, and it is addressed in Sec. \ref{subsec:aqft}.

\subsection{The free scalar field}
\label{subsec:freefield}

Throughout this work we use units with $\hbar=c=k_B=1$ and the metric signature $(+,-,-,-)$. A free real scalar field of mass $m>0$ in Minkowski spacetime $\mathbb{R}^{1,3}$ is an operator-valued solution of the Klein-Gordon equation \cite{Peskin1995,BirrellDavies1982}
\begin{equation}
\big(\partial_t^{2}-\nabla^{2}+m^{2}\big)\phi(x)=0.
\label{eq:KG}
\end{equation}
Expanding the field in plane waves, one obtains
\begin{equation}
\phi(x)=\int\frac{d^{3}p}{(2\pi)^{3}2\omega_{\mathbf{p}}}\Big[a(\mathbf{p})e^{-ip\cdot x}+a^{\dagger}(\mathbf{p})e^{ip\cdot x}\Big],
\label{eq:modeexpansion}
\end{equation}
where $\omega_{\mathbf{p}}=\sqrt{\mathbf{p}^{2}+m^{2}}$, $p\cdot x=\omega_{\mathbf{p}}t-\mathbf{p}\cdot\mathbf{x}$, and the creation and annihilation operators satisfy $[a(\mathbf{p}),a^{\dagger}(\mathbf{q})]=(2\pi)^{3}2\omega_{\mathbf{p}}\,\delta^{3}(\mathbf{p}-\mathbf{q})$. The field can thus be seen as a collection of infinitely many harmonic oscillators, one for each momentum, and the vacuum $\Omega$ is the state annihilated by all $a(\mathbf{p})$. The states of the field live in the bosonic Fock space built over the one-particle space $\Hone$, which consists of the positive-energy solutions of Eq. \eqref{eq:KG} \cite{ReedSimon1975,BratteliRobinson1997}.

It is worth stressing that $\phi(x)$ at a single point is not a well-defined operator. Its vacuum fluctuations diverge, since $\langle\Omega,\phi(x)^{2}\Omega\rangle$ is infinite. The field becomes a well-defined operator only after averaging with a smooth real test function $f$ of compact support \cite{StreaterWightman2000,Haag1996},
\begin{equation}
\phi(f)=\int d^{4}x\,f(x)\,\phi(x)=a(h)+a^{\dagger}(h),
\label{eq:smearedfield}
\end{equation}
where $h\in\Hone$ is the one-particle vector associated with $f$, and $a(h)$ and $a^{\dagger}(h)$ annihilate and create a particle in the mode $h$. The operator $\phi(f)$ is called the \emph{smeared field}, and $f$ is its smearing function. From a physical point of view, smearing reflects the fact that any detector has finite spatial and temporal resolution. From the point of view of quantum optics, Eq. \eqref{eq:smearedfield} shows that the choice of $f$ amounts to the choice of a single bosonic mode, and $\phi(f)$ plays the role of a quadrature of that mode. In what follows we write $\phi(h)$ instead of $\phi(f)$, since the field depends on $f$ only through $h$, and we also refer to $h$ as the smearing function.

The inner product of $\Hone$ is fixed by the vacuum two-point function,
\begin{equation}
\langle\Omega,\phi(f)\phi(g)\Omega\rangle=\langle h,g'\rangle=\int d^{4}x\,d^{4}y\,f(x)\,\mathcal{W}(x-y)\,g(y),
\label{eq:twopoint}
\end{equation}
where $g'\in\Hone$ is the vector associated with $g$, and $\mathcal{W}(x)=\int d^{3}p\,e^{-ip\cdot x}/[(2\pi)^{3}2\omega_{\mathbf{p}}]$. The real part of $\langle h,g'\rangle$ gives the symmetrized correlations of the field, while its imaginary part gives the commutator,
\begin{equation}
[\phi(h),\phi(g')]=2i\im\langle h,g'\rangle.
\label{eq:CCR}
\end{equation}
The commutator is a c-number given by the causal propagator of the Klein-Gordon equation, and it vanishes whenever the supports of $f$ and $g$ are spacelike separated \cite{StreaterWightman2000,Haag1996}. This property is the origin of the locality requirement discussed in Sec. \ref{subsec:aqft}.

Finally, the vacuum of the free field is a Gaussian state, in the same sense as the Gaussian states of continuous-variable quantum optics \cite{Weedbrook2012,Serafini2017}. In terms of the Weyl operators $W(h)=e^{i\phi(h)}$, which are bounded unitary operators, the vacuum characteristic function reads
\begin{equation}
\langle\Omega,W(h)\Omega\rangle=e^{-\|h\|^{2}/2},
\label{eq:vacuumchar}
\end{equation}
so that all correlation functions of the vacuum are determined by the two-point function \eqref{eq:twopoint}. States with this property are called quasi-free in the mathematical literature \cite{BratteliRobinson1997}. As a consequence, the restriction of the vacuum to any finite set of modes is a Gaussian state, characterized by a covariance matrix. This observation is what will allow us to use the tools of Gaussian quantum information for the finite-mode subalgebras of the field.

The smeared fields are the basic observables of the theory, but they do not exhaust what an observer can measure. An observer with access to a spacetime region can measure any field $\phi(h)$ whose test function is supported in that region, and also functions of such fields, their products and limits of these. Since the fields are unbounded operators, it is convenient to work with bounded functions of them, such as the Weyl operators $W(h)=e^{i\phi(h)}$, and to collect all the observables of a region into a single mathematical object. This object is an algebra of operators, and the properties of the theory, such as the commutation of fields at spacelike separation found after Eq. \eqref{eq:CCR}, become properties of the algebras associated with different regions. This is the point of view of algebraic quantum field theory, which we now describe.

\subsection{Local algebras in quantum field theory}
\label{subsec:aqft}

In the algebraic approach to quantum field theory the basic objects are not the fields themselves but the algebras of observables associated with spacetime regions \cite{HaagKastler1964,Haag1996}. To each open region $\mathcal{O}$ of Minkowski spacetime one associates the algebra $\M(\mathcal{O})$ generated by the observables that can be measured within $\mathcal{O}$. Technically, $\M(\mathcal{O})$ is a von Neumann algebra, that is, an algebra of bounded operators that contains the identity and is closed under taking adjoints and under weak limits, which is the natural setting for a quantum system with infinitely many degrees of freedom \cite{BratteliRobinson1987, Haag1996}. The assignment $\mathcal{O} \mapsto\M(\mathcal{O})$ is called a net of local algebras, and the physical requirements of the theory are formulated as properties of this net. The first of these properties is isotony,
\begin{equation}
\mathcal{O}_1\subset\mathcal{O}_2\quad\Longrightarrow\quad\M(\mathcal{O}_1)\subset\M(\mathcal{O}_2),
\label{eq:isotony}
\end{equation}
which states that an observer with access to a larger region can measure more observables. The second property is locality, or Einstein causality, according to which observables localized in spacelike separated regions commute. This is the algebraic form of the vanishing of the commutator of Eq. \eqref{eq:CCR} for spacelike separated supports. Finally, the net is covariant under the Poincar\'e group. There is a unitary representation $U$ of this group such that $U(g)\M(\mathcal{O})U(g)^{*}=\M(g\mathcal{O})$ for every Poincar\'e transformation $g$, so that a translated or boosted region carries the correspondingly transformed algebra \cite{HaagKastler1964, Haag1996}.

These properties concern the observables. Combined with the positivity of the energy, they also have a consequence for the state of the field, namely for the vacuum $\Omega$ of Sec. \ref{subsec:freefield}. This consequence is known as the Reeh-Schlieder theorem \cite{ReehSchlieder1961,Haag1996,Witten2018}. In the vacuum representation of a relativistic quantum field theory that satisfies the spectrum condition, namely that the joint spectrum of the energy-momentum operators is contained in the closed forward light cone, together with the usual additivity assumptions, the vacuum is cyclic for the local algebra of every non-empty open region $\mathcal O$,
\begin{equation}
\overline{\M(\mathcal{O})\Omega}=\mathcal{H}.
\label{eq:reehschlieder}
\end{equation}
Equivalently, for every vector $\Psi\in\mathcal{H}$ and every $\epsilon>0$ there is an operator $x\in\M(\mathcal{O})$ such that $\|x\Omega-\Psi\|<\epsilon$. In words, every vector of the vacuum Hilbert space, and therefore every vector state of the field, can be approximated arbitrarily well by acting on the vacuum with operators localized in $\mathcal{O}$, however small the region is. This statement should not be read as a deterministic preparation of states by a physically bounded local operation, since the theorem gives no control over the norm or the energy cost of $x$, nor over the success probability of a selective implementation \cite{Haag1996,Witten2018}. It rather expresses the fact that the vacuum is strongly entangled across regions, so that local operations can affect the global state through these correlations \cite{Witten2018}.

Cyclicity has a dual property, which will be equally important. If the causal complement $\mathcal{O}'$ contains a non-empty open region $\mathcal{O}_1$, cyclicity and locality also imply that $\Omega$ is separating for $\M(\mathcal{O})$, that is, no non-zero element of $\M(\mathcal{O})$ annihilates the vacuum. Indeed, if $x\in\M(\mathcal{O})$ satisfies $x\Omega=0$, then $xy\Omega=yx\Omega=0$ for every $y\in\M(\mathcal{O}_1)$ by locality. Since $\M(\mathcal{O}_1)\Omega$ is dense in $\mathcal{H}$ by Eq. \eqref{eq:reehschlieder}, the bounded operator $x$ vanishes on a dense set, and therefore $x=0$. In the bipartite example of Sec. \ref{sec:overview}, this property corresponds to the reduced density operator $\rho_A$ being of full rank. A vector that is both cyclic and separating is exactly what is needed to define the modular objects of Tomita-Takesaki theory \cite{Takesaki1970,BratteliRobinson1987}. The separating property guarantees that the map $x\Omega\mapsto x^{*}\Omega$ is well defined, and cyclicity guarantees that it is densely defined. Both properties will therefore be essential in Sec. \ref{subsec:local}.

The entanglement of the vacuum expressed by the Reeh-Schlieder theorem is a property of a particular state. It has, however, a structural counterpart that concerns the local algebras themselves, namely their type. In non-relativistic quantum mechanics the observables of a subsystem form a type I factor, namely the algebra of all bounded operators on a Hilbert space $\mathcal{H}_A$ in a factorization $\mathcal{H}=\mathcal{H}_A\otimes\mathcal{H}_B$, and the states of the subsystem are described by density operators. In quantum field theory, instead, the algebras of regions such as wedges and double cones are type III factors, and under general conditions more precisely type III$_1$ factors \cite{Araki1964,Fredenhagen1985,Yngvason2005}. A type III factor admits no normal semifinite trace, so that its normal states have no intrinsic density-operator representation analogous to the reduced density matrices of type I subsystems. It also has no pure normal states, and it admits no tensor-product factorization of the Hilbert space in which the region and its complement appear as ordinary subsystems \cite{Yngvason2005,Witten2018}. In particular, the restriction of the vacuum to any local algebra is a mixed state, and its mixedness does not come from a classical lack of knowledge but from the correlations of the region with its causal complement \cite{Witten2018}.

We can now return to the estimation problem of Sec. \ref{subsec:estimation}. Two features of local algebras fix the way in which parameter estimation has to be formulated for a region. On the one hand, since the local algebras are of type III and no reduced density operator is available, the quantum Fisher information of a region cannot be computed through the density-operator form of Eq. \eqref{eq:SLD}. It must be defined at the level of the algebra, through the fidelity of the states restricted to $\M(\mathcal{O})$, as we shall do in Sec. \ref{subsec:regionalQFI} starting from Eq. \eqref{eq:QFIfidelity} \cite{FrobMuch2026}. On the other hand, isotony gives the hierarchy of algebras a direct metrological meaning. Combined with the monotonicity of the quantum Fisher information under restriction to a subalgebra, discussed in Sec. \ref{subsec:estimation}, Eq. \eqref{eq:isotony} implies that the precision available to an observer can only increase with the size of the region. The same argument applies to any von Neumann subalgebra $\N\subset\M(\mathcal{O})$, not necessarily associated with a region. This is the observation on which the present work is built, since the algebra generated by finitely many field modes localized in $\mathcal{O}$ is such a subalgebra, and its quantum Fisher information is therefore a lower bound on the regional one.

\subsection{Statement of the problem}
\label{subsec:problem}

We can now formulate the problem studied in this work. Consider an observer confined to a spacetime region $\mathcal{O}$, who wants to estimate a parameter $\theta$ encoded in the state of the field. Such an observer cannot measure arbitrary observables, but only those of the local algebra $\M(\mathcal{O})$. Throughout this work the observer is an idealized agent who can measure every observable of $\M(\mathcal{O})$. Membership in the local algebra specifies where an observable is localized, but it does not specify the apparatus that measures it, the duration of the interaction or the resources it requires. A concrete measurement scheme needs additional structure, such as a probe system coupled to the field in the region \cite{FewsterVerch2020,MandryschNavascues2025}. The quantities computed here are therefore benchmarks for what is accessible in principle in the region, and not the precision of a specific detector. The best precision available to this observer is given by the regional quantum Fisher information $\FQ_{\M(\mathcal{O})}$, which will be defined in Sec. \ref{subsec:regionalQFI}. We refer to this quantity as regional rather than local, in order to avoid confusion with the local quantum Fisher information used, for example, as a measure of discord-type correlations in bipartite systems \cite{Kim2018}, and with the local character of the Cram\'er-Rao bound, which already refers to estimation around a fixed value of $\theta$. If, instead, every observable of the field were accessible, the relevant quantity would be the global quantum Fisher information $\FQ_{\mathrm{global}}$, computed with the full algebra $\mathcal{B}(\mathcal{H})$. Since restricting the set of measurements can only lose information, the regional value is in general smaller than the global one, and the difference quantifies the price of locality for parameter estimation.

In practice, however, precision limits in relativistic quantum metrology are rarely computed at the level of the local algebra. The standard approach is to select one or a few modes of the field, to describe them as a finite collection of harmonic oscillators, and to compute the quantum Fisher information of the corresponding reduced state \cite{Ahmadi2014,Bruschi2010}. This description is technically convenient, since the algebra $\N$ generated by finitely many modes is a type I factor and the usual tools of quantum estimation theory apply. Its relation with the regional benchmark is not automatic, though. If the selected modes are localized in $\mathcal{O}$, so that $\N\subset\M(\mathcal{O})$, isotony and monotonicity give
\begin{equation}
\FQ_{\N}\le\FQ_{\M(\mathcal{O})}\le\FQ_{\mathrm{global}},
\label{eq:problemchain}
\end{equation}
and the finite-mode value is a rigorous lower bound on the precision of the local observer. If, on the other hand, the modes have support outside $\mathcal{O}$, the observer cannot measure them, and their quantum Fisher information may exceed the regional value. A finite-mode result is then not a statement about the local observer at all. This is the reason why we consider only mode algebras that are contained in the local algebra.

The chain in Eq. \eqref{eq:problemchain} raises a natural question. A single mode captures only a part of the information available in $\M(\mathcal{O})$, and adding more modes can only increase $\FQ_{\N}$. However, the local algebra is of type III, and as discussed in Sec. \ref{subsec:aqft} it is not generated by any finite number of modes. It is therefore not clear a priori whether finite-mode subalgebras can recover the regional value, nor how many modes are needed to obtain a given fraction of it. The central question of this work is how well a hierarchy of type I subalgebras with finitely many modes can approximate, from the point of view of parameter estimation, a type III local algebra. More precisely, we address the following questions. (i) Can the regional value be computed explicitly for a physically relevant family of states? Without such an explicit benchmark, the quality of any finite-mode approximation cannot be assessed. (ii) Is there a sequence of finite-mode subalgebras $\N_1\subset\N_2\subset\cdots\subset\M(\mathcal{O})$ whose quantum Fisher information converges to the regional value, and how fast does it converge as a function of the number of modes? The answer tells how much information a finite-mode description leaves out. (iii) Which fraction of the regional value can be recovered with elementary Gaussian measurements, such as homodyne detection of a single local field? The quantum Fisher information is a supremum over all measurements, and a measurement attaining it, when one exists, may be difficult to implement. In Sec. \ref{sec:framework} we specify the setting in which these questions are answered, namely the Rindler wedge $\mathcal{O}=W$ and a local squeezing of the vacuum.

\section{Framework}
\label{sec:framework}

In this section we specify the setting of this work, illustrated in Fig. \ref{fig:schematic}, and we introduce the remaining two ingredients of Sec. \ref{sec:overview}, namely modular theory, which replaces the reduced density operator of the region, and the finite-mode Gaussian description with which the regional value will be compared. We first describe the algebra of the Rindler wedge in terms of standard subspaces and modular theory \cite{BrunettiGuidoLongo2002,Witten2018}. For a free field this description is particularly convenient, since every question about the local algebra can be reduced to a question about a real subspace of the one-particle space $\Hone$. The same structure underlies the Unruh effect \cite{Unruh1976,Crispino2008}, because the modular flow of the wedge algebra coincides with the Lorentz boosts that preserve the wedge. We then recall the definition of the regional quantum Fisher information \cite{FrobMuch2026}, introduce the family of states generated by a local squeezing of the vacuum, and define the finite-mode subalgebras that will be compared with the regional benchmark. The restrictions of the squeezed states to these subalgebras are Gaussian, so that they can be treated with the covariance matrix formalism \cite{Weedbrook2012,Serafini2017}.

\subsection{The free scalar field in the Rindler wedge}
\label{subsec:local}

The first step is to fix the region. The region of interest in this work is the right Rindler wedge,
\begin{equation}
W=\{x\in\mathbb{R}^{1,3}:x^{1}>|x^{0}|\},
\label{eq:wedge}
\end{equation}
shown in Fig. \ref{fig:schematic}(a). The wedge is invariant under the Lorentz boosts $\Lambda_W(s)$ in the $x^{1}$ direction,
\begin{equation}
\begin{split}
x^{0}&\mapsto x^{0}\cosh s+x^{1}\sinh s,\\
x^{1}&\mapsto x^{0}\sinh s+x^{1}\cosh s,
\end{split}
\label{eq:boosts}
\end{equation}
which leave the transverse coordinates $x^{2}$ and $x^{3}$ unchanged. The orbits of the boosts inside $W$ are hyperbolae, which are precisely the worldlines of uniformly accelerated observers, and $W$ is the causal domain of such an observer, namely the set of events with which the observer can both send and receive signals \cite{Unruh1976,Crispino2008}. The boosts will play a central role in what follows, and it is convenient to introduce their generator already here. We denote by $K$ the self-adjoint generator of the boosts on the one-particle space, $U(\Lambda_W(s))|_{\Hone}=e^{isK}$, and we refer to its spectral parameter $k$ as the boost frequency. As we show in Sec. \ref{subsec:unruh}, $k$ is the frequency measured by a uniformly accelerated observer in units of the acceleration.

Having fixed the region, we now identify the observables that an observer confined to it can measure, that is, the local algebra $\M(W)$ of Sec. \ref{subsec:aqft}. For free fields this algebra can be described entirely at the one-particle level \cite{Araki1963,EckmannOsterwalder1973,BrunettiGuidoLongo2002}. As discussed after Eq. \eqref{eq:smearedfield}, the choice of a real test function amounts to the choice of a mode of the field. The modes that can be accessed in the wedge are therefore described by the closure $\HW$ of the one-particle vectors of real test functions supported in $W$, and the algebra of the wedge is generated by the Weyl operators of these modes \cite{Araki1963,FrobMuch2026},
\begin{equation}
\M(W)=\R(\HW),\qquad\R(H)=\{W(v):v\in H\}''.
\label{eq:secondquantization}
\end{equation}
Here $S''$ denotes the double commutant of a set $S$ of bounded operators, where the commutant $S'$ is the set of all bounded operators that commute with every element of $S$. By the Weyl relations, which follow from Eq. \eqref{eq:CCR} and are written explicitly in Eq. \eqref{eq:Bweyl}, products of Weyl operators are multiples of Weyl operators, and $W(0)=\mathds{1}$. The linear combinations of the operators $W(v)$ with $v\in H$ therefore form an algebra that contains the identity and is closed under taking adjoints. By von Neumann's bicommutant theorem, $\R(H)$ is the closure of this algebra in the weak operator topology, and it is the smallest von Neumann algebra that contains all the $W(v)$ \cite{BratteliRobinson1987}. In words, $\R(H)$ contains all the observables that can be built from the Weyl operators of the modes in $H$, including their limits, which is the precise form of the description of the observables of a region given in Sec. \ref{subsec:freefield}.

Equation \eqref{eq:secondquantization} reduces the description of the local algebra to that of the subspace $\HW$, and it is worth stressing that $\HW$ is a real and not a complex subspace of $\Hone$. The reason becomes clear in the language of quantum optics. If $\phi(h)$ is a quadrature of the mode $h$, then $\phi(ih)$ is its conjugate quadrature, so that multiplication by $i$ exchanges the two quadratures of a mode. For a mode localized in $W$, this exchange involves the operators $\omega^{\pm1}$, with $\omega=\sqrt{\mathbf{p}^{2}+m^{2}}$, which are not local in configuration space \cite{BrunettiGuidoLongo2002}. The conjugate quadrature of a mode of the wedge is therefore in general not an observable of the wedge.

This observation is made precise by two properties of $\HW$. First, $\HW\cap i\HW=\{0\}$, and second, $\HW+i\HW$ is dense in $\Hone$. A closed real subspace with these two properties is called standard. The two properties are the one-particle counterparts of the features of the vacuum discussed in Sec. \ref{subsec:aqft}, since for a closed real subspace $H$ the vacuum is separating for $\R(H)$ if and only if $H\cap iH=\{0\}$, and cyclic if and only if $H+iH$ is dense in $\Hone$ \cite{Araki1963,BrunettiGuidoLongo2002}. The first property has a direct physical reading: no mode of the wedge has its conjugate quadrature also in the wedge, so that the local observer can never access a mode together with the partner that would make its vacuum state pure. As we show in Sec. \ref{subsec:modal}, this is why every finite set of modes localized in $W$ is in a mixed state.

So far we have described the observables of the wedge. We now turn to the state of the field as seen from the wedge, which is described by Tomita-Takesaki modular theory \cite{Takesaki1970,BratteliRobinson1987}. Since this theory will also be applied to other algebras in what follows, we state it in general. Let $\M$ be a von Neumann algebra and let $\Omega$ be a vector that is cyclic and separating for $\M$. The starting point is the relation
\begin{equation}
S\,x\Omega=x^{*}\Omega,\qquad x\in\M,
\label{eq:tomita}
\end{equation}
which is well defined because $\Omega$ is separating, and densely defined because $\Omega$ is cyclic. It defines a closable antilinear operator, whose closure has the polar decomposition $S=J\Delta^{1/2}$, with a positive operator $\Delta$, called the modular operator of $(\M,\Omega)$, and an antiunitary operator $J$, called the modular conjugation. The unitary group $\Delta^{it}$ maps $\M$ onto itself, and $x\mapsto\Delta^{it}x\Delta^{-it}$ is called the modular flow. To see what these objects mean, it is useful to return to the bipartite example of Sec. \ref{sec:overview}. For a pure state of $\mathcal{H}_A\otimes\mathcal{H}_B$ with faithful reduced density operators and $\M$ the algebra of $A$, the same construction gives $\Delta=\rho_A\otimes\rho_B^{-1}$, so that the modular operator encodes the reduced state of the subsystem, while $J$ exchanges the roles of $A$ and $B$ \cite{Witten2018}. In a Schmidt basis the eigenvalues of $\Delta$ are the ratios of the Schmidt populations. Writing $\rho_A=e^{-H_A}$ and $\rho_B=e^{-H_B}$, the reduced states are Gibbs states of $H_A$ and $H_B$ at unit temperature, and $-\ln\Delta=H_A\otimes\mathds{1}-\mathds{1}\otimes H_B$. The operator $H_A$ is called the modular Hamiltonian of the subsystem, and $-\ln\Delta$ the full modular Hamiltonian. Heuristically, it is this structure of ratios, and not the populations themselves, that survives in quantum field theory, where the reduced density operators cease to exist but the modular operator remains well defined. This example also explains why $\Delta$ is the natural object for parameter estimation, as shown in Appendix \ref{app:modularfinite}. For the wedge, the vacuum is cyclic and separating for $\M(W)$, as discussed in Sec. \ref{subsec:aqft}, and we denote the corresponding objects by $S_W$, $J_W$ and $\Delta_W$.

Just as the observables of the wedge are described by the subspace $\HW$, these modular objects can be computed at the level of a single particle. Since $\HW$ is standard, the antilinear operator $S_1(h+ig)=h-ig$, with $h,g\in\HW$, is well defined on the dense subspace $\HW+i\HW$. Its polar decomposition gives one-particle objects $J_1$ and $\Delta_1$, and $\Delta_W$ and $J_W$ are their second quantizations \cite{EckmannOsterwalder1973,BrunettiGuidoLongo2002}. In particular, the standard subspace is recovered as the set of fixed points of the one-particle Tomita operator,
\begin{equation}
\HW=\{h\in D(S_1):S_1h=h\},
\label{eq:fixedpoints}
\end{equation}
a characterization that will be used repeatedly in the appendices.

The construction above holds for any region whose algebra admits a cyclic and separating vacuum, and in general the modular flow has no geometric interpretation. For the wedge, however, it has a direct one, and this is where the boosts introduced at the beginning of this section enter. By the Bisognano-Wichmann theorem \cite{BisognanoWichmann1975,BisognanoWichmann1976},
\begin{equation}
\Delta_W^{it}=U(\Lambda_W(-2\pi t)),\qquad\text{that is,}\qquad\ln\Delta_1=-2\pi K,
\label{eq:BW}
\end{equation}
together with $J_1KJ_1=-K$. At the level of the Fock space, $-\ln\Delta_W=2\pi\,d\Gamma(K)$, where $d\Gamma(K)$ is the second quantization of $K$, which acts as $K\otimes\mathds{1}+\mathds{1}\otimes K$ on the two-particle subspace. In other words, the modular flow of the wedge is the flow of Lorentz boosts. Since every faithful normal state satisfies the Kubo-Martin-Schwinger condition with respect to its own modular flow \cite{BratteliRobinson1997,Haag1996}, the vacuum restricted to $\M(W)$ is a thermal state with respect to the boosts, with inverse temperature $2\pi$ in units of the boost parameter. This is the algebraic form of the Unruh effect \cite{Unruh1976,Crispino2008}, and in Sec. \ref{subsec:unruh} we show how it leads to the temperature measured by an accelerated observer.

Since the full modular Hamiltonian of the wedge is $2\pi\,d\Gamma(K)$, the spectrum of $K$ will determine the structure of all the results of this work. This spectrum can be read off from a change of variables. Writing the momentum as $\mathbf{p}=(p^{1},\mathbf{p}_\perp)$ and introducing the rapidity $\beta$ through $p^{1}=m_\perp\sinh\beta$ and $\omega_{\mathbf{p}}=m_\perp\cosh\beta$, with $m_\perp=(m^{2}+\mathbf{p}_\perp^{2})^{1/2}$, one finds $d^{3}p/\omega_{\mathbf{p}}=d\beta\,d^{2}p_\perp$. Since $m>0$, the map $(\beta,\mathbf{p}_\perp)\mapsto\mathbf{p}$ is a diffeomorphism of $\mathbb{R}\times\mathbb{R}^{2}$ onto $\mathbb{R}^{3}$, and the one-particle space, realized with the measure of Eq. \eqref{eq:modeexpansion}, becomes the space of square-integrable functions of $(\beta,\mathbf{p}_\perp)$ with the measure $d\beta\,d^{2}p_\perp/[2(2\pi)^{3}]$. The boosts of Eq. \eqref{eq:boosts} leave $\mathbf{p}_\perp$ unchanged and shift the rapidity, $\beta\mapsto\beta+s$. On wave functions they therefore act as translations, $(U(\Lambda_W(s))\psi)(\beta,\mathbf{p}_\perp)=\psi(\beta-s,\mathbf{p}_\perp)$, and the generator is $K=i\partial_\beta$. The boost generator thus plays for the rapidity the role that the momentum plays for the position. The Fourier transform $\hat\psi(k,\mathbf{p}_\perp)=(2\pi)^{-1/2}\int d\beta\,e^{ik\beta}\psi(\beta,\mathbf{p}_\perp)$ turns $K$ into the operator of multiplication by $k$, which shows that the spectrum of $K$ is the whole real line, purely absolutely continuous, and of infinite multiplicity, since every value of $k$ appears once for each transverse momentum $\mathbf{p}_\perp$. In particular, the spectral projection $E_K(I)$ is non-zero for every non-empty open interval $I\subset\mathbb{R}$, and $K$ has no normalizable eigenvectors, a fact that will play an important role in Sec. \ref{subsec:mechanism}.

The modular structure has a last consequence that will be central in what follows. We saw above that the conjugate quadrature of a mode of the wedge is in general not an observable of the wedge, and it is natural to ask how much of it remains accessible. To quantify this, let $E_W$ be the real-orthogonal projection onto $\HW$, with respect to the real scalar product $\re\langle\cdot,\cdot\rangle$, and let
\begin{equation}
A=E_Wi|_{\HW}.
\label{eq:Adef}
\end{equation}
Since multiplication by $i$ exchanges the quadratures of a mode, $A$ describes the part of the conjugate quadrature of a wedge mode that is still accessible in the wedge. For a subspace invariant under $i$ one would have $A=i$, while for a subspace orthogonal to its image under $i$ one would have $A=0$. In general, $A$ is antisymmetric with respect to $\re\langle\cdot,\cdot\rangle$ and satisfies $\|A\|\le1$. For the wedge, it can be computed explicitly from Eq. \eqref{eq:BW} and the relation $J_1KJ_1=-K$, and it is given by \cite{Longo2022,CorreaDaSilvaLechner2025,ContiMorsella2024}
\begin{equation}
A=i\tanh(\pi K)|_{\HW}.
\label{eq:polarizer}
\end{equation}
In the notation of Ref. \cite{Longo2022}, where the polarizer is defined as $D_H=-E_Hi|_H$, Eq. \eqref{eq:polarizer} follows from Proposition 2.4 of that reference with $\ln\Delta_1=-2\pi K$. The function $\tanh(\pi k)$ is close to $\pm1$ for $|k|\gg1$ and close to $0$ for $|k|\ll1$. High boost frequencies therefore keep almost all of their conjugate quadrature inside the wedge and behave almost as if the restriction were absent, while low boost frequencies lose most of it and are the ones most affected by the restriction. In Sec. \ref{subsec:unruh} we show that $\tanh(\pi k)$ is directly related to the Unruh occupation of a mode, which gives this behavior a thermal meaning.

\subsection{Regional quantum Fisher information}
\label{subsec:regionalQFI}

With the local algebra of the wedge and the modular structure of the vacuum at hand, we can now define the quantity that sets the ultimate precision available to an observer confined to a region. For such an observer, the relevant states are the restrictions of the global state to the local algebra. As discussed in Sec. \ref{subsec:aqft}, these restrictions are not described by density operators of the local algebra, and Eq. \eqref{eq:SLD} cannot be used in its density-operator form. A symmetric logarithmic derivative can still be defined as a self-adjoint operator affiliated with the algebra \cite[Sec.~4.1]{FrobMuch2026}, but its definition does not involve a trace. The fidelity form of Eq. \eqref{eq:QFIfidelity}, on the other hand, extends directly to this setting, because the fidelity can be defined for states on an arbitrary von Neumann algebra. The key is Uhlmann's characterization of the fidelity in terms of purifications \cite{Uhlmann1976,Jozsa1994}. For density operators, $P(\rho,\sigma)$ is the largest squared overlap $|\langle\xi,\eta\rangle|^{2}$ between vectors $\xi$ and $\eta$ that purify $\rho$ and $\sigma$, and this formulation makes no reference to density operators. Given two normal states $\omega$ and $\varphi$ on a von Neumann algebra $\N$, where normality means ultraweak continuity, Uhlmann's transition probability is defined as \cite{Uhlmann1976,Alberti1983}
\begin{equation}
P(\omega,\varphi)=\sup|\langle\xi,\eta\rangle|^{2},
\label{eq:transitionprob}
\end{equation}
where the supremum is taken over all vectors $\xi$ and $\eta$ that represent $\omega$ and $\varphi$ on $\N$ in a common representation. For density operators on a full matrix algebra, Eq. \eqref{eq:transitionprob} reduces to the Uhlmann fidelity of Sec. \ref{subsec:estimation}. Following Fr\"ob and Much \cite{FrobMuch2026}, for a curve $\theta\mapsto\omega_\theta$ of normal states on $\N$ the quantum Fisher information is then defined by replacing the fidelity in Eq. \eqref{eq:QFIfidelity} with the transition probability,
\begin{equation}
\FQ_{\N}(\theta)=8\lim_{\epsilon\to0}\frac{1-\sqrt{P(\omega_\theta|_{\N},\omega_{\theta+\epsilon}|_{\N})}}{\epsilon^{2}},
\label{eq:QFIdef}
\end{equation}
whenever the limit exists. When $\N$ is the local algebra of a region, we call this quantity the regional quantum Fisher information. The definition reduces to the usual symmetric logarithmic derivative quantum Fisher information for faithful density operators on a full matrix algebra \cite{FrobMuch2026}, and for the finite-mode subalgebras of Sec. \ref{subsec:modal} it is computed directly from Eq. \eqref{eq:modularQFI} below, as shown in Appendix \ref{app:jensen:modal}. It also inherits the property of the quantum Fisher information that is most important for our purposes. It is monotone under inclusions, $\FQ_{\N}\le\FQ_{\M}$ for $\N\subset\M$ whenever both limits exist \cite{FrobMuch2026}, as a consequence of the monotonicity of the transition probability under unital completely positive maps \cite[Corollary~4]{Alberti1983}, applied to the inclusion map. This is the monotonicity used in Sec. \ref{subsec:problem} to establish the chain of Eq. \eqref{eq:problemchain}.

Equation \eqref{eq:QFIdef} is a geometric definition, and it is natural to ask what it means for an observer who performs measurements. Suppose that $\omega_\theta$ is implemented by vectors $\xi_\theta$ that are cyclic and separating for $\N$ and continuously differentiable in norm. Fr\"ob and Much showed that, under these conditions, the limit in Eq. \eqref{eq:QFIdef} exists and coincides with the best signal-to-noise ratio attainable with observables of the algebra \cite[Theorem~2.3 and Corollary~2.4]{FrobMuch2026},
\begin{equation}
\FQ_{\N}=\sup_{x=x^{*}\in\N}\frac{\big[\partial_\theta\omega_\theta(x)\big]^{2}}{\operatorname{Var}_{\omega_\theta}(x)},
\label{eq:variational}
\end{equation}
where the supremum runs over bounded self-adjoint elements of $\N$ with non-vanishing variance. The numerator measures how strongly the expectation value of the observable $x$ responds to a change of $\theta$, and the denominator measures its statistical fluctuations. Equation \eqref{eq:variational} thus generalizes to local algebras the familiar statement that the quantum Fisher information is the best sensitivity achievable by measuring an observable \cite{BraunsteinCaves1994,Paris2009}, and it makes explicit that only the observables of the region are available. It also has a direct statistical reading. For a bounded self-adjoint $x\in\N$ with $\partial_\theta\omega_\theta(x)\neq0$ at $\theta_0$, the estimator $\hat\theta=\theta_0+[\bar x-\omega_{\theta_0}(x)]/\partial_\theta\omega_{\theta_0}(x)$, built from the sample mean $\bar x$ of $N_{\mathrm{r}}$ repeated measurements of $x$, is locally unbiased at $\theta_0$ and has variance $\operatorname{Var}_{\omega_{\theta_0}}(x)/\{N_{\mathrm{r}}[\partial_\theta\omega_{\theta_0}(x)]^{2}\}$. Observables that approach the supremum in Eq. \eqref{eq:variational} therefore approach the quantum Cram\'er-Rao bound at $\theta_0$.

Neither Eq. \eqref{eq:QFIdef} nor Eq. \eqref{eq:variational} is easy to evaluate in practice, since both involve an optimization, over representations in the first case and over observables in the second. For families generated by a unitary of the algebra, however, the regional value can be expressed in closed form through the modular theory of Sec. \ref{subsec:local}. Let $\Omega$ be cyclic and separating for $\M$, with modular operator $\Delta$, and let $\omega_\theta$ be implemented by the vectors $e^{i\theta G}\Omega$, where $G$ is self-adjoint, affiliated with $\M$, and $\Omega$ belongs to its domain. Here, affiliated means that all bounded functions of $G$, in particular the unitaries $e^{i\theta G}$, belong to $\M$, so that $G$ is an unbounded observable of the region. The vectors $e^{i\theta G}\Omega$ are then cyclic and separating for $\M$ and, since $\Omega$ belongs to the domain of $G$, continuously differentiable in norm, so that Eq. \eqref{eq:variational} applies. The same conditions guarantee the hypotheses of Ref. \cite[Theorem~3.10]{FrobMuch2026} recalled in Sec. \ref{subsec:estimation}. The state $\omega_\theta$ is faithful because $e^{i\theta G}\Omega$ is separating, and its canonical implementing vector is $e^{i\theta G}Je^{i\theta G}J\Omega$, with $J$ the modular conjugation of $(\M,\Omega)$. Since $J\Omega=\Omega$, the vector $\Omega$ also belongs to the domain of $JGJ$, and this canonical vector is continuously differentiable in norm, as shown in the proof of Ref. \cite{FrobMuch2026}. Under these conditions Fr\"ob and Much showed that \cite[Corollary~2.8]{FrobMuch2026}
\begin{equation}
\FQ_{\M}=4\left\|\frac{1-\Delta}{1+\Delta}\,G\Omega\right\|^{2}.
\label{eq:modularQFI}
\end{equation}

Equation \eqref{eq:modularQFI} has a transparent interpretation, which becomes clear when it is compared with the global value. For the pure global state the quantum Fisher information is $4\operatorname{Var}(G)=4\|G\Omega-\langle G\rangle\Omega\|^{2}$, as recalled in Sec. \ref{subsec:estimation}. The restriction to $\M$ acts as a filter, given by the function $(1-\Delta)/(1+\Delta)$ of the modular operator. Two features of this filter are worth noting. First, since $\Delta\Omega=\Omega$, the component of $G\Omega$ along the vacuum is removed automatically, which reproduces the subtraction of the mean in the variance. Second, the filter has norm at most one, so that $\FQ_{\M}\le4\operatorname{Var}(G)$, as required by monotonicity. Components of $G\Omega$ on which $\Delta$ is close to $0$ or to infinity pass almost unaffected, while components on which $\Delta$ is close to $1$ are strongly suppressed. For the wedge, Eq. \eqref{eq:BW} gives $(1-\Delta_1)/(1+\Delta_1)=\tanh(\pi K)$ at the one-particle level, so that the filter is a hyperbolic tangent of the boost generator. This is the same function that appeared in the operator $A$ of Eq. \eqref{eq:polarizer}, and it will control all the results of this work. For coherent excitations it leads to the result $4\|\tanh(\pi K)h\|^{2}$ of Ref. \cite[Theorem~5.1]{FrobMuch2026}, and in Sec. \ref{sec:results} we show that the same filter leads to an explicit structure for quadratic excitations, which we introduce next.

\subsection{The parameter to be estimated and its encoding by a local quadratic excitation}
\label{subsec:excitation}

The modular formula of Eq. \eqref{eq:modularQFI} applies to any family of states generated by a self-adjoint operator affiliated with the local algebra. We now choose the family studied in this work. As discussed in the Introduction, the coherent excitations treated by Fr\"ob and Much encode the parameter in the mean of the field, and a natural next step is an excitation that encodes it in the covariance, as in the case of squeezing. The excitation studied in this work is therefore a local squeezing of the vacuum. For $h\in\HW$ we consider the normally ordered square of the smeared field,
\begin{equation}
G_h=\frac{1}{2}:\!\phi(h)^2\!:=\frac{1}{2}\left(\phi(h)^2-\|h\|^2\right),
\label{eq:generator}
\end{equation}
and the family of states $\xi_\theta=e^{i\theta G_h}\Omega$. Here $\theta\in\mathbb R$ is the unknown strength of the local quadratic phase operation generated by $G_h$. The smearing function $h$ and the field mass are treated as known and fixed, so that the estimation problem involves a single parameter, namely $\theta$. The Unruh temperature is not a parameter of the model, and it enters only in the physical interpretation developed in Sec. \ref{sec:interpretation}.

To understand the meaning of this generator, it is useful to look first at the single mode defined by $h$. For $\|h\|=1$, Eq. \eqref{eq:smearedfield} gives $\phi(h)=a+a^{\dagger}=\sqrt2\,q$, where $a=a(h)$ and $q=(a+a^{\dagger})/\sqrt2$ is the corresponding quadrature, so that $G_h=q^{2}-\tfrac12$. The unitary $e^{i\theta G_h}$ leaves $q$ unchanged and shifts the conjugate quadrature as $p\mapsto p+2\theta q$. In the language of continuous-variable quantum optics this is a Gaussian operation, namely a shear of phase space, which can be decomposed into a single-mode squeezing combined with phase rotations \cite{Weedbrook2012,Serafini2017}. The same transformation acts on the whole field. Every smeared field $\phi(g)$ with $g\in\HW$ is mapped to
\begin{equation}
e^{-i\theta G_h}\phi(g)\,e^{i\theta G_h}=\phi\big(g+\theta\,\sigma(h,g)\,h\big),
\label{eq:heisenberg}
\end{equation}
with $\sigma(h,g)=2\im\langle h,g\rangle$, as shown in Appendix \ref{app:homodyne}. Two features of Eq. \eqref{eq:heisenberg} deserve attention. First, the transformation is linear in the fields and the vacuum has vanishing mean, so that the expectation values of all fields remain zero. The information about $\theta$ is therefore carried entirely by the covariance of the field and not by its mean, which is the essential difference with respect to the coherent excitations of Ref. \cite{FrobMuch2026}. Second, only the fields that do not commute with $\phi(h)$, that is, those with $\sigma(h,g)\neq0$, are affected, which makes the excitation local in the sense of the commutation relations of Eq. \eqref{eq:CCR}.

We now check that this family satisfies the hypotheses of Eq. \eqref{eq:modularQFI} for the wedge, namely that $G_h$ is self-adjoint and affiliated with $\M(W)$, and that the vacuum belongs to its domain. The operator $a(h)+a^{\dagger}(h)$ is essentially self-adjoint on the finite-particle vectors, and its closure, which we continue to denote by $\phi(h)$, generates the Weyl operators, $W(th)=e^{it\phi(h)}$ for $t\in\mathbb{R}$ \cite{ReedSimon1975}. The Segal field of Ref. \cite{ReedSimon1975} is $2^{-1/2}\phi(h)$ in our normalization, and this constant factor does not affect these statements. Since these Weyl operators belong to $\M(W)$, the self-adjoint operator $\phi(h)$ is affiliated with $\M(W)$. The operator $G_h$ is a real Borel function of $\phi(h)$, hence self-adjoint and affiliated with $\M(W)$ by the functional calculus. Finally, the vacuum is a finite-particle vector and therefore belongs to the domain of $G_h$. In particular, the unitaries $e^{i\theta G_h}$ belong to $\M(W)$, so that the operation that encodes the parameter is localized in the wedge, in the algebraic sense of Sec. \ref{subsec:problem}. A further consequence of $e^{i\theta G_h}\in\M(W)$ is that the restricted states at different values of $\theta$ are related by an inner automorphism of $\M(W)$, which leaves the transition probability of Eq. \eqref{eq:transitionprob} invariant. The regional quantum Fisher information is therefore independent of $\theta$, and we write $\FQ_{\M(W)}(h)$ for its value, computed at $\theta=0$.

Before computing the regional value, it is useful to keep in mind the global one, which will serve as a reference. Since $\phi(h)^{2}\Omega=a^{\dagger}(h)^{2}\Omega+\|h\|^{2}\Omega$ and $a^{\dagger}(h)^{2}\Omega=\sqrt2\,h\otimes h$, the vector $G_h\Omega=2^{-1/2}h\otimes h$ lies in the two-particle subspace and has norm $2^{-1/2}\|h\|^{2}$, while $\langle\Omega,G_h\Omega\rangle=0$. The global quantum Fisher information of this pure-state family is therefore
\begin{equation}
\FQ_{\mathrm{global}}=4\operatorname{Var}_\Omega(G_h)=2\|h\|^{4}.
\label{eq:globalQFI}
\end{equation}
For a single normalized mode this is the familiar value $4\operatorname{Var}(q^{2})=2$ of the vacuum. Equation \eqref{eq:globalQFI} is the precision available to an observer with access to the whole field. The regional value differs from it by the action of the modular filter of Eq. \eqref{eq:modularQFI}, and since $G_h\Omega$ lies in the two-particle subspace, this filter acts on it through $\Delta_1\otimes\Delta_1=e^{-2\pi(K\otimes\mathds{1}+\mathds{1}\otimes K)}$. The excitation therefore probes the modular structure of the wedge on pairs of boost frequencies, which is the origin of the double integral in the results of Sec. \ref{sec:results}.

\subsection{Finite-mode local subalgebras}
\label{subsec:modal}

The previous subsections specify the regional side of the comparison, namely the local algebra $\M(W)$, the family of states and the modular formula for its quantum Fisher information. We now introduce the other side, namely the finite-mode descriptions that will be compared with the regional benchmark. They are obtained from finite-dimensional subspaces of $\HW$, in the same way as $\M(W)$ is obtained from $\HW$ itself in Eq. \eqref{eq:secondquantization}. Let $V\subset\HW$ be a finite-dimensional real subspace on which the form $\sigma(v,w)=2\im\langle v,w\rangle$ is non-degenerate, so that $\dim V=2n$ for some integer $n$. By Eq. \eqref{eq:CCR}, the fields $\phi(v)$ with $v\in V$ satisfy canonical commutation relations with a non-degenerate symplectic form, and by the Stone-von Neumann theorem \cite{vonNeumann1931} they describe $n$ bosonic modes. The algebra $\R(V)$ is therefore a type I factor, isomorphic to the algebra of all bounded operators on the Hilbert space of $n$ harmonic oscillators. In contrast with $\M(W)$, its states are described by density operators, and the usual tools of quantum estimation theory apply. Since $V\subset\HW$, all these modes are localized in the wedge and $\R(V)\subset\M(W)$, so that, by Eq. \eqref{eq:problemchain}, the quantum Fisher information of $\R(V)$ is a lower bound for the regional one.

Since the finite-mode subalgebras are of type I, the vacuum restricted to them can be described explicitly, and we begin with this description. Choosing a basis $\{v_a\}$ of $V$ and setting $R_a=\phi(v_a)$, the commutation relations and the vacuum correlations read
\begin{equation}
[R_a,R_b]=i\Lambda_{ab},\qquad\tfrac12\langle\Omega,\{R_a,R_b\}\Omega\rangle=\gamma_{ab},
\label{eq:covariance}
\end{equation}
with $\Lambda_{ab}=\sigma(v_a,v_b)$ and $\gamma_{ab}=\mu(v_a,v_b)$, where $\mu(v,w)=\re\langle v,w\rangle$ is the real scalar product of Sec. \ref{subsec:local}. Since the vacuum is quasi-free, Eq. \eqref{eq:vacuumchar} implies that its restriction to $\R(V)$ is a centered Gaussian state with covariance matrix $\gamma$ \cite{Weedbrook2012,Serafini2017}. By Williamson's theorem \cite{Williamson1936}, there is a basis of $V$ in which $\Lambda$ takes the canonical form $\bigoplus_j\left(\begin{smallmatrix}0&1\\-1&0\end{smallmatrix}\right)$ and $\gamma$ takes the normal form $\bigoplus_j\nu_j\mathds{1}_2$, in which the state is a product of thermal states of $n$ independent normal modes. The symplectic eigenvalues $\nu_j\ge\tfrac12$ measure how mixed each normal mode is. The value $\nu_j=\tfrac12$ corresponds to a pure mode, and in general $\nu_j=\bar n_j+\tfrac12$, where $\bar n_j$ is the mean thermal occupation.

The symplectic eigenvalues need not be computed by diagonalizing $\gamma$, since they can be read off directly from the geometry of $V$ inside $\Hone$. The relevant object is the analog, for the subspace $V$, of the operator $A$ of Eq. \eqref{eq:Adef}. Let $P_V$ be the real-orthogonal projection onto $V$ with respect to $\mu$, and let
\begin{equation}
A_V=P_Vi|_V.
\label{eq:AV}
\end{equation}
In the language of Sec. \ref{subsec:local}, $A_V$ describes the part of the conjugate quadrature of a mode of $V$ that remains inside $V$. The operator $A_V$ is antisymmetric with respect to $\mu$, invertible, and satisfies $\sigma(v,w)=2\mu(A_Vv,w)$. Since $A_V$ is antisymmetric and invertible, its singular values come in equal pairs, and we denote them by $s_1,\dots,s_n$, one for each pair. They are positive and satisfy $s_j\le1$, since $\|A_V\|\le1$, and the symplectic eigenvalues of the vacuum restricted to $\R(V)$ are $\nu_j=1/(2s_j)$, as shown in Appendix \ref{app:jensen}. Since the purity of a single-mode Gaussian state with symplectic eigenvalue $\nu$ is $1/(2\nu)$ in our normalization \cite{Serafini2017}, the singular value $s_j$ is precisely the purity of the $j$th normal mode. If $V$ were invariant under multiplication by $i$, one would have $A_V=i$, all $s_j=1$, and the modes would be in a pure state. This never happens for subspaces of the wedge, and in fact no singular value can be equal to $1$. Indeed, since $\|P_Viv\|\le\|iv\|=\|v\|$, with equality only if $iv\in V$, the value $s_j=1$ would require a non-zero $v\in V$ with $iv\in V\subset\HW$. Then $v$ would belong to $\HW\cap i\HW=\{0\}$, so that $s_j\in(0,1)$ for every $j$. This is the statement anticipated in Sec. \ref{subsec:local}: every finite set of modes localized in the wedge is in a mixed state, which is the finite-mode manifestation of the entanglement between the wedge and its complement discussed in Sec. \ref{subsec:aqft}. The closer $s_j$ is to zero, the more thermal the corresponding normal mode.

It remains to describe how the excitation acts on these modes. If $h\in V$, then $G_h$ is affiliated with $\R(V)$, by the argument of Sec. \ref{subsec:excitation} with $\M(W)$ replaced by $\R(V)$, and by Eq. \eqref{eq:heisenberg} the unitaries $e^{i\theta G_h}$ act on $V$ as the symplectic map $v\mapsto v+\theta\,\sigma(h,v)h$. The family restricted to $\R(V)$ is therefore a Gaussian model in which the parameter is encoded in the covariance matrix, a situation well studied in continuous-variable metrology \cite{Monras2013,Banchi2015,Rigovacca2017,Souza2024}. To describe how the excitation is distributed among the normal modes, we denote by $H_j$ the squared norm of the projection of $h$ onto the eigenspace of $-A_V^{2}$ with eigenvalue $s_j^{2}$, for each distinct singular value $s_j$. Since these eigenspaces are $\mu$-orthogonal and span $V$, the weights satisfy $\sum_jH_j=\|h\|^{2}$. As we show in Sec. \ref{sec:results}, the quantum Fisher information of $\R(V)$ depends on $V$ and $h$ only through the pairs $(s_j^{2},H_j)$, that is, through the purities of the normal modes and the share of the excitation carried by each of them.

At this point the two quantities to be compared are defined. The regional value is given by the modular formula of Eq. \eqref{eq:modularQFI} on the type III factor $\M(W)$, while the modal value is given by the Gaussian formalism on the type I factor $\R(V)$. The two descriptions look very different, since the first is written in terms of the spectrum of the boost generator and the second in terms of the normal modes of a finite-dimensional symplectic subspace. They share, however, a common ingredient, since both $\tanh(\pi k)$ for the wedge and the singular values $s_j$ for $V$ describe how much of the conjugate quadrature of a mode remains accessible, through the operators $A$ and $A_V$. The next section shows that this common ingredient is enough to write the two quantities as averages of the same function.

\section{Main results}
\label{sec:results}

At the end of Sec. \ref{sec:framework} we anticipated that the regional and the modal values can be written as averages of the same function. This section makes this statement precise and uses it to answer the three questions of Sec. \ref{subsec:problem}. Theorem \ref{thm:jensen}, in Sec. \ref{subsec:jensen}, gives the regional value in closed form and shows that every finite-mode value has the same structure, which answers question (i). Sections \ref{subsec:homodyne} to \ref{subsec:generaldyne} address question (iii), starting from the sharp measurement of a single local field and its natural one-mode subalgebra. Sections \ref{subsec:bands} and \ref{subsec:purity} answer question (ii), with hierarchies of finite-mode subalgebras whose quantum Fisher information converges to the regional value at an explicit rate. Finally, Sec. \ref{subsec:testfunctions} shows that these subalgebras can be realized, up to an arbitrarily small error, with modes defined by test functions supported in the wedge.

All these results are expressed through two objects. The first is a probability measure that describes how the excitation is distributed over boost frequencies. Let $\mu^{h}(B)=\|E_K(B)h\|^{2}$ be the spectral measure of $K$ in $h$, where $E_K(B)$ is the spectral projection of $K$ onto a Borel set $B\subset\mathbb{R}$ \cite{ReedSimonI}. For a vector of the wedge, the weights at $k$ and $-k$ are not independent, since the modular structure fixes the weight at $-k$ in terms of the weight at $k$ through the Boltzmann factor $e^{-2\pi k}$, as shown in Appendix \ref{app:jensen:regional}. It is therefore enough to keep track of $|k|$, and we fold the measure onto positive frequencies, $\rho_h(B)=\mu^{h}(B)+\mu^{h}(-B)$ for $B\subset(0,\infty)$.

We then change variables to
\begin{equation}
u=\tanh^{2}(\pi k)\in[0,1),
\label{eq:uvariable}
\end{equation}
which is the square of the one-particle modular filter $\tanh(\pi K)$ discussed after Eq. \eqref{eq:modularQFI}, and we denote by $\nu_h$ the image of $\rho_h$ under this change of variables. Its total mass is $\|h\|^{2}$, and for $h\neq0$ we write $p_h=\nu_h/\|h\|^{2}$ for the associated probability measure on $[0,1)$. By the discussion after Eq. \eqref{eq:polarizer}, values of $u$ close to $0$ correspond to low boost frequencies, which are strongly affected by the restriction to the wedge, while values close to $1$ correspond to high boost frequencies, which are almost unaffected by it.

The second object is the function
\begin{equation}
g(a,b)=1-\frac{(1-a)(1-b)}{1-ab},\qquad a,b\in[0,1).
\label{eq:gfunction}
\end{equation}
It is symmetric, takes values in $[0,1]$, and is non-decreasing, convex and $1$-Lipschitz in each argument, as shown in Appendix \ref{app:bands:g}. Its arguments will be values of the variable $u$, and it describes the action of the modular filter on the pairs of boost frequencies probed by the excitation, discussed at the end of Sec. \ref{subsec:excitation}. Two particular values will be used below, namely $g(a,a)=2a/(1+a)$ and $g(a,0)=a$. Moreover, $g(a,b)\to1$ when either argument tends to $1$.

In the language of Sec. \ref{sec:overview}, $u$ is the squared purity of a thermal mode at the Unruh temperature, as shown in Sec. \ref{subsec:unruh}, and $p_h$ is the continuous spectrum resolved by the local algebra. A finite set of modes replaces $p_h$ by a discrete measure, and for the band subalgebras of Sec. \ref{subsec:bands} this replacement is an average over each band. Since $g$ is convex in each argument, this averaging can only lose information, and the loss is the Jensen gap quantified in Secs. \ref{subsec:bands} and \ref{subsec:purity}. We start with the representation that underlies all the results.

\subsection{Jensen representation}
\label{subsec:jensen}

We begin with the result that underlies all the others. It provides the explicit benchmark required by question (i) of Sec. \ref{subsec:problem}, and it shows that the quantum Fisher information of every finite-mode subalgebra that contains the excitation has the same structure as the regional value.

\begin{theorem}[Jensen representation]
\label{thm:jensen}
For every $h\in\HW$,
\begin{equation}
\FQ_{\M(W)}(h)=2\iint g\,d\nu_h\,d\nu_h .
\label{eq:jensenRegional}
\end{equation}
If $V\subset\HW$ is finite-dimensional and symplectic with $h\in V$, then
\begin{equation}
\begin{split}
\FQ_{\R(V)}(h)&=2\iint g\,d\nu_{V,h}\,d\nu_{V,h},\\
\nu_{V,h}&=\sum_{j}H_j\,\delta_{s_j^{2}},
\end{split}
\label{eq:jensenModal}
\end{equation}
where $s_j$ are the distinct singular values of $A_V$ and $H_j$ are the corresponding weights of $h$, defined in Sec. \ref{subsec:modal}.
\end{theorem}

The proof is given in Appendix \ref{app:jensen}, and its main steps are the following. In the regional case, the vector $G_h\Omega$ lies in the two-particle subspace, where the modular filter of Eq. \eqref{eq:modularQFI} becomes $\tanh[\pi(k+l)]$, with $k$ and $l$ the boost frequencies of the two particles. The relation between the weights at $\pm k$ allows one to fold the resulting double integral onto positive frequencies, and the addition formula of the hyperbolic tangent turns the integrand into $g(u,u')$. In the modal case, the same function emerges from the Gaussian formula for the quantum Fisher information \cite{Monras2013,Banchi2015}, evaluated in the normal modes of $V$. This coincidence has a structural reason. The subspace $V$ is itself a standard subspace of the finite-dimensional space $V+iV$, so that $\R(V)$ has a modular structure of the same kind as $\M(W)$, with a one-particle modular operator $e^{-2\pi K_V}$. The only difference is that $K_V$ has a discrete spectrum $\pm k_j$, with $\tanh(\pi k_j)=s_j$, while the spectrum of $K$ is continuous. The computation of the regional case therefore applies to $\R(V)$ without changes, as shown in Appendix \ref{app:jensen:modal}. This makes precise the observation at the end of Sec. \ref{subsec:modal} that $\tanh(\pi k)$ and $s_j$ play the same role for the wedge and for $V$.

Let us now discuss the content of Theorem \ref{thm:jensen}. Both measures have total mass $\|h\|^{2}$, and writing $p_{V,h}=\nu_{V,h}/\|h\|^{2}$ the two results read
\begin{equation}
\frac{\FQ_{\M(W)}}{2\|h\|^{4}}=\iint g\,dp_h\,dp_h,\qquad\frac{\FQ_{\R(V)}}{2\|h\|^{4}}=\iint g\,dp_{V,h}\,dp_{V,h}.
\label{eq:jensenNormalized}
\end{equation}
Since $2\|h\|^{4}$ is the global value of Eq. \eqref{eq:globalQFI}, the left-hand sides are the fractions of the global information that survive the restriction, and Eq. \eqref{eq:jensenNormalized} shows that these fractions are averages of $g$ over two independent draws of $u$. In this sense, $g(u,u')$ can be read as the fraction of the global information that a pair of spectral components at $u$ and $u'$ retains after the restriction to the wedge. The particular values of $g$ make this reading concrete. Since $g(a,b)\to1$ when either argument tends to $1$, a pair with one component at very high boost frequency loses nothing, and if all the spectral weight of $h$ were at $u\to1$ the restriction to the wedge would cost nothing. Since $g(a,0)=a$, a pair with one component at very low boost frequency retains only the fraction set by the other component.

In the modal case, the continuous distribution $p_h$ is replaced by atoms at $s_j^{2}$ with weights $H_j/\|h\|^{2}$. Each normal mode of $V$ thus behaves, from the point of view of parameter estimation, as if the spectral content of $h$ assigned to it were concentrated at the single value $u=s_j^{2}$. The comparison between a type III factor and a type I factor is therefore reduced to the comparison between two probability measures on the unit interval, one continuous and one discrete.

\begin{figure*}[!]
\centering
\includegraphics[width=0.9\textwidth]{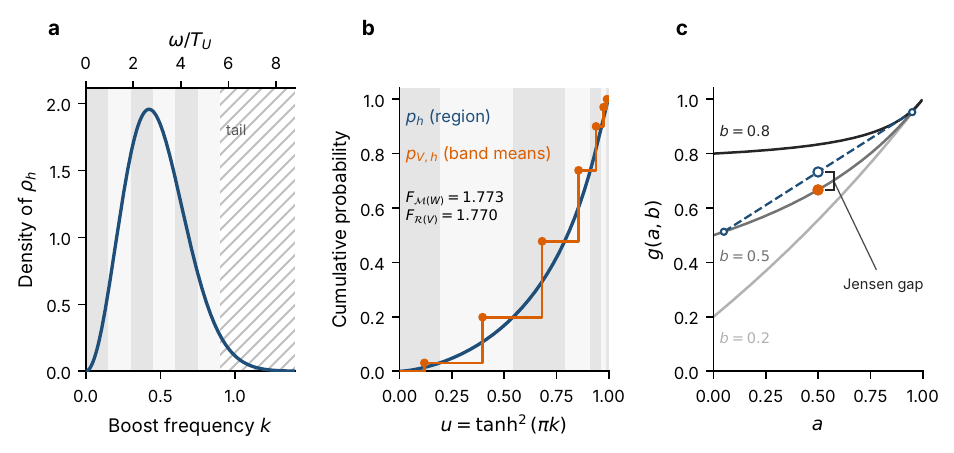}
\caption{Jensen structure of the regional quantum Fisher information. (a) Density of the folded spectral measure $\rho_h$ in boost frequency $k$, proportional to $k^{2}e^{-k^{2}/0.18}$, partitioned into six bands of width $\delta=0.15$ below the cutoff $\kappa=0.9$. The hatched region is the tail beyond $\kappa$, which forms a seventh band, so that the band subspace has seven modes. The upper axis shows the proper frequency in units of the Unruh temperature, $\omega/T_U=2\pi k$. (b) Cumulative distribution functions of the probability measure $p_h$ (solid) and of the discrete measure $p_{V,h}$ of the band subspace (staircase), which places one atom at the conditional mean of $u=\tanh^{2}(\pi k)$ in each band. The corresponding values are $\FQ_{\M(W)}=1.773$ and $\FQ_{\R(V)}=1.770$. (c) The function $g(\cdot,b)$ of Eq. \eqref{eq:gfunction} for $b=0.2$, $0.5$ and $0.8$. For $b=0.5$, two values $a_1$ and $a_2$ (open circles on the curve) are averaged with equal weights. The open circle on the dashed chord is the average $\tfrac12[g(a_1,b)+g(a_2,b)]$, while the filled circle on the curve is the value $g(\tfrac12(a_1+a_2),b)$ at their mean. The vertical distance between the two is the Jensen gap, which is positive because $g(\cdot,b)$ is convex, and it is the information lost when a band is replaced by its conditional mean. For these parameters the bound of Eq. \eqref{eq:bandBound} exceeds the global value $2\|h\|^{4}$ and is therefore not informative. The figure illustrates the Jensen structure, while the bounds are compared with the actual gaps in Fig. \ref{fig:convergence}. Here and in Figs. \ref{fig:convergence} and \ref{fig:unruh}, the spectral profile is the density of the folded measure $\rho_h$ of Sec. \ref{sec:results} with respect to $k$, normalized so that $\|h\|=1$. The profiles are illustrative and are not computed from specific test functions, but every such density is realized by a vector $h\in\HW$, as shown in Appendix \ref{app:jensen:regional}.}
\label{fig:jensen}
\end{figure*}

It should be stressed that Theorem \ref{thm:jensen} holds for every finite-dimensional symplectic subspace $V\subset\HW$ that contains $h$, but for a general $V$ it establishes no relation between $p_h$ and $p_{V,h}$. In that case the inequality $\FQ_{\R(V)}\le\FQ_{\M(W)}$ follows only from monotonicity under inclusion, and the theorem gives no estimate of the difference. A much stronger statement holds for subspaces built from bands of boost frequency, for which $p_{V,h}$ is obtained from $p_h$ by averaging over each band, and the difference becomes a Jensen gap, as we show in Sec. \ref{subsec:bands}. This structure is illustrated in Fig. \ref{fig:jensen}. Before turning to the band construction, we use Theorem \ref{thm:jensen} to analyze the most basic measurement available to the local observer.

\subsection{Homodyne detection of a single field}
\label{subsec:homodyne}

The most basic measurement available to the local observer is the sharp measurement of a single smeared field $\phi(g)$ with $g\in\HW$. By the discussion of Sec. \ref{subsec:freefield}, $\phi(g)$ is a quadrature of the mode defined by $g$, and its sharp measurement corresponds to a homodyne measurement of one local mode \cite{Weedbrook2012,Serafini2017}. In the state $\xi_\theta$ the outcome is a centered Gaussian random variable, and by Eq. \eqref{eq:heisenberg} its variance is $\|g+\theta\,\sigma(h,g)h\|^{2}$. The parameter is therefore encoded only in the variance of the outcome, and the question is which local mode $g$ makes this variance most sensitive to $\theta$.

\begin{proposition}[Single-field homodyne]
\label{prop:homodyne}
Let $F_{\mathrm{hom}}(h)$ be the largest classical Fisher information obtained from a sharp measurement of a single field $\phi(g)$ with $g\in\HW$. Then $F_{\mathrm{hom}}(h)=2\|h\|^{2}\|\tanh(\pi K)h\|^{2}$ and
\begin{equation}
F_{\mathrm{hom}}(h)\le\FQ_{\M(W)}(h)\le2F_{\mathrm{hom}}(h).
\label{eq:homodyneBounds}
\end{equation}
For $h\neq0$ both inequalities are strict, and the constants $1$ and $2$ cannot be improved.
\end{proposition}

The proof is given in Appendix \ref{app:homodyne}, and the result becomes transparent in the language of Theorem \ref{thm:jensen}. Since $\|\tanh(\pi K)h\|^{2}=\bar u\|h\|^{2}$, with
\begin{equation}
\bar u=\int u\,dp_h(u),
\label{eq:ubar}
\end{equation}
the single-field value is $F_{\mathrm{hom}}=2\|h\|^{4}\bar u$, so that the fraction of the global information it recovers is the mean of $u$. The regional fraction, on the other hand, is the mean of $g(u,u')$ by Eq. \eqref{eq:jensenNormalized}. The bounds of Eq. \eqref{eq:homodyneBounds} then follow from the elementary inequalities $\tfrac12(a+b)\le g(a,b)\le a+b$. For a smearing function concentrated around a single value $u_0$, the ratio $F_{\mathrm{hom}}/\FQ_{\M(W)}$ tends to $u_0/g(u_0,u_0)=(1+u_0)/2$. It approaches $1/2$ for low boost frequencies, $u_0\to0$, and $1$ for high boost frequencies, $u_0\to1$, which shows that both constants are sharp. A single homodyne measurement therefore always recovers more than half of the regional quantum Fisher information, whatever the smearing function, and it recovers almost all of it when the excitation lies at high boost frequencies.

The optimal field is $\phi(g)$ with $g$ proportional to $\hat h\pm\widehat{Ah}$, where hats denote normalized vectors. In the language of Sec. \ref{subsec:local}, the best local quadrature is an equal superposition of the mode $h$ itself and of its partner $Ah$, which is the part of the conjugate quadrature $ih$ that remains inside the wedge. It is instructive to compare this with the coherent case. For the coherent excitations of Ref. \cite{FrobMuch2026}, a sharp measurement of the field $\phi(g)$ with $g=\pm\Pi_0ih$, where $\Pi_0$ is the real-orthogonal projection onto the standard subspace of the region, attains the regional quantum Fisher information \cite[Proposition~5.2]{FrobMuch2026}. For the wedge $\Pi_0ih=E_Wih=Ah$, so that in the coherent case the optimal field is the partner $\phi(Ah)$ alone, and nothing is lost. For the quadratic excitation the same partner appears, but the optimal field must also contain $h$, because the information is carried by the covariance of the field rather than by its mean, and part of the regional value is no longer accessible to a single field.

Since the quantum Fisher information does not depend on $\theta$, the optimization has been carried out at $\theta=0$. At another working point $\theta_0$, the optimal measurement is obtained by conjugating the one above with $e^{i\theta_0G_h}$, which leaves its classical Fisher information unchanged. All the classical Fisher informations of measurements given below refer to measurements adapted in this way to the working point, as discussed in Appendix \ref{app:homodyne:workingpoint}.

\subsection{The one-mode subalgebra}
\label{subsec:onemode}

The optimal field of Proposition \ref{prop:homodyne} and the generator $G_h$ are both affiliated with the Weyl algebra of the symplectic subspace spanned by $h$ and $Ah$. This algebra is therefore the natural one-mode subalgebra associated with the excitation, and its quantum Fisher information follows directly from Theorem \ref{thm:jensen}.

\begin{corollary}[One-mode subalgebra]
\label{cor:onemode}
Let $h\in\HW$ be non-zero, let $V_1=\operatorname{span}_{\mathbb{R}}\{h,Ah\}$ and let $\bar u$ be given by Eq. \eqref{eq:ubar}. Then $A_{V_1}^{2}=-\bar u\,\mathds{1}$, and
\begin{equation}
\FQ_{\R(V_1)}(h)=\frac{4\|h\|^{4}\,\bar u}{1+\bar u}.
\label{eq:onemode}
\end{equation}
Moreover, for every two-dimensional symplectic subspace $V\subset\HW$ with $h\in V$, one has $\FQ_{\R(V)}(h)\le\FQ_{\R(V_1)}(h)$, with equality only for $V=V_1$.
\end{corollary}

The proof is given in Appendix \ref{app:jensen:onemode}. The subspace $V_1$ describes a single mode with squared purity $s^{2}=\bar u$, so that, in the sense discussed after Eq. \eqref{eq:jensenNormalized}, it sees the whole spectral content of $h$ concentrated at its mean value. This is the case of a single band in the construction of Sec. \ref{subsec:bands}. The second part of the corollary shows that $\R(V_1)$ is the best one-mode Weyl subalgebra that contains the excitation. The reason is that for any other two-dimensional $V$ containing $h$ the compressed operator satisfies $A_Vh=P_VAh$, so that the squared purity of the mode, $\|P_VAh\|^{2}/\|h\|^{2}$, can only be smaller than $\bar u$, while the quantum Fisher information of a single mode increases with its purity. The condition $h\in V$ is not a restriction, since every finite-mode Weyl subalgebra that contains the encoding unitaries $e^{i\theta G_h}$ satisfies it, as shown in Appendix \ref{app:jensen:onemode}. Finally, $F_{\mathrm{hom}}=2\|h\|^{4}\bar u\le\FQ_{\R(V_1)}$, since $1+\bar u\le2$, as it must be because the optimal single-field measurement belongs to $\R(V_1)$.

How much of the regional value does this single mode capture? Combined with an elementary upper bound on the regional value, Corollary \ref{cor:onemode} shows that the answer does not depend much on the spectral content of $h$.

\begin{corollary}[Universal one-mode fraction]
\label{cor:eightninths}
For every non-zero $h\in\HW$,
\begin{equation}
\FQ_{\M(W)}(h)<2\|h\|^{4}\,\bar u\,(2-\bar u)=(2-\bar u)\,F_{\mathrm{hom}}(h),
\label{eq:upperubar}
\end{equation}
and consequently
\begin{equation}
\frac{\FQ_{\R(V_1)}(h)}{\FQ_{\M(W)}(h)}>\frac{2}{(1+\bar u)(2-\bar u)}\ge\frac89 .
\label{eq:eightninths}
\end{equation}
The constant $8/9$ cannot be improved.
\end{corollary}

The proof, given in Appendix \ref{app:homodyne:eightninths}, rests on the elementary inequality $g(a,b)\le a+b-ab$, whose average over $p_h\otimes p_h$ is $\bar u(2-\bar u)$. Equation \eqref{eq:upperubar} refines the upper bound of Eq. \eqref{eq:homodyneBounds}, since $2-\bar u<2$, and the minimum of $2/[(1+\bar u)(2-\bar u)]$ is attained at $\bar u=\tfrac12$. The constant is approached when $p_h$ splits its weight equally between very low and very high boost frequencies, which is the situation in which a single mode, characterized by the single value $\bar u$, is least representative of the spectrum. By the second part of Corollary \ref{cor:onemode}, the constant $8/9$ is also sharp for the class of all one-mode Weyl subalgebras $\R(V)$ with $h\in V\subset\HW$. In the language of Sec. \ref{sec:overview}, an instrument with a single channel already resolves more than $8/9$ of the information, and the finer channels considered below only reduce the remaining fraction.

\subsection{Heterodyne and general-dyne detection of the mode}
\label{subsec:generaldyne}

By Proposition \ref{prop:homodyne}, homodyne detection loses up to one half of the regional value when the excitation lies at low boost frequencies, while by Corollary \ref{cor:eightninths} the one-mode subalgebra loses at most $1/9$ of it. It is natural to ask whether a Gaussian measurement of the mode $V_1$ can close part of this difference. The family restricted to $\R(V_1)$ is a one-mode Gaussian model with vanishing first moments and constant symplectic eigenvalue, an isothermal model in the terminology of Ref. \cite{Monras2013}. For such models the Fisher information of the best homodyne measurement equals $(1+\bar u)/2$ times the quantum value \cite{Monras2013}, which is $2\|h\|^{4}\bar u=F_{\mathrm{hom}}(h)$. On $\mathcal{R}(V_1)$ the optimal single-field measurement is therefore the best homodyne measurement. Heterodyne detection samples both quadratures of the mode at once and is not of this type. Its Fisher information is given by the following result.

\begin{corollary}[Heterodyne detection of the one-mode subalgebra]
\label{cor:heterodyne}
Let $h\in\HW$ be non-zero, and let $F_{\mathrm{het}}(h)$ be the classical Fisher information of heterodyne detection of the mode $V_1$ of Corollary \ref{cor:onemode}. Then
\begin{equation}
F_{\mathrm{het}}(h)=\frac{4\|h\|^{4}\,\bar u}{(1+\sqrt{\bar u})^{2}},
\label{eq:heterodyne}
\end{equation}
so that $F_{\mathrm{het}}(h)>F_{\mathrm{hom}}(h)$ if and only if $\bar u<(\sqrt2-1)^{2}=3-2\sqrt2\approx0.172$. Moreover,
\begin{equation}
\frac{F_{\mathrm{het}}(h)}{\FQ_{\M(W)}(h)}>\frac{2}{(1+\sqrt{\bar u})^{2}(2-\bar u)},\qquad\frac{\max\{F_{\mathrm{hom}}(h),F_{\mathrm{het}}(h)\}}{\FQ_{\M(W)}(h)}>\frac{1}{2\sqrt2-1}\approx0.547.
\label{eq:heterodyneBounds}
\end{equation}
The constant $1/(2\sqrt2-1)$ cannot be improved, and $F_{\mathrm{het}}(h)/\FQ_{\M(W)}(h)\to1$ as $\bar u\to0$.
\end{corollary}

The proof is given in Appendix \ref{app:homodyne:heterodyne}. Corollary \ref{cor:heterodyne} shows that the loss of one half of the regional value at low boost frequencies is a property of homodyne detection and not of Gaussian measurements. A strongly mixed mode carries its information in the change of its covariance in both quadratures, and heterodyne detection, which samples both quadratures at the price of one unit of vacuum noise, becomes almost optimal when this added noise is small compared with the thermal noise of the mode. For almost pure modes, on the contrary, the added noise dominates and homodyne detection is better. The constant $1/(2\sqrt2-1)$ is approached when $p_h$ places the weight $1-(\sqrt2-1)^{2}$ at very low and the weight $(\sqrt2-1)^{2}$ at very high boost frequencies. Then $\bar u$ is close to the crossing value $(\sqrt2-1)^{2}$, where the two measurements perform equally well, and the upper bound of Eq. \eqref{eq:upperubar} is almost saturated.

Homodyne and heterodyne detection are the two extreme members of a larger class. A general-dyne measurement of $\R(V_1)$ is a Gaussian measurement whose effects are proportional to the displaced copies of a fixed Gaussian state of the mode, called its seed. Heterodyne detection corresponds to the vacuum seed, and we include the homodyne limit of infinitely squeezed seeds \cite{Weedbrook2012,Serafini2017}. The next result shows that no member of this class does better than the two extremes.

\begin{proposition}[Optimal general-dyne measurement of the one-mode subalgebra]
\label{prop:generaldyne}
Let $h\in\HW$ be non-zero. At the working point, the classical Fisher information of every general-dyne measurement of the mode $V_1$ is at most $\max\{F_{\mathrm{hom}}(h),F_{\mathrm{het}}(h)\}$. This value is attained by heterodyne detection for $\bar u\le(\sqrt2-1)^{2}$ and by the optimal homodyne measurement for $\bar u\ge(\sqrt2-1)^{2}$.
\end{proposition}

The proof, given in Appendix \ref{app:homodyne:generaldyne}, first reduces the problem to pure seeds squeezed along the principal axes of the derivative of the covariance matrix, and then shows that along this one-parameter family the Fisher information has no interior maximum. Together with Corollary \ref{cor:heterodyne}, it follows that the optimal general-dyne measurement of $\R(V_1)$ always recovers more than $1/(2\sqrt2-1)$ of the regional value, and that this constant cannot be improved for this class. Optimal Gaussian measurements in single-mode Gaussian metrology have been characterized for phase estimation by Oh et al. \cite{Oh2019}, who found that the optimal Gaussian setup depends on the displacement, the squeezing and the thermalization of the probe. Proposition \ref{prop:generaldyne} is the analogous statement for the shear family considered here, in which the probe is a thermal mode without displacement or squeezing and the parameter is imprinted by a quadratic generator.

In summary, a single mode already captures more than $8/9$ of the regional value, and its best Gaussian measurement more than $1/(2\sqrt2-1)$ of it. To recover the remaining fraction, the spectral content of $h$ must be resolved by more than one mode, which is the purpose of the band construction to which we now turn.

\subsection{Spectral-band subalgebras}
\label{subsec:bands}

We now turn to the central construction of this work. The one-mode subalgebra of Corollary \ref{cor:onemode} replaces the whole distribution $p_h$ by a single atom at its mean $\bar u$, and the information it loses comes from the spread of $u$ around this mean. A natural way to reduce this spread is to group the spectral components of $h$ into bands of boost frequency and to associate one mode with each band. Inside a narrow band the variable $u=\tanh^{2}(\pi k)$ varies little, and the modal measure is expected to be close to the regional one.

The construction starts from the spectral projections of the boost generator. Given a band $I\subset[0,\infty)$, the projection $E_K(I\cup-I)$ selects the components of $h$ with boost frequencies $\pm k$, $k\in I$. Since the set $I\cup-I$ is symmetric, this projection commutes with the one-particle Tomita operator and maps $\HW$ into itself, as shown in Appendix \ref{app:homodyne:projections}. The normalized vector
\begin{equation}
e_I=\frac{E_K(I\cup-I)h}{\|E_K(I\cup-I)h\|}
\label{eq:bandvector}
\end{equation}
therefore belongs to $\HW$, although it is in general not the vector of a test function of compact support, a point to which we return in Sec. \ref{subsec:testfunctions}. As in Corollary \ref{cor:onemode}, we pair $e_I$ with its partner $f_I=Ae_I/\|Ae_I\|$, and the two vectors span a single mode. Vectors associated with different bands lie in orthogonal spectral subspaces of $K$, so that the modes of different bands are independent, and $h$ itself is a linear combination of the vectors $e_I$. The resulting subspace describes one mode per band, and by Eq. \eqref{eq:jensenModal} each mode contributes an atom at $u=s_I^{2}$ with weight $H_I=\|E_K(I\cup-I)h\|^{2}$.

The key observation, proved in Appendix \ref{app:bands:subspaces}, is that the position of each atom is fixed by the regional measure,
\begin{equation}
s_I^{2}=\frac{1}{H_I}\int_{T(I)}u\,d\nu_h(u),
\label{eq:condmean}
\end{equation}
where $T(I)$ is the image of $I$ under $k\mapsto\tanh^{2}(\pi k)$. In other words, $s_I^{2}$ is the conditional mean of $u$ on the band. In probabilistic terms, if $U$ is a random variable with law $p_h$, the modal measure $p_{V,h}$ is the law of the conditional mean of $U$ given the band that contains it. Since $g$ is convex in each argument and its two arguments are drawn independently in Eq. \eqref{eq:jensenNormalized}, replacing $U$ by its conditional mean can only decrease the average of $g$, by Jensen's inequality. The difference between the regional and modal values is therefore a Jensen gap, and the band construction makes precise the picture of a finite-resolution spectrometer described in Sec. \ref{sec:overview}.

To turn this observation into a bound, two choices must be made. The first is the bandwidth $\delta$, which controls the spread of $u$ inside each band. The second is a cutoff $\kappa$, since a finite number of bands of fixed width cannot cover the whole half-line $[0,\infty)$. The components above the cutoff are not discarded, since $h$ must belong to the mode subspace for $G_h$ to be affiliated with the subalgebra, but they are grouped into a single tail mode.

\begin{theorem}[Spectral-band subalgebras]
\label{thm:bands}
Fix $\kappa>0$ and $n\in\mathbb{N}$, let $\delta=\kappa/n$, and partition $[0,\infty)$ into the bands $I_j=[(j-1)\delta,j\delta)$, $j=1,\dots,n$, and the tail $[\kappa,\infty)$. For each of these bands $I$ with positive $\nu_h$-mass, let $e_I$ be the vector of Eq. \eqref{eq:bandvector} and $f_I=Ae_I/\|Ae_I\|$. The real span $V_{n,\kappa}$ of these vectors is a symplectic subspace of $\HW$ with at most $n+1$ modes that contains $h$, and
\begin{equation}
\begin{split}
0&\le\FQ_{\M(W)}(h)-\FQ_{\R(V_{n,\kappa})}(h)\\
&\le4\pi^{2}e^{2\pi\delta}\delta^{2}\|h\|^{4}\\
&\quad+16\,e^{-2\pi\kappa}\|h\|^{2}\|E_K(|K|\ge\kappa)h\|^{2}.
\end{split}
\label{eq:bandBound}
\end{equation}
The left inequality is strict whenever $h\neq0$. Moreover, for $h\neq0$ the relative error satisfies
\begin{equation}
\frac{\FQ_{\M(W)}(h)-\FQ_{\R(V_{n,\kappa})}(h)}{\FQ_{\M(W)}(h)}\le2\pi^{2}e^{2\pi\delta}\delta^{2}+16\,e^{-2\pi\kappa}.
\label{eq:bandBoundRel}
\end{equation}
\end{theorem}

The proof is given in Appendix \ref{app:bands}, and the two terms of Eq. \eqref{eq:bandBound} correspond to the two choices made above. The first term is controlled by the bandwidth and measures the spread of $u$ inside each band. It is quadratic in $\delta$ because a Jensen gap is of second order in the fluctuations around the mean, being approximately proportional to the second derivative of $g$ times the variance of $u$ in the band. The second term is controlled by the cutoff, and it is suppressed exponentially because, as discussed after Eq. \eqref{eq:polarizer}, components with large boost frequency are almost unaffected by the restriction to the wedge. Grouping them into a single mode therefore costs little.

The relative bound of Eq. \eqref{eq:bandBoundRel} shows that the same control holds for the fraction of the regional value that is lost, uniformly in $h$. This is not evident at first sight, since $\FQ_{\M(W)}/\|h\|^{4}$ becomes arbitrarily small when $p_h$ concentrates near $u=0$. The reason is that the curvature of $g(\cdot,b)$ is proportional to $b$, so that the Jensen gap is proportional to $\bar u$, while by Proposition \ref{prop:homodyne} the regional value is at least $2\|h\|^{4}\bar u$.

Finally, the gap never vanishes for $h\neq0$. Since $K$ has absolutely continuous spectrum, the distribution of $u$ inside every band has a non-zero spread, so that no band subalgebra reproduces the regional value exactly. Theorem \ref{thm:jensen} alone does not decide whether some other finite-mode subalgebra containing $h$ could attain it. As we show in Sec. \ref{subsec:mechanism}, no finite-mode subalgebra is invariant under the modular flow, which is a structural condition that guarantees a lossless restriction. Since this condition is sufficient but not necessary, the question remains open for finite-mode subalgebras that are not built from bands.

Theorem \ref{thm:bands} concerns a single partition. In order to describe the field with more and more modes, it is natural to ask whether the bands can be refined in a way that keeps the subalgebras nested, so that adding modes never discards the modes already present. This requires two conditions. Each band of a given level must be a union of bands of the next level, and the tail of a given level must split into bands and a new tail. A dyadic choice of bands satisfies both. Moreover, it allows the two terms of Eq. \eqref{eq:bandBound} to decrease at the same rate, by halving the bandwidth while increasing the cutoff linearly, so that $\delta_m^{2}$ and $e^{-2\pi\kappa_m}$ are both proportional to $4^{-m}$.

\begin{corollary}[Nested hierarchy]
\label{cor:nested}
For $m\ge1$ let $\delta_m=\ln2/(\pi2^{m})$ and $\kappa_m=m\ln2/\pi$, and let $\N_m=\R(V_{m2^{m},\kappa_m})$. Then $\N_1\subset\N_2\subset\cdots\subset\M(W)$, $\N_m$ has at most $m2^{m}+1$ modes, $\FQ_{\N_m}(h)$ is non-decreasing in $m$, and for every non-zero $h\in\HW$
\begin{equation}
\begin{split}
0&<\FQ_{\M(W)}(h)-\FQ_{\N_m}(h)\le\frac{8\ln^{2}2+16}{4^{m}}\,\|h\|^{4},\\
&\frac{\FQ_{\M(W)}(h)-\FQ_{\N_m}(h)}{\FQ_{\M(W)}(h)}\le\frac{4\ln^{2}2+16}{4^{m}}.
\end{split}
\label{eq:nestedBound}
\end{equation}
Consequently there is a nested family of type I subalgebras $\N_{(N)}\subset\M(W)$ with at most $N$ modes such that the error is at most $C(\ln N)^{2}N^{-2}\|h\|^{4}$ for all $N\ge3$, with a universal constant $C$ given in Appendix \ref{app:bands:dyadic}.
\end{corollary}

\begin{figure*}[h]
\centering
\includegraphics[width=0.95\textwidth]{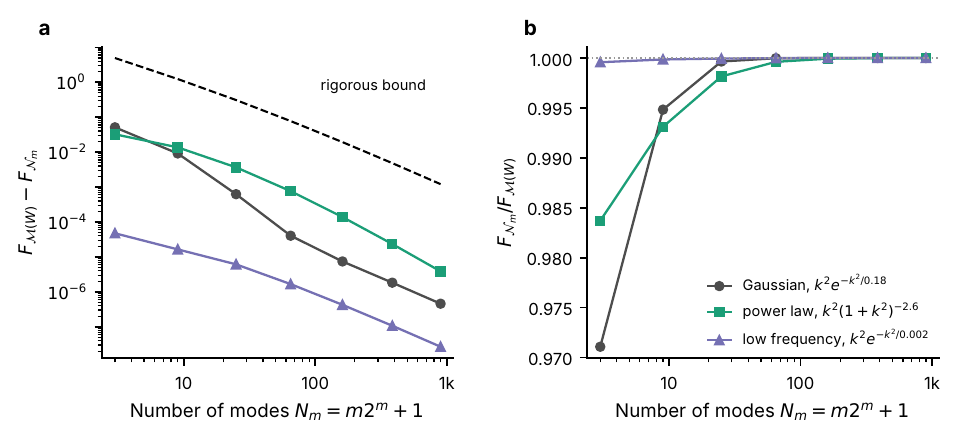}
\caption{Convergence of the nested band hierarchy of Corollary \ref{cor:nested}. (a) Gap between the regional and modal quantum Fisher information as a function of the number of modes $N_m=m2^{m}+1$ of level $m=1,\dots,7$, for three illustrative normalized spectral profiles: Gaussian $k^{2}e^{-k^{2}/0.18}$ (circles), power law $k^{2}(1+k^{2})^{-2.6}$ (squares) and low frequency $k^{2}e^{-k^{2}/0.002}$ (triangles). Every band has positive weight for these profiles, so that $N_m$ is the number of modes, although for the low-frequency profile at $m=6,7$ the weights of the highest bands lie far below double precision and these bands do not contribute numerically. The dashed line is the bound $(8\ln^{2}2+16)/4^{m}$ of Eq. \eqref{eq:nestedBound}. (b) Ratio $\FQ_{\N_m}/\FQ_{\M(W)}$ for the same hierarchies, which is non-decreasing in $m$. Band weights and conditional means are computed by Gauss-Legendre quadrature, with the tail band integrated to infinity and without an additional numerical high-frequency truncation, and the modal values follow from Eq. \eqref{eq:jensenModal}. The function $g$ is evaluated in the variable $1-u=\operatorname{sech}^{2}(\pi k)$, which avoids cancellations near $u=1$. The regional values are Richardson extrapolations of fine partitions and agree with the extrapolation from coarser partitions to better than $10^{-13}$. This agreement indicates numerical stability rather than providing a rigorous error bound, and it lies far below the smallest gap shown.}
\label{fig:convergence}
\end{figure*}

The rate in terms of the number of modes follows directly from Eq. \eqref{eq:nestedBound}. Level $m$ has $N_m\approx m2^{m}$ modes, so that $m\approx\log_2N_m$ and $4^{-m}=(2^{m})^{-2}\approx(\log_2N_m)^{2}/N_m^{2}$. The logarithmic factor comes from the uniform bandwidth in boost frequency. With bands of equal width $\delta_m$, the cutoff must grow with the level for the tail term to keep pace with the bulk term, and the bands needed to cover the growing range $[0,\kappa_m)$ account for the factor $m$ in the number of modes.

Two remarks help to put Corollary \ref{cor:nested} in perspective. First, Eq. \eqref{eq:nestedBound} is a guaranteed upper bound and not an asymptotic law, and the number of modes it refers to is the largest possible one. For a profile whose spectral support is bounded, such as those realized by the vectors of Appendix \ref{app:jensen:regional}, which need not come from test functions of compact support, the bands beyond the support carry no weight, and the number of modes that are actually present grows only as $2^{m}$. Second, the bound is not expected to be tight. In Fig. \ref{fig:convergence} we compare it with the gap computed for three spectral profiles. Over the levels shown, the gap decreases by a factor between about $2$ and $16$ from one level to the next, approaching the factor $4$ of the bound for the Gaussian and low-frequency profiles, while the bound overestimates the gap by about two to five orders of magnitude.

The logarithm in the rate is therefore a feature of the choice of equal bandwidths, and not of the problem itself. As we show in the next subsection, it disappears when the bands are adapted to the purity of the modes they collect.

\subsection{Bands adapted to the purity}
\label{subsec:purity}

Bands of equal width in boost frequency are natural from the point of view of an accelerated observer, as discussed in Sec. \ref{sec:interpretation}, but they are not adapted to the function $g$. The Jensen gap of a band is approximately the curvature of $g$ times the variance of $u$ in the band, and by Eq. \eqref{eq:C2} the curvature of $g(\cdot,b)$, in the worst case over the second argument $b$, grows as $1/(1-u)$ when $u$ approaches $1$. It is therefore advantageous to use bands that are narrow in $u$ close to $u=1$ and wider elsewhere, in such a way that the product of the curvature and the variance is approximately the same for all bands. Bands of equal width in the variable $(1-u)^{1/2}=\operatorname{sech}(\pi k)$ have this property. Since $u$ is the squared purity $s^{2}$ of a thermal mode at the Unruh temperature, as recalled at the beginning of this section, this variable is $(1-s^{2})^{1/2}$, so that the bands are adapted to the purity of the modes they collect.

\begin{theorem}[Purity-adapted bands]
\label{thm:purity}
Let $N\ge1$, define $0=\kappa_0<\kappa_1<\dots<\kappa_{N-1}<\kappa_N=\infty$ by $\operatorname{sech}(\pi\kappa_j)=1-j/N$ for $j=0,\dots,N-1$, and consider the bands $I_j=[\kappa_{j-1},\kappa_j)$, $j=1,\dots,N$. Let $V^{\mathrm{p}}_N$ be the real span of the vectors $e_I$ and $f_I$ of Theorem \ref{thm:bands} for the bands with positive $\nu_h$-mass. Then $V^{\mathrm{p}}_N$ is a symplectic subspace of $\HW$ with at most $N$ modes that contains $h$, and for every non-zero $h\in\HW$
\begin{equation}
\begin{split}
0&<\FQ_{\M(W)}(h)-\FQ_{\R(V^{\mathrm{p}}_N)}(h)\le\frac{9\,\bar u\,\|h\|^{4}}{N^{2}}\le\frac{9\|h\|^{4}}{N^{2}},\\
&\frac{\FQ_{\M(W)}(h)-\FQ_{\R(V^{\mathrm{p}}_N)}(h)}{\FQ_{\M(W)}(h)}\le\frac{9}{2N^{2}}.
\end{split}
\label{eq:purityBound}
\end{equation}
The subalgebras $\mathcal{P}_m=\R(V^{\mathrm{p}}_{2^{m}})$, $m\ge0$, satisfy $\R(V_1)=\mathcal{P}_0\subset\mathcal{P}_1\subset\cdots\subset\M(W)$. Consequently, the nested family $\mathcal{P}_{(N)}=\mathcal{P}_{m}$, with $2^{m}\le N<2^{m+1}$, has at most $N$ modes and satisfies, for every $N\ge1$,
\begin{equation}
\FQ_{\M(W)}-\FQ_{\mathcal{P}_{(N)}}\le\frac{36\|h\|^{4}}{N^{2}},\qquad\frac{\FQ_{\M(W)}-\FQ_{\mathcal{P}_{(N)}}}{\FQ_{\M(W)}}\le\min\Big\{\frac19,\frac{18}{N^{2}}\Big\}.
\label{eq:purityNested}
\end{equation}
\end{theorem}

The proof is given in Appendix \ref{app:bands:purity}. Compared with Corollary \ref{cor:nested}, Theorem \ref{thm:purity} improves the construction in three respects. First, the error decreases as $N^{-2}$ without a logarithmic factor, and the constants are small. The relative bound holds uniformly in $h\neq0$, while the absolute bound holds uniformly for fixed $\|h\|$, as it must, since the gap scales as $\|h\|^{4}$ under $h\mapsto\lambda h$. Second, no separate cutoff is needed. The last band $I_N=[\kappa_{N-1},\infty)$ plays the role of the tail, and since $\operatorname{sech}(\pi\kappa_{N-1})=1/N$, its lower edge grows only as $\kappa_{N-1}\approx\ln(2N)/\pi$, that is, $\omega_c/T_U\approx2\ln(2N)$. The bands become wider in $k$ at high frequency, where the modes are almost pure and the function $g$ is almost flat, and a single mode covers the whole tail. Third, the coarsest level of the hierarchy is the one-mode subalgebra of Corollary \ref{cor:onemode}, so that Corollary \ref{cor:eightninths} and Eq. \eqref{eq:purityBound} combine into the relative bound of Eq. \eqref{eq:purityNested}. A single mode loses at most $1/9$ of the regional value, and each refinement reduces the loss further.

For a given profile, the bounds may be far from the actual gap. For the Gaussian profile of Fig. \ref{fig:jensen}, for instance, the gap with $N=64$ purity-adapted bands is about $2.7\times10^{-5}$, while Eq. \eqref{eq:purityBound} gives $1.6\times10^{-3}$. It is then natural to ask whether the order $N^{-2}$ itself could be improved. The next result shows that, in the worst case over $h$, it cannot.

\begin{proposition}[Optimality of the order]
\label{prop:lowerbound}
For every $N\ge1$, let $\ell_N=(2N-1)/N^{2}$. Then
\begin{equation}
\sup_{h\in\HW\setminus\{0\}}\frac{\FQ_{\M(W)}(h)-\FQ_{\R(V^{\mathrm{p}}_N)}(h)}{\FQ_{\M(W)}(h)}\ge\frac{\ell_N^{2}}{(2+\ell_N)^{2}}\ge\frac{1}{(2N+1)^{2}}.
\label{eq:lowerbound}
\end{equation}
This lower bound is obtained from vectors $h$ whose spectral weight lies in the lowest purity-adapted band, for which $V^{\mathrm{p}}_N$ reduces to the one-mode subspace $V_1$. Moreover, for every $N\ge2$,
\begin{equation}
\sup_{h\in\HW,\ \|h\|=1}\Big[\FQ_{\M(W)}(h)-\FQ_{\R(V^{\mathrm{p}}_N)}(h)\Big]\ge\frac{27}{77N^{2}},
\label{eq:lowerboundAbs}
\end{equation}
and this lower bound is obtained from vectors whose spectral weight lies in the band $I_{N-1}$.
\end{proposition}

The proof is given in Appendix \ref{app:bands:lower}. The mechanism behind both bounds is the same. The vectors used in the proof concentrate the excitation near the two ends of a single band, so that all the other bands carry no weight, $V^{\mathrm{p}}_N$ reduces to $V_1$, and the single occupied mode averages two different values of $u$. Proposition \ref{prop:lowerbound} therefore concerns the uniformity of Eq. \eqref{eq:purityBound} in $h$. For every $N$ there are excitations for which the construction, although defined with $N$ bands, uses a single occupied mode, and for which the error is of order $N^{-2}$. For $N=1$, Eq. \eqref{eq:lowerbound} gives $1/9$, in agreement with the sharp constant of Corollary \ref{cor:eightninths}. Together with Eq. \eqref{eq:purityBound}, the worst-case relative error of the purity-adapted construction lies between $1/(2N+1)^{2}$ and $9/(2N^{2})$, and for $\|h\|=1$ and $N\ge2$ the worst-case absolute error lies between $27/(77N^{2})$ and $9/N^{2}$.

The proposition does not describe the decay of the gap for a fixed $h$ that occupies many bands, which can instead be examined numerically. For the Gaussian profile of Fig. \ref{fig:jensen} and $N=2^{m}$ purity-adapted bands, the relative gap decreases by a factor between $3.9$ and $4.0$ at each doubling for $16\le N\le128$, and $N^{2}$ times the relative gap stays close to $0.062$, so that the order $N^{-2}$ is also observed for this fixed $h$. For the power-law profile of Fig. \ref{fig:convergence} the decay is slightly faster in the same range. Whether the order $N^{-2}$ can be improved by finite-mode subalgebras of a different kind is left open.

The two constructions are complementary. Bands of equal width in boost frequency have a direct thermal reading, since their bound is expressed through the ratio between the bandwidth and the Unruh temperature, as shown in Sec. \ref{subsec:thermalbands}. Purity-adapted bands are better suited to the function $g$, and they give the sharper control on the number of modes in the worst case over $h$. For a given profile, however, the actual gaps of the two constructions are not ordered in general. For the low-frequency profile of Fig. \ref{fig:convergence}, almost all of the spectral weight lies in the lowest purity-adapted band for $N\le8$, and the relative gap stays close to $4.9\times10^{-4}$ for these values of $N$. With $N=64$ purity-adapted bands it is about $6.5\times10^{-5}$, while the $65$ modes of the level $m=4$ of Corollary \ref{cor:nested} give about $1.5\times10^{-5}$. In both constructions, however, the band vectors are obtained from spectral projections of $K$ and need not come from test functions of compact support, a point that we now address.

\subsection{Realization by test functions}
\label{subsec:testfunctions}

The band vectors $e_I$ and $f_I$ belong to $\HW$, but they are not in general the one-particle vectors of test functions with compact support. The reason is that the spectral projections $E_K(I\cup-I)$ are functions of the boost generator, and they act non-locally in spacetime. Applied to the vector of a test function supported in a bounded region of the wedge, they produce a vector that is still localized in $W$, in the sense that it belongs to $\HW$, but that need not be the vector of any test function of compact support. From a physical point of view, however, a mode that can be prepared or measured by a localized apparatus should be defined by a smooth function supported in a bounded region, as discussed after Eq. \eqref{eq:smearedfield}. It is therefore desirable to know that the precision of the band subalgebras can also be reached with such modes. The following lemma shows that this is the case.

\begin{lemma}[Test-function realization]
\label{lem:testfunctions}
Let $h=[f]$ with $f\in C_c^{\infty}(W,\mathbb{R})$ and let $V$ be a band subspace of Theorem \ref{thm:bands} or Theorem \ref{thm:purity} with $r$ modes. For every $\epsilon>0$ there are $2r$ real test functions supported in $W$ whose one-particle vectors span a symplectic subspace $\widetilde V$ with $h\in\widetilde V$ and $|\FQ_{\R(\widetilde V)}(h)-\FQ_{\R(V)}(h)|<\epsilon$.
\end{lemma}

Here $[f]$ denotes the one-particle vector of the test function $f$. The assumption that $h$ itself comes from a test function is natural, since the excitation is created by a localized operation, and it is needed because $h$ must belong to $\widetilde V$ for $G_h$ to be affiliated with $\R(\widetilde V)$. The proof, given in Appendix \ref{app:testfunctions}, rests on two facts. First, vectors of test functions supported in $W$ are dense in $\HW$, so that each band vector can be approximated by such a vector, and one of the approximating vectors can be adjusted so that $h$ belongs exactly to their span. Second, the quantum Fisher information of a finite-mode Gaussian model depends continuously on the covariance matrix, on the symplectic form and on the derivative of the covariance matrix, as long as the state remains faithful.

Combining Lemma \ref{lem:testfunctions} with Theorem \ref{thm:purity} and the triangle inequality, we obtain a statement with a more concrete meaning. For every $N\ge1$ and every $\epsilon>0$ there is a finite-mode subalgebra of $\M(W)$, generated by at most $N$ modes defined by smooth test functions supported in the wedge, whose quantum Fisher information differs from the regional value by at most $9\|h\|^{4}N^{-2}+\epsilon$. It is important to keep in mind the limitations of this statement. The lemma concerns one subspace at a time, so that it does not preserve the nesting of Corollary \ref{cor:nested} and Theorem \ref{thm:purity}. Moreover, it gives no control on the size of the supports of the test functions, which may need to grow as the bands become narrower. Controlling the support size, and with it the spatial extent of the apparatus required to reach a given precision, is a problem that lies beyond the scope of this work.

A related question concerns the sharpness of the constants. The vectors used in Appendices \ref{app:homodyne} and \ref{app:bands:lower} to show that the constants of Proposition \ref{prop:homodyne}, Corollaries \ref{cor:eightninths} and \ref{cor:heterodyne} and Proposition \ref{prop:lowerbound} cannot be improved are built from spectral projections of $K$, and they need not come from test functions. The constants are nevertheless sharp also on the physical class $\mathcal{D}_W=\{[f]:f\in C_c^{\infty}(W,\mathbb{R})\}$, which is dense in $\HW$ by the definition of $\HW$. The reason is that all the quantities involved are continuous functions of $h$ on $\HW\setminus\{0\}$, so that their infima and suprema over $\mathcal{D}_W\setminus\{0\}$ coincide with those over $\HW\setminus\{0\}$, as shown in Appendix \ref{app:testfunctions:sharpness}. The strict inequalities hold for every $h\neq0$ in both classes.

Taken together, the results of this section answer the three questions of Sec. \ref{subsec:problem} for the local squeezing of the vacuum in the Rindler wedge. The regional value is given explicitly by Theorem \ref{thm:jensen}. Gaussian measurements of a single mode recover a fraction of it bounded below by sharp constants, and finite-mode subalgebras built from bands converge to it at an explicit rate, which can be reached with modes defined by test functions supported in the wedge. All these statements are expressed in terms of the dimensionless boost frequency, and in the next section we show how they acquire a thermal meaning from the point of view of an accelerated observer.

\section{Physical interpretation}
\label{sec:interpretation}

In this section we show that, from the point of view of a uniformly accelerated observer, the results of Sec. \ref{sec:results} acquire the thermal interpretation anticipated in Sec. \ref{sec:overview}, which connects them with the Unruh effect \cite{Unruh1976, Crispino2008}. We first establish the dictionary between boost frequencies and thermal modes at the Unruh temperature, and then use it to read the band construction and the measurement results of Sec. \ref{sec:results} in thermal terms. We close with an estimate of the physical regime in which the restriction to the wedge becomes relevant.

\subsection{Boost frequencies and the Unruh temperature}
\label{subsec:unruh}

A uniformly accelerated observer with proper acceleration $a$ moves along the hyperbola $x^{0}=a^{-1}\sinh(a\tau)$, $x^{1}=a^{-1}\cosh(a\tau)$, where $\tau$ is the proper time \cite{Crispino2008}. Comparing with Eq. \eqref{eq:boosts}, this worldline is the orbit of the point $(0,a^{-1})$ under the boosts $\Lambda_W(s)$, with boost parameter $s=a\tau$. A spectral component of $K$ with boost frequency $k$ acquires the phase $e^{iks}=e^{iak\tau}$ along the orbit, and therefore oscillates with proper frequency $\omega=ak$. As discussed after Eq. \eqref{eq:BW}, the vacuum restricted to $\M(W)$ satisfies the Kubo-Martin-Schwinger condition for the boosts at inverse temperature $2\pi$ in the boost parameter \cite{BisognanoWichmann1975,BisognanoWichmann1976}. Since $s=a\tau$, this corresponds to the inverse temperature $2\pi/a$ in proper time, which is the Unruh temperature
\begin{equation}
T_U=\frac{a}{2\pi},
\label{eq:TU}
\end{equation}
in units with $\hbar=c=k_B=1$ \cite{Unruh1976,Crispino2008}. In these variables, using $\tanh(x/2)=(e^{x}-1)/(e^{x}+1)$, we obtain
\begin{equation}
\tanh(\pi k)=\tanh\!\Big(\frac{\omega}{2T_U}\Big)=\frac{1}{2\bar n(\omega)+1},
\label{eq:thermal}
\end{equation}
where $\bar n(\omega)=(e^{\omega/T_U}-1)^{-1}$ is the Bose-Einstein occupation at the Unruh temperature.

Equation \eqref{eq:thermal} is the key to the interpretation, since it relates the variable $u=\tanh^{2}(\pi k)$ that appears in all our results to the thermal occupation of a mode. The purity of a single-mode Gaussian state with symplectic eigenvalue $\nu$ is $\operatorname{Tr}\rho^{2}=1/(2\nu)$ in our normalization \cite{Serafini2017}, which equals $1/(2\bar n+1)$ for a thermal state. Equation \eqref{eq:thermal} therefore states that $u$ is the squared purity of a thermal mode of frequency $\omega$ at the Unruh temperature. Low boost frequencies, $\omega\ll T_U$, correspond to highly mixed modes with $u\approx0$, while high boost frequencies, $\omega\gg T_U$, correspond to almost pure modes with $u\approx1$. This is the thermal counterpart of the behavior of the operator $A$ discussed after Eq. \eqref{eq:polarizer}. A mode that keeps almost all of its conjugate quadrature inside the wedge is a mode that is almost unoccupied at the Unruh temperature, and a mode that loses most of it is a strongly populated one.

The identification of boost frequencies with proper frequencies in units of the Unruh temperature was already used by Fr\"ob and Much for coherent excitations \cite[Sec.~5]{FrobMuch2026}. They observed that every accelerated observer sees the same spectrum once frequencies are measured in units of $T_U$, and that each boost frequency contributes to the regional quantum Fisher information as a displaced thermal mode at temperature $T_U$, with the factor $\tanh(\pi k)=1/(2\bar n+1)$ of Eq. \eqref{eq:thermal}. For the quadratic excitation the same identification enters in a different way. The information is carried by the covariance rather than by the mean, the relevant variable is the squared purity $u$ rather than the purity itself, and pairs of frequencies are coupled through the function $g$. With this dictionary at hand, we can now revisit the results of Sec. \ref{sec:results}.

\subsection{Thermal meaning of the band construction}
\label{subsec:thermalbands}

We begin with the band subspaces of Theorem \ref{thm:bands}. By Sec. \ref{subsec:modal}, the singular value $s_I$ of a band mode is the purity $1/(2\nu_I)$ of that mode, and by Eq. \eqref{eq:condmean} its square is the average of $\tanh^{2}(\omega/2T_U)$ over the band, weighted by the spectral density of $h$. As the bandwidth goes to zero, the symplectic eigenvalue $\nu_I=1/(2s_I)$ of the band mode approaches $\bar n(\omega_I)+\tfrac12$, which is the symplectic eigenvalue of a thermal mode of frequency $\omega_I$ at temperature $T_U$. The finite-mode subalgebras of Theorem \ref{thm:bands} are therefore generated by modes that become thermal at the Unruh temperature in the limit of narrow bands, and the Jensen gap measures the spread of the squared purity $\tanh^{2}(\omega/2T_U)$ within each band. It should be kept in mind that a band of finite width is not invariant under the boosts, so that a band mode is not a normal mode of the boost dynamics with a sharply defined frequency. Its thermal character refers to its covariance. One may assign to it an effective frequency through $s_I=\tanh(\omega_{\mathrm{eff}}/2T_U)$, but this is a parametrization of its purity, which coincides with the frequency of an actual normal mode only in the limit of narrow bands.

The bound of Theorem \ref{thm:bands} can also be written in physical units. With $\delta\omega=a\delta$ and $\omega_c=a\kappa$, Eq. \eqref{eq:bandBound} reads
\begin{equation}
\begin{split}
\FQ_{\M(W)}-\FQ_{\R(V_{n,\kappa})}&\le\Big(\frac{\delta\omega}{T_U}\Big)^{2}e^{\delta\omega/T_U}\|h\|^{4}\\
&\quad+16\,e^{-\omega_c/T_U}\,\|h\|^{2}\,\|P_{\omega_c}h\|^{2},
\end{split}
\label{eq:unruhBound}
\end{equation}
where $P_{\omega_c}$ is the spectral projection of $aK$ onto $|\omega|\ge\omega_c$. The first term shows that the contribution of the resolved bands is controlled by the ratio $\delta\omega/T_U$, and it becomes small when the bands are narrow compared with the Unruh temperature. The second term shows that frequencies above a cutoff $\omega_c\gg T_U$ need not be resolved. They can be grouped into a single mode, and their contribution to the error is suppressed by a Boltzmann factor. This reflects the fact that $g(u,u')\to1$ as $u\to1$, so that components with $\omega\gg T_U$, which are almost pure, behave as if the modular restriction were absent. These components are grouped and not discarded, since $h$ must belong to the mode subspace for $G_h$ to be affiliated with the subalgebra. The error in Eq. \eqref{eq:unruhBound} is therefore small when both conditions hold, namely $\delta\omega\ll T_U$ and $\omega_c\gg T_U$.

The purity-adapted bands of Theorem \ref{thm:purity} have an equally direct reading. They have equal width in $\operatorname{sech}(\omega/2T_U)=(1-s^{2})^{1/2}$, so that they are narrow in frequency where the thermal purity varies rapidly and wide where the modes are almost pure. Their last band starts at $\omega_c/T_U\approx2\ln(2N)$, so that the frequency above which the modes need not be resolved grows only logarithmically with the number of modes. In both constructions, the Unruh temperature sets the scale on which the spectral content of the excitation must be resolved.

\subsection{Thermal meaning of the measurement bounds}
\label{subsec:thermalhomodyne}

\begin{figure*}[!]
\centering
\includegraphics[width=0.95\textwidth]{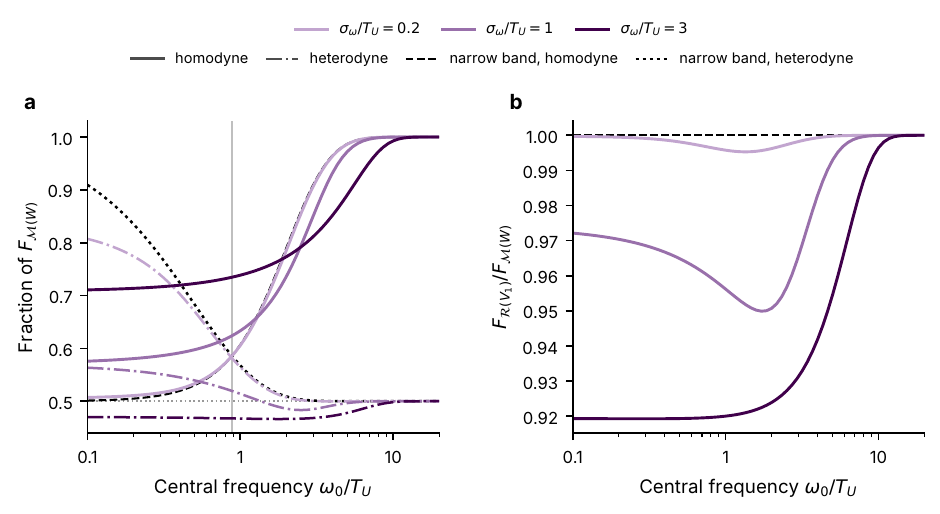}
\caption{Dependence on the Unruh temperature. The folded spectral measure $\rho_h$ has a Gaussian density in boost frequency, centered at the value that corresponds to the proper frequency $\omega_0$, with width $\sigma_\omega$ in proper frequency, restricted to $k>0$, and normalized so that $\|h\|=1$. (a) Fraction of the regional quantum Fisher information recovered by the optimal single-field homodyne measurement of Proposition \ref{prop:homodyne}. The dash-dotted curves give the fraction recovered by heterodyne detection of the one-mode subalgebra, Corollary \ref{cor:heterodyne}, for the same profiles. The dashed and the densely dotted black curves are the narrow-band limits $(1+u_0)/2$ and $(1+u_0)/(1+\sqrt{u_0})^{2}$ of the homodyne and heterodyne fractions, with $u_0=\tanh^{2}(\omega_0/2T_U)$. They cross at $\omega_0=\ln(1+\sqrt2)\,T_U\approx0.88\,T_U$, marked by the vertical line, below which heterodyne detection recovers the larger fraction, as discussed in Sec. \ref{subsec:thermalhomodyne}. The gray dotted line marks the lower bound $1/2$ of the homodyne fraction. (b) Fraction captured by the one-mode subalgebra of Corollary \ref{cor:onemode}, whose quantum Fisher information is $4\bar u/(1+\bar u)$ with $\bar u=\int u\,dp_h$. Its narrow-band limit is $1$ (dashed). For $\omega_0\lesssim\sigma_\omega$ the profile is dominated by its width, which explains the plateaus at low frequency. Since neither $\M(W)$ nor $h$ depends on the acceleration, the horizontal axis labels a family of spectral profiles through the dimensionless ratio $\omega_0/T_U$, and it does not describe a change of the acceleration at fixed $h$.}
\label{fig:unruh}
\end{figure*}

The same dictionary clarifies the meaning of the measurement results of Secs. \ref{subsec:homodyne} to \ref{subsec:generaldyne}. Consider first Proposition \ref{prop:homodyne}. If the spectral weight of $h$ is concentrated at $\omega\ll T_U$, the relevant modes are strongly thermal, and a single homodyne measurement recovers close to one half of the regional value. If it is concentrated at $\omega\gg T_U$, the modes are close to pure and the homodyne measurement recovers close to the whole regional value. This behavior agrees with the single-mode analysis of Ref. \cite{Monras2013}. For a one-mode Gaussian model with fixed first moments and symplectic eigenvalue $\nu$, in the normalization of that reference, where the vacuum has $\nu=1$, the ratio between the optimal homodyne Fisher information and the quantum Fisher information is $(1+\nu^{2})/(2\nu^{2})$. It tends to $1/2$ at high temperature and equals $1$ for a pure state. In that normalization a band mode has $\nu=1/s_I$, and the ratio becomes $(1+s_I^{2})/2$, which is precisely the narrow-band limit of $F_{\mathrm{hom}}/\FQ_{\M(W)}$ obtained in Sec. \ref{subsec:homodyne}. This dependence on the Unruh temperature is shown in Fig. \ref{fig:unruh}(a).

The loss of one half at high temperature is, however, specific to homodyne detection. By Corollary \ref{cor:heterodyne}, in the same narrow-band limit heterodyne detection recovers the fraction $(1+s_I^{2})/(1+s_I)^{2}$ of the regional value, which tends to $1$ as $s_I\to0$. It exceeds the homodyne fraction when $s_I<\sqrt2-1$, that is, by Eq. \eqref{eq:thermal}, for $\omega<\ln(1+\sqrt2)\,T_U\approx0.88\,T_U$. The crossing between the two measurements, which in Sec. \ref{subsec:generaldyne} was a value of the purity, thus becomes a frequency of order of the Unruh temperature. Modes well below it are best read out by a measurement of both quadratures, while modes well above it are best read out by homodyne detection.

Finally, Fig. \ref{fig:unruh}(b) shows that the one-mode subalgebra of Corollary \ref{cor:onemode} captures almost all of the regional information for narrow spectral profiles, at any temperature. Its deficit is controlled by the spread of the values of $u=\tanh^{2}(\omega/2T_U)$ under the profile, rather than by the central frequency alone. This spread is small for narrow profiles, and also for profiles concentrated at $\omega\gg T_U$, where $u$ is close to $1$ over the whole profile.

\subsection{Orders of magnitude}
\label{subsec:magnitudes}

The thermal reading raises the question of when the ratio $\omega/T_U$ is small in practice. It should first be stressed that neither $\M(W)$ nor $h$ depends on $a$. The acceleration only sets the conversion between the dimensionless boost frequency and a proper frequency, so that Eqs. \eqref{eq:bandBound} and \eqref{eq:unruhBound} are the same statement about the spectrum of $K$. The physical regime in which the restriction to the wedge matters is nevertheless set by the ratio $\omega/T_U$. Restoring units, the Unruh temperature corresponds to the angular frequency $k_BT_U/\hbar=a/(2\pi c)$, which for an acceleration of $9.8\,\mathrm{m/s^{2}}$ is about $5\times10^{-9}\,\mathrm{s^{-1}}$. This dimensional estimate indicates that, for the proper frequencies at which laboratory apparatus usually operate, the relevant components lie in the regime $\omega\gg T_U$, where $u\approx1$, the modes are almost pure, and the regional quantum Fisher information is close to the global one. It is only an order-of-magnitude statement, since the boost-frequency content of a given mode need not coincide with the frequency at which a detector responds. The regime $\omega\lesssim T_U$, in which the differences discussed in this work become significant, requires extreme accelerations.

A similar dimensional estimate suggests that this regime could be approached in analog systems, in which the low-energy excitations obey a relativistic wave equation with the speed of light replaced by a much smaller propagation speed $c_s$ \cite{Barcelo2011}. For phonons in a Bose-Einstein condensate, with $c_s$ of the order of millimetres per second, the characteristic angular frequency becomes $a/(2\pi c_s)$, of the order of $10^{3}\,\mathrm{s^{-1}}$ for an acceleration of $9.8\,\mathrm{m/s^{2}}$. Quantum simulations of Unruh radiation with ultracold atoms have indeed been reported \cite{Hu2019}, although with a mechanism different from the one considered here. The replacement of $c$ by $c_s$ alone does not establish that the modular structure, the regional quantum Fisher information or the response of a detector in such systems are those computed here. A quantitative treatment of such platforms would require, in particular, accounting for the differences between the massive field considered here and the effective fields of these systems.

\section{Gaussian measurements}
\label{sec:gaussian}

The quantum Fisher information of a finite-mode subalgebra is an optimization over all measurements in the subalgebra, which in general includes non-Gaussian ones. From an experimental point of view, Gaussian measurements are the most accessible, since they can be implemented with linear optics, Gaussian ancillas and homodyne detection \cite{Weedbrook2012,Serafini2017}. In Secs. \ref{subsec:homodyne} to \ref{subsec:generaldyne} we analyzed this class of measurements on a single mode, and we found that the better of homodyne and heterodyne detection is optimal among general-dyne measurements of the one-mode subalgebra. In this section we ask what changes when the subalgebra contains several modes, as the band subalgebras of Theorems \ref{thm:bands} and \ref{thm:purity} do.

A measurement on a set of bosonic modes is called Gaussian when it produces Gaussian outcome distributions for all Gaussian states. The general-dyne measurements of Sec. \ref{subsec:generaldyne}, which include homodyne and heterodyne detection, are examples. For a finite-mode subalgebra $\N$ we denote by $F^{G}_{\N}(h)$ the supremum of the classical Fisher information over Gaussian measurements of $\N$, in the sense of the general class of Gaussian observables of Ref. \cite{Holevo2021}, which includes these cases.

\subsection{The single-field measurement inside the hierarchy}
\label{subsec:gaussianchain}

The first question is whether the measurements found for a single mode remain available as the bands are refined. The following proposition shows that the optimal single-field measurement of Proposition \ref{prop:homodyne} belongs to every band subalgebra.

\begin{proposition}[Single-field measurement in band subalgebras]
\label{prop:gaussianchain}
For $h\neq0$ and every band subspace $V$ of Theorem \ref{thm:bands} or Theorem \ref{thm:purity},
\begin{equation}
\begin{split}
\tfrac12\FQ_{\M(W)}(h)&<F_{\mathrm{hom}}(h)\le F^{G}_{\R(V)}(h)\\
&\le\FQ_{\R(V)}(h)\le\FQ_{\M(W)}(h).
\end{split}
\label{eq:gaussianChain}
\end{equation}
\end{proposition}

\begin{proof}
The first inequality is Proposition \ref{prop:homodyne}. The optimal smearing functions of Appendix \ref{app:homodyne} are $\hat h\pm\widehat{Ah}$. In the notation of Appendix \ref{app:bands}, $Ah=\sum_I\sqrt{H_I}\,Ae_I=\sum_I\sqrt{H_I}\,s_If_I\in V$, because $Ae_I=s_If_I$ holds exactly and not only after compression. Hence $\hat h\pm\widehat{Ah}\in V$, and the optimal single-field measurement is a Gaussian measurement of $\R(V)$. The remaining inequalities follow from the definition of $F^{G}$ and from monotonicity under inclusion.
\end{proof}

The chain in Eq. \eqref{eq:gaussianChain} shows that refining the bands never makes the most basic local measurement inaccessible. The proof shows more, namely that $h$ and $Ah$ belong to every band subspace, so that $V_1\subset V$ and the heterodyne measurement of Corollary \ref{cor:heterodyne} is also a Gaussian measurement of $\R(V)$. Hence $F^{G}_{\R(V)}(h)\ge\max\{F_{\mathrm{hom}}(h),F_{\mathrm{het}}(h)\}$, and by Eq. \eqref{eq:heterodyneBounds} every band subalgebra admits a Gaussian measurement that recovers more than $1/(2\sqrt2-1)$ of the regional value. Heterodyne detection improves on homodyne detection by sampling both quadratures of a single mode. When the subalgebra has several modes, a different mechanism becomes available, which does not require mixing the quadratures of one mode, and which we now describe.

\subsection{Measurements with several outputs}
\label{subsec:multioutput}

The optimal single field mixes $h$ and $Ah$ with equal weights, as discussed after Proposition \ref{prop:homodyne}, and it is therefore adapted to the average properties of the modes rather than to each of them separately. A single field is thus forced to compromise when the subalgebra contains modes at very different effective temperatures, while a measurement with one output for each mode can be adapted to all of them.

The mechanism that makes several outputs useful can be read off from the response of the field correlations to the parameter. Since the outcomes of field measurements are centered Gaussian variables, all the information is contained in their covariance. By Eq. \eqref{eq:heisenberg}, the covariance of two fields $\phi(g)$ and $\phi(g')$ changes at first order in $\theta$ by
\begin{equation}
\begin{split}
\frac{d}{d\theta}\operatorname{Cov}\big(\phi(g),\phi(g')\big)\Big|_{\theta=0}&=\sigma(h,g)\,\mu(h,g')\\
&\quad+\sigma(h,g')\,\mu(h,g).
\end{split}
\label{eq:covderivative}
\end{equation}
For $g'=g$, Eq. \eqref{eq:covderivative} shows that the variance of a single field $\phi(g)$ changes at first order only if its symplectic overlap $\sigma(h,g)$ with the excitation is non-zero, in agreement with the discussion of Sec. \ref{subsec:excitation}. A field with $\sigma(h,g)=0$ can nevertheless contribute through its correlations with other fields, since the term $\sigma(h,g')\mu(h,g)$ does not vanish when $\sigma(h,g')\neq0$ and $\mu(h,g)\neq0$. A measurement with several outputs can record these correlations, which are invisible to any single field.

To see this mechanism at work, we construct an explicit example. We take two normalized vectors $e_1,e_2\in\HW$ supported in disjoint symmetric spectral sets of $K$, chosen such that $\|Ae_1\|=s_1=4/5$ and $\|Ae_2\|=s_2=1/5$, and we let $h=(e_1+e_2)/\sqrt2$. Lemma \ref{lem:exactmodes} of Appendix \ref{app:exactmodes} guarantees that such vectors exist, and that $V=\operatorname{span}_{\mathbb{R}}\{e_j,f_j\}$, with $f_j=Ae_j/s_j$, is a two-mode subspace with $A_Ve_j=s_jf_j$ and $A_Vf_j=-s_je_j$. In other words, $e_j$ and $f_j$ span the $j$th normal mode of $V$, and the excitation is shared equally between the two modes. Since $s_j$ is the purity of the $j$th mode, as discussed in Sec. \ref{subsec:modal}, the first mode is almost pure, while the second one is strongly thermal. For the single-field measurement, Eq. \eqref{eq:ubar} gives $\bar u=(s_1^{2}+s_2^{2})/2=17/50$, so that $F_{\mathrm{hom}}=2\|h\|^{4}\bar u=17/25$. This value will serve as the reference for the comparison that follows.

In the canonical coordinates $q_j=e_j/\sqrt{2s_j}$ and $p_j=f_j/\sqrt{2s_j}$ of the normal modes, we consider the joint sharp measurement of the commuting fields $\phi(g_1)$ and $\phi(g_2)$, with
\begin{equation}
g_1=q_1+\sqrt3\,p_1,\qquad g_2=q_2.
\label{eq:twofields}
\end{equation}
The first field belongs to the almost pure mode and has a non-vanishing overlap $\sigma(h,g_1)=\sqrt{3s_1}$ with the excitation. The second one belongs to the thermal mode and satisfies $\sigma(h,g_2)=0$, so that, taken alone, it carries no information about $\theta$. The coefficient $\sqrt3$ is chosen only to obtain rational values. As shown in Appendix \ref{app:exactmodes:example}, the two outcomes are uncorrelated in the vacuum, Eq. \eqref{eq:covderivative} gives them a non-vanishing correlation at first order in $\theta$, and the classical Fisher information of the joint measurement is $18/25$. The field $\phi(g_1)$ alone gives $6/25$, and the field $\phi(g_2)$ alone gives zero. The joint measurement therefore extracts more than the sum of its parts, and the additional information is entirely due to the correlation between the two outputs created by the excitation.

It remains to place this value in the chain of Proposition \ref{prop:gaussianchain}. Theorem \ref{thm:jensen} gives $\FQ_{\R(V)}=16/41+131/203+1/26\approx1.074$ for the same subalgebra, and collecting these values we obtain
\begin{equation}
F_{\mathrm{hom}}=\frac{17}{25}<\frac{18}{25}\le F^{G}_{\R(V)}\le\FQ_{\R(V)}\approx1.074.
\label{eq:collectiveExample}
\end{equation}
A Gaussian measurement with two outputs thus improves on the best single-field measurement. The pair of fields in Eq. \eqref{eq:twofields} is an illustrative choice and not the result of an optimization, so that $18/25$ is only a lower bound on $F^{G}_{\R(V)}$. For comparison, the one-mode subalgebra $\R(V_1)\subset\R(V)$ has $\bar u=17/50>(\sqrt2-1)^{2}$, so that by Proposition \ref{prop:generaldyne} its best general-dyne measurement is homodyne detection, with $F_{\mathrm{hom}}=17/25$, while heterodyne detection gives $F_{\mathrm{het}}\approx0.543$ by Eq. \eqref{eq:heterodyne}. The measurement of Eq. \eqref{eq:twofields} therefore exceeds every general-dyne measurement of the mode $V_1$.

It is worth understanding where the advantage comes from. The two measured fields belong to different normal modes of $V$, so that the measurement is a product of single-mode homodyne measurements and requires no interference between the modes. The advantage therefore originates in the state and not in the measurement. Since $h$ has components in both normal modes, the generator $G_h$ couples them, and by Eq. \eqref{eq:covderivative} a change of $\theta$ creates correlations between fields of different modes even though the modes are uncorrelated in the vacuum. In the language of Sec. \ref{sec:interpretation}, the advantage arises between band modes with different effective Unruh occupations, which are uncorrelated in the vacuum and become correlated through the excitation. Whether Gaussian measurements acting on several modes can extract more than the sum of their single-mode parts has recently been investigated for multimode Gaussian models \cite{Navarro2025,LiuWangMa2026}. It should be stressed that the inequality $F_C(X,Y)>F_C(X)+F_C(Y)$ found here concerns one fixed joint measurement and its own marginals. It is not a statement about the Fisher information optimized over a class of Gaussian measurements, and it should therefore be read as an illustration of the mechanism rather than as an instance of the optimized superadditivity studied in those works.

\subsection{Open questions}
\label{subsec:gaussianopen}

The analysis of this section leaves two questions open. The first is the value of $F^{G}_{\R(V)}$ itself. Even for a single mode, the best Gaussian measurement depends on the purity of the mode, since by Corollary \ref{cor:heterodyne} and Proposition \ref{prop:generaldyne} heterodyne detection is optimal for strongly mixed modes and homodyne detection for almost pure ones. For band subalgebras with two or more modes, whose normal modes have different symplectic eigenvalues, the problem is richer. A systematic framework for this kind of problem has recently been developed in Ref. \cite{SouzaRussoAdessoLoFranco2026}, where the information extracted by general-dyne measurements is compared with the quantum Fisher information through a Fisher-efficiency spectrum, for arbitrary faithful multimode Gaussian states. Since the band subalgebras are described by products of thermal modes with distinct symplectic eigenvalues, perturbed by the generator $G_h$, they provide a natural setting in which that framework can be applied, and in particular in which the possible advantage of entangled Gaussian measurements over product ones can be addressed. We leave this analysis for future work. The second question concerns the measurement that attains $\FQ_{\R(V)}$. By Sec. \ref{subsec:estimation}, a natural candidate is the spectral measurement of the symmetric logarithmic derivative, which for Gaussian models is a quadratic observable of $\R(V)$ \cite{Monras2013} and is not Gaussian in general. Its physical realization is also left open.

\section{Discussion}
\label{sec:discussion}

The results of Secs. \ref{sec:results} to \ref{sec:gaussian} establish that band subalgebras approach the regional value at an explicit rate. In this section we step back and discuss why this happens, how it differs from the convergence of a generic increasing family of subalgebras, how it relates to previous work, and which assumptions limit its scope.

\subsection{Mechanism of the convergence}
\label{subsec:mechanism}

The structure behind Theorems \ref{thm:jensen} and \ref{thm:bands} can be understood in terms of sufficiency. In classical statistics, a function of the data is called sufficient for a parameter when conditioning on it loses no information, so that the Fisher information computed from the reduced data equals the original one. The quantum analog of conditioning is a conditional expectation, that is, a projection of norm one from an algebra onto a subalgebra \cite{Tomiyama1957}, and a classical result of Takesaki states that a conditional expectation preserving a faithful state exists exactly when the subalgebra is invariant under the modular flow of that state \cite{Takesaki1972}. This leads to the following statement. Let $\N\subset\M$ be a von Neumann subalgebra that is globally invariant under the modular flow $x\mapsto\Delta^{it}x\Delta^{-it}$ of $(\M,\Omega)$, and let $\omega_\theta=\omega\circ\operatorname{Ad}(u_\theta^{*})$ with unitaries $u_\theta=e^{i\theta G}\in\N$, where $G$ is self-adjoint, affiliated with $\N$, and $\Omega$ belongs to its domain. Then
\begin{equation}
\FQ_{\N}=\FQ_{\M}.
\label{eq:sufficiency}
\end{equation}
In words, a subalgebra that is invariant under the modular flow and contains the encoding unitaries loses no information. The proof, given in Appendix \ref{app:sufficiency}, combines Takesaki's conditional expectation with the elementary properties of projections of norm one \cite{Tomiyama1957} and the variational formula of Eq. \eqref{eq:variational}. Equation \eqref{eq:sufficiency} is a particular case of the general theory of sufficient subalgebras \cite{JencovaPetz2006}.

It is natural to ask whether a finite-mode subalgebra of the wedge can be sufficient in this sense. The answer is negative, as a consequence of the absolutely continuous spectrum of $K$. If $\R(V)$, with $V\subset\HW$ finite-dimensional and non-zero, were invariant under the modular flow, the finite-dimensional subspace $V+iV$ of $\Hone$ would be invariant under $\Delta_1^{it}=e^{-2\pi itK}$, and it would therefore contain an eigenvector of $K$, which does not exist by Sec. \ref{subsec:local}. The details are given in Appendix \ref{app:sufficiency:finite}. Equation \eqref{eq:sufficiency} thus never applies to a finite-mode subalgebra, which is consistent with the strict positivity of the gap in Theorems \ref{thm:bands} and \ref{thm:purity}.

It is important not to reverse the logic of this argument. Modular invariance is a sufficient condition for Eq. \eqref{eq:sufficiency}, and it guarantees that no information is lost for every family of states encoded by unitaries of $\N$. The equality of the quantum Fisher information for a single one-parameter family at a single value of $\theta$ is a much weaker requirement, and it need not imply modular invariance. In finite dimensions, for instance, the commutative algebra generated by the symmetric logarithmic derivative attains the full quantum Fisher information at a given $\theta$, without being invariant under the modular flow in general. The argument above therefore does not show that every finite-mode subalgebra containing $h$ loses information. This strict inequality is proved here only for band subalgebras, by Theorems \ref{thm:bands} and \ref{thm:purity}, and it remains open for general finite-mode subalgebras.

A heuristic picture nevertheless motivates the band construction. A vector whose spectral measure were concentrated at $\pm k$ would evolve under the modular flow by the phases $e^{\mp2\pi itk}$, and it would span, together with its image under $A$, a two-dimensional subspace invariant under the modular flow. By Eq. \eqref{eq:sufficiency}, the corresponding one-mode subalgebra would carry the full regional information. Since $K$ has absolutely continuous spectrum, no normalizable vector has this property, and the picture is only asymptotic. It applies to sequences of vectors whose spectral support shrinks to $\pm k$, and Theorem \ref{thm:bands} quantifies the residual information loss in terms of the band width. In this sense, a narrow band mode approximately preserves the quantum Fisher information of the family. We stress that this is the only sense in which the word sufficiency is used here. The theorem does not assert convergence of the band subalgebras to a modular-invariant subalgebra in any topology, and approximate preservation of the quantum Fisher information of a single family does not by itself provide an approximate recovery map. The relation between the preservation of quantum Fisher information metrics, sufficiency and recoverability is analyzed in Ref. \cite{GaoLiMarvianRouze2024}. The band modes are thus selected by the spectral structure of the excitation and of the modular operator, and this is what distinguishes them from a generic increasing family of subalgebras, to which we now turn.

\subsection{Generating and non-generating hierarchies}
\label{subsec:hierarchies}

It is important to distinguish the convergence established in this work from a more general phenomenon. Consider an increasing sequence $\N_1\subset\N_2\subset\cdots\subset\M$ that generates $\M$, in the sense that $(\bigcup_n\N_n)''=\M$, with $u_\theta=e^{i\theta G}\in\N_1$, where $G$ is self-adjoint, affiliated with $\N_1$, and $\Omega$ belongs to its domain. A typical example is obtained from an increasing sequence of finite-dimensional subspaces of $\HW$ whose union is dense and whose first member contains $h$, which amounts to describing the field in the wedge with more and more modes, chosen without reference to the spectral structure of the excitation.

\begin{remark}
\label{rem:generating}
Under these assumptions $\FQ_{\N_n}\to\FQ_{\M}$.
\end{remark}

The argument is standard, and we sketch it in Appendix \ref{app:sufficiency:generating}. The sequence $\FQ_{\N_n}$ is non-decreasing and bounded by $\FQ_{\M}$, and Kaplansky's density theorem allows one to approximate the signal-to-noise ratio of every observable of $\M$ by those of observables of the subalgebras $\N_n$. A related convergence of transition amplitudes along increasing finite-dimensional subspaces was used by Yamagami for quasi-free states \cite{Yamagami2008,Yamagami2010}.

This argument, however, gives no rate, and it does not apply to the hierarchies of Corollary \ref{cor:nested} and Theorem \ref{thm:purity}. The union of the band subspaces contains only the spectral components of $h$ and their images under $A$. It is therefore contained in the cyclic subspace of $K$ generated by $h$, namely the closed complex span of the vectors $f(K)h$ with $f$ bounded and Borel, which is a proper subspace of $\Hone$ because $K$ has infinite multiplicity. Since $\HW+i\HW$ is dense in $\Hone$, the closed real span $L$ of the band subspaces is a proper subspace of $\HW$, and the band subalgebras generate $\R(L)$, which differs from $\M(W)=\R(\HW)$ \cite{Araki1963}. They are adapted to the excitation rather than to the region. Their quantum Fisher information nevertheless converges to the regional value, and Theorems \ref{thm:bands} and \ref{thm:purity} bound the error explicitly.

The two hierarchies thus answer different questions. A generating hierarchy describes the whole field in the wedge and recovers the regional information only in the limit, without control on the number of modes. The band hierarchy uses the spectral structure of $h$ and of the modular operator to select only the modes that matter for the excitation, and it recovers the regional information at an explicit rate. The essential input is the Jensen representation, which reduces the comparison between a type III factor and a type I factor to the comparison of two probability measures on $[0,1)$.

\subsection{Relation to previous work}
\label{subsec:previous}

Let us now place our results in the context of previous work. As discussed in Sec. \ref{subsec:problem}, most studies of relativistic quantum metrology describe the field through one or a few modes, typically global modes or cavity modes, and compute the quantum Fisher information of the corresponding Gaussian state \cite{Ahmadi2014}. In this setting, the estimation of the Unruh temperature and of the acceleration of an observer has been analyzed with tools of continuous-variable quantum information \cite{Aspachs2010}. Fr\"ob and Much observed that the quantum Fisher information of a few global modes is not comparable with the regional value, because the mode algebra is not contained in the local algebra, and they introduced the regional quantum Fisher information as the appropriate benchmark \cite{FrobMuch2026}. The present work starts from their framework. The subalgebras considered here are contained in $\M(W)$ by construction, so that the comparison with the regional value becomes an inequality, and the band construction turns this inequality into a controlled approximation with an explicit rate. In this sense, our results provide a bridge between the algebraic benchmark of Ref. \cite{FrobMuch2026} and the finite-mode descriptions used in practice.

Selected-mode descriptions of an accelerated receiver, such as those used in Refs. \cite{Aspachs2010,SouzaBenEvgiLoFranco2026}, can be placed in this picture under an additional condition. In such descriptions the receiver accesses a single Rindler mode of frequency $\omega$ whose reduced vacuum state is thermal, with $\tanh r=e^{-\pi\omega/a}$ \cite{Crispino2008}. Its purity $1/\cosh(2r)$ equals $\tanh(\omega/2T_U)$, which is the narrow-band limit of the singular value $s_I$ of a band mode discussed in Sec. \ref{subsec:thermalbands}. Whenever the selected wave-packet mode defines a finite-dimensional symplectic subspace $V\subset\HW$, monotonicity under inclusion implies that the quantum Fisher information available to the receiver alone is a lower bound to the regional value for the same family of states. Under this condition, the band construction of Theorem \ref{thm:bands} provides a quantitative counterpart, at the level of the quantum Fisher information, of the approximation on which the selected-mode description rests \cite{Bruschi2010}.

Locally squeezed states of free fields have recently been studied from the point of view of relative entropy \cite{Guimaraes2025,Cadamuro2025}. The family generated by $G_h$ is a rank-one instance, the square of a single smeared field, and it should be distinguished from the Wick squares smeared over a spacetime region considered in Ref. \cite{Cadamuro2025}, whose implementability and relative-entropy properties are different. Our analysis is complementary, since it concerns the quantum Fisher information, which is the local, infinitesimal counterpart of a distinguishability measure, and its relation with finite-mode subalgebras.

On the mathematical side, the function $g$ originates from the addition law $(x+y)/(1+xy)$ of the hyperbolic tangent. The same composition law appears in Yamagami's analysis of square roots of quasi-free states \cite{Yamagami2010}, where it is used for transition amplitudes rather than for Uhlmann's transition probability. The sufficiency argument of Sec. \ref{subsec:mechanism} is a particular case of the general theory of sufficient subalgebras \cite{JencovaPetz2006}, which, to our knowledge, had not been used to explain the behavior of finite-mode approximations of local algebras. On the finite-mode side, the quantum Fisher information in Eq. \eqref{eq:jensenModal} is an instance of the known formula for Gaussian states \cite{Monras2013,Banchi2015}. What is specific to the present setting is that it takes exactly the same form as the regional value, which is what makes a quantitative comparison between a type III and a type I algebra possible. This structure, however, rests on several assumptions, which we now list.

\subsection{Limitations}
\label{subsec:limitations}

Our results rely on several assumptions, and it is worth listing them together with what is expected when they are relaxed.

First, we considered the free massive scalar field and the Rindler wedge. The analysis uses that the modular operator of the wedge is given by the boost generator, Eq. \eqref{eq:BW}, and that $K$ has absolutely continuous spectrum. For other regions this geometric description is not available in general. For double cones in the massless theory the modular group still acts by spacetime transformations, namely by conformal transformations that preserve the double cone \cite{HislopLongo1982}. For the massive field, however, no such description is known, and the structure of the modular operator of a double cone is still under investigation, see Ref. \cite{BostelmannCadamuroMinz2023} for a numerical study. The structure of Theorem \ref{thm:jensen}, which relies only on the second quantization of a standard subspace, is expected to survive, but the explicit form of the operator $A$ and the thermal interpretation of Sec. \ref{sec:interpretation} would have to be revisited. In such generalizations the logarithm of the one-particle modular operator may also have a non-trivial kernel. The folded measure then acquires an atom at $u=0$, the operator $A$ vanishes on non-zero vectors, and the strict inequalities proved here need not hold.

Second, we considered the rank-one generator $\tfrac12{:}\phi(h)^{2}{:}$ and the vacuum as reference state. For quadratic generators of higher rank, such as Wick squares smeared over a spacetime region \cite{Cadamuro2025}, the tangent of the covariance has higher rank, and the reduction to a single measure $\nu_h$ does not apply in the present form. Similarly, the estimation of several parameters at once, or the use of a reference state other than the vacuum, would require a separate analysis.

Third, the test-function realization of Lemma \ref{lem:testfunctions} controls one subspace at a time and gives no bound on the size of the supports, so that we cannot yet relate the number of modes to the spatial extent of the apparatus. Relatedly, our analysis concerns the information available in the algebra of the region, and it does not include a model of the detector that would extract it, such as an Unruh-DeWitt detector coupled to the field \cite{Crispino2008}.

Fourth, the strict positivity of the gap and the explicit rates concern band subalgebras. For the purity-adapted construction the order $N^{-2}$ of both the absolute and the relative error is optimal in the worst case over $h$, by Proposition \ref{prop:lowerbound}. This statement concerns a prescribed partition and excitations that may depend on $N$. It does not bound the error for a fixed excitation, nor for partitions adapted to each excitation. Whether a finite-mode subalgebra of another kind can attain the regional value, or approach it faster than $N^{-2}$, is not decided by the present analysis, since the argument of Sec. \ref{subsec:mechanism} provides only a sufficient condition for a lossless restriction.

Finally, regarding measurements, we have optimized the single-field sharp-measurement subclass and, on the one-mode subalgebra, all general-dyne measurements. Proposition \ref{prop:generaldyne} shows that there the better of homodyne and heterodyne detection is optimal, and Corollary \ref{cor:heterodyne} shows that which of the two is optimal depends on the purity of the mode. For band subspaces with two or more modes the optimization over general multimode Gaussian measurements remains open, and Eq. \eqref{eq:collectiveExample} shows that measurements with several outputs can exceed the single-field value. As discussed in Sec. \ref{subsec:gaussianopen}, the framework of Ref. \cite{SouzaRussoAdessoLoFranco2026} provides a natural route to address this question.

\section{Conclusion}
\label{sec:conclusion}

In this work we addressed a basic question at the interface between quantum metrology and quantum field theory, namely how well the precision available to an observer confined to a spacetime region can be described by finitely many field modes. The regional quantum Fisher information introduced by Fr\"ob and Much provides the appropriate benchmark, but it is defined on a type III algebra, whose states admit no intrinsic description by density operators and which is not generated by any finite set of modes. We studied this question for the free scalar field in the Rindler wedge and for the family of states generated by the normally ordered square of a smeared field, which describes a local squeezing of the vacuum, and we answered for this family the three questions formulated in Sec. \ref{subsec:problem}.

Our first result answers question (i). It is an explicit formula for the regional quantum Fisher information of this family, Eq. \eqref{eq:jensenRegional}, which expresses the regional value as an average of an explicit function $g$ over a probability measure that encodes the boost-frequency content of the smearing function. The central observation is that the quantum Fisher information of every finite-mode Weyl subalgebra $\R(V)$ of the wedge algebra with $h\in V$ is given by exactly the same functional, evaluated on a discrete measure. The reason is that $\R(V)$ has a modular structure of the same kind as the wedge algebra, with a modular generator whose spectrum is discrete rather than continuous. This places a type III algebra and its type I subalgebras on the same footing, and it reduces the comparison between them to the comparison of two probability measures on the unit interval.

This common structure leads to our second result, which answers question (ii). By grouping boost frequencies into bands, we constructed finite-mode subalgebras whose discrete measure is the conditional-mean compression of the regional one, so that the information loss is a Jensen gap of $g$. We bounded this gap explicitly in terms of the bandwidth and of a frequency cutoff, and with a dyadic choice of bands of equal width in boost frequency we obtained a nested hierarchy of type I subalgebras whose quantum Fisher information converges to the regional value with an error at most of order $(\ln N)^{2}/N^{2}$ for $N$ modes. Bands adapted to the purity of the modes remove the logarithm. They give a nested hierarchy with an error at most $36\|h\|^{4}/N^{2}$ and a relative error at most $18/N^{2}$, uniformly in $h$ for the relative error, and the order $N^{-2}$ of both errors cannot be improved in the worst case over $h$ for the purity-adapted construction. The hierarchy starts from the one-mode subalgebra generated by $h$ and $Ah$, which is the best one-mode Weyl subalgebra of the wedge containing $h$ and already recovers more than $8/9$ of the regional value. It is worth stressing that this hierarchy does not generate the wedge algebra. Generic generating hierarchies also recover the regional value in the limit, by Remark \ref{rem:generating}, but that argument provides no rate in general. The band hierarchy instead selects the modes adapted to the excitation and to the modular structure of the wedge, and the sufficiency argument of Sec. \ref{subsec:mechanism} motivates why such modes become asymptotically lossless as the bands become narrow, even though no finite-mode subalgebra is invariant under the modular flow. The construction can be realized, up to an arbitrarily small error, with modes defined by smooth test functions supported in the wedge.

Our third set of results answers question (iii). A sharp measurement of a single local field, which corresponds to homodyne detection of one local mode, always recovers more than one half and less than the whole of the regional quantum Fisher information, both constants being sharp, and it is available in every subalgebra of the band hierarchy. On the one-mode subalgebra, heterodyne detection outperforms it when the mode is strongly mixed, and in the limit of low boost frequencies it recovers almost all of the regional value. The better of the two is the optimal general-dyne measurement of the one-mode subalgebra, and it always recovers more than $1/(2\sqrt2-1)\approx0.547$ of the regional value, a constant that cannot be improved. On subalgebras with two or more modes, measurements with several outputs can also exceed the single-field value, through correlations that the excitation creates between normal modes at different effective temperatures.

From a physical point of view, these results can be stated in the frame of a uniformly accelerated observer. The band modes become thermal modes at the Unruh temperature, and the variable that controls all our results is the squared purity of these modes. For bands of equal width in boost frequency, the error is small when the bands are narrow compared with $T_U$ and the cutoff lies far above $T_U$, since frequencies above the cutoff contribute to the error only through a Boltzmann factor. The approximation problem posed by the type III character of the local algebra is thus governed by the ratio between the spectral scales of the excitation and the Unruh temperature. Since neither the wedge algebra nor $h$ depends on the acceleration, this ratio is a property of the spectrum of $K$ in $h$, and it does not change when only the acceleration is varied at fixed $h$. For laboratory accelerations and the frequencies at which detectors usually operate, the relevant components lie far above $T_U$, where the regional value is close to the global one, while the regime in which the restriction matters might be approached in analog systems with a small propagation speed, whose quantitative treatment requires a separate analysis.

Taken together, these results show that finite-mode descriptions of relativistic quantum metrology can be recovered as controlled lower approximations of the regional benchmark, with explicit error bounds, provided that the mode algebras are chosen inside the local algebra and adapted to the excitation. To our knowledge, this provides an explicit instance in which the regional quantum Fisher information of a type III local algebra is approximated by type I subalgebras at an explicit rate, of optimal order for the purity-adapted construction.

Several directions are left open. The structure of Theorem \ref{thm:jensen} relies on the second quantization of a standard subspace and on the spectral representation of the modular operator, and it is natural to ask whether it extends to generators of higher rank, to regions where the modular flow is not geometric, and to reference states other than the vacuum. It is also open whether finite-mode subalgebras that are not built from bands can attain the regional value, or approach it faster than $N^{-2}$. On the operational side, it remains to control the spatial extent of the test functions required to reach a given precision, to identify the optimal Gaussian measurement on band subalgebras with two or more modes, for which the framework of Ref. \cite{SouzaRussoAdessoLoFranco2026} provides a natural starting point, and to connect the present algebraic analysis with explicit detector models. We believe that the identification of a common functional for the regional and the modal quantities, which is the key ingredient of this work, can serve as a useful tool in these problems.

\section*{Acknowledgments}
L.A.M.S. acknowledges financial support from FAPEMIG/\allowbreak MCI-Confap under Grant No.\ APQ-06255-25, the hospitality of the Dipartimento di Ingegneria at the Universit\`a degli Studi di Palermo, and Rosario Lo Franco for his support and for providing a stimulating research environment during the development of this work.

\section*{Data availability statement}
The numerical data shown in Figs. \ref{fig:jensen}, \ref{fig:convergence} and \ref{fig:unruh} can be regenerated with the Python script deposited in Ref. \cite{SouzaZenodo2026}.

\section*{Conflict of Interest}
The author declares no conflicts of interest.

\section*{AI Use Disclosure}
OpenAI ChatGPT and Anthropic Claude were used under the author's direction to assist with substantial brainstorming during the development of this work, exploration of proof strategies, literature synthesis, manuscript revision, independent numerical checks, bibliography verification, and preparation of figure-generation scripts. All proofs, derivations, source verification, and scientific conclusions were independently checked by the author, who takes full responsibility for the content.

\appendix

\section{Modular operator of a bipartite pure state}
\label{app:modularfinite}

In this appendix we make the modular objects of Sec. \ref{subsec:local} explicit for a bipartite pure state, and we show that the modular formula of Eq. \eqref{eq:modularQFI} reduces in this case to the usual quantum Fisher information. Let $\Omega=\sum_i\sqrt{\lambda_i}\,|i\rangle_A|i\rangle_B$ be a pure state of $\mathcal{H}_A\otimes\mathcal{H}_B$ in Schmidt form, with all $\lambda_i>0$, and let $\M$ be the algebra of $A$. Then $\Delta=\rho_A\otimes\rho_B^{-1}$ acts as $\Delta\,|i\rangle_A|j\rangle_B=(\lambda_i/\lambda_j)\,|i\rangle_A|j\rangle_B$, so that its eigenvalues are the ratios of the Schmidt populations. Writing $\rho_A=e^{-H_A}$ and $\rho_B=e^{-H_B}$, one has $-\ln\Delta=H_A\otimes\mathds{1}-\mathds{1}\otimes H_B$, and the reduced state $\rho_A$ is a Gibbs state of the modular Hamiltonian $H_A$ at unit temperature.

Consider now a family generated by a self-adjoint operator $G$ of the algebra of $A$. In the Schmidt basis, $G\Omega=\sum_{k,i}\sqrt{\lambda_i}\,G_{ki}|k\rangle_A|i\rangle_B$, and the function $(1-\Delta)/(1+\Delta)$ acts on $|k\rangle_A|i\rangle_B$ as multiplication by $(\lambda_i-\lambda_k)/(\lambda_i+\lambda_k)$. Hence
\begin{equation}
4\left\|\frac{1-\Delta}{1+\Delta}\,G\Omega\right\|^{2}=4\sum_{i,k}\lambda_i\frac{(\lambda_i-\lambda_k)^{2}}{(\lambda_i+\lambda_k)^{2}}|G_{ki}|^{2}=2\sum_{i,k}\frac{(\lambda_i-\lambda_k)^{2}}{\lambda_i+\lambda_k}|G_{ik}|^{2},
\end{equation}
where the second equality follows by symmetrizing in $i$ and $k$ and using $|G_{ki}|=|G_{ik}|$. The right-hand side is the usual quantum Fisher information of the family $e^{i\theta G}\rho_Ae^{-i\theta G}$ \cite{Paris2009}, so that Eq. \eqref{eq:modularQFI} reduces to it in this setting. The modular filter has a transparent meaning here. Transitions between levels with equal populations, for which $\Delta=1$, carry no information, while transitions between levels with very different populations, for which $\Delta$ is close to $0$ or to infinity, carry it almost entirely. This is the finite-dimensional counterpart of the behavior of the filter discussed after Eq. \eqref{eq:modularQFI}.

\section{Proof of Theorem \ref{thm:jensen} and Corollary \ref{cor:onemode}}
\label{app:jensen}

In this appendix we prove Theorem \ref{thm:jensen} and Corollary \ref{cor:onemode}. We first compute the regional quantity from the modular formula of Eq. \eqref{eq:modularQFI}. We then compute the modal quantity, both from the Gaussian formalism and directly from the modular formula, and finally we specialize the result to a single mode. Throughout, we use that $K$ has no point spectrum, which follows from the absolute continuity of its spectrum discussed in Sec. \ref{subsec:local}.

\subsection{Regional quantum Fisher information}
\label{app:jensen:regional}

We first check that Eq. \eqref{eq:modularQFI}, that is, Corollary 2.8 of Ref. \cite{FrobMuch2026}, applies. The vacuum is cyclic and separating for $\M(W)$ because $\HW$ is standard, $G_h$ is self-adjoint and affiliated with $\M(W)$ by Sec. \ref{subsec:excitation}, and $\Omega$ belongs to the domain of $G_h$ because it is a finite-particle vector. Since $\phi(h)^{2}\Omega=a^{\dagger}(h)^{2}\Omega+\|h\|^{2}\Omega$ and $a^{\dagger}(h)^{2}\Omega=\sqrt2\,h\otimes h$, we have $G_h\Omega=2^{-1/2}h\otimes h$, which lies in the two-particle subspace. The modular operator $\Delta_W$ is the second quantization of the one-particle modular operator $\Delta_1=e^{-2\pi K}$ \cite{EckmannOsterwalder1973,BrunettiGuidoLongo2002,ContiMorsella2024}, and therefore acts on the two-particle subspace as $\Delta_1\otimes\Delta_1=e^{-2\pi K^{(2)}}$, with $K^{(2)}=K\otimes\mathds{1}+\mathds{1}\otimes K$. Using $(1-e^{-2\pi x})/(1+e^{-2\pi x})=\tanh(\pi x)$, Eq. \eqref{eq:modularQFI} gives
\begin{equation}
\begin{split}
\FQ_{\M(W)}(h)&=2\big\|\tanh(\pi K^{(2)})\,h\otimes h\big\|^{2}\\
&=2\iint f(k+l)\,d\mu^{h}(k)\,d\mu^{h}(l),
\end{split}
\label{eq:A1}
\end{equation}
where $f(x)=\tanh^{2}(\pi x)$. The second equality is the spectral theorem for the strongly commuting self-adjoint operators $K\otimes\mathds{1}$ and $\mathds{1}\otimes K$, whose joint spectral measure in the vector $h\otimes h$ is $\mu^{h}\otimes\mu^{h}$.

The integral in Eq. \eqref{eq:A1} runs over positive and negative boost frequencies. The next step is to show that, for vectors of $\HW$, the weights at $k$ and $-k$ are related, so that the integral can be folded onto positive frequencies. Since $\HW$ is standard, every $h\in\HW$ belongs to the domain of $\Delta_1^{1/2}$ and satisfies $J_1\Delta_1^{1/2}h=h$, where $J_1$ is the one-particle modular conjugation. The relation $J_1KJ_1=-K$ of Eq. \eqref{eq:BW} and the antiunitarity of $J_1$ give $J_1E_K(B)J_1=E_K(-B)$ for every Borel set $B\subset\mathbb{R}$. Combining these identities with $J_1h=\Delta_1^{1/2}h$, we obtain
\begin{equation}
\begin{split}
\mu^{h}(-B)&=\|E_K(B)J_1h\|^{2}=\|E_K(B)\Delta_1^{1/2}h\|^{2}\\
&=\int_{B}e^{-2\pi k}\,d\mu^{h}(k).
\end{split}
\label{eq:A2}
\end{equation}
The weight at negative frequencies is thus the weight at positive frequencies multiplied by the Boltzmann factor $e^{-2\pi k}$, at the inverse temperature $2\pi$ of Sec. \ref{subsec:local}. This is the detailed-balance identity used by Fr\"ob and Much for coherent excitations \cite[Eq.~(5.17)]{FrobMuch2026}. Since $K$ has no point spectrum, $\mu^{h}(\{0\})=0$, and the folded measure $\rho_h(B)=\mu^{h}(B)+\mu^{h}(-B)$, $B\subset(0,\infty)$, has total mass $\|h\|^{2}$. Equation \eqref{eq:A2} implies that, on $(0,\infty)$,
\begin{equation}
\begin{split}
d\mu^{h}(k)&=w(k)\,d\rho_h(k),\\
d\mu^{h}(-k)&=\big[1-w(k)\big]\,d\rho_h(k),
\end{split}
\label{eq:A3}
\end{equation}
with $w(k)=(1+e^{-2\pi k})^{-1}=\tfrac12\big[1+\tanh(\pi k)\big]$. In words, a fraction $w(k)$ of the weight at $|k|$ sits at positive frequency, and this fraction is fixed by the modular structure.

Splitting the integral of Eq. \eqref{eq:A1} according to the signs of $k$ and $l$, inserting Eq. \eqref{eq:A3} and using that $f$ is even, we find
\begin{equation}
\FQ_{\M(W)}(h)=2\iint_{(0,\infty)^{2}}\Psi(k,l)\,d\rho_h(k)\,d\rho_h(l),
\label{eq:A4}
\end{equation}
where, with $w=w(k)$ and $w'=w(l)$,
\begin{equation}
\begin{split}
\Psi(k,l)&=\big[ww'+(1-w)(1-w')\big]f(k+l)\\
&\quad+\big[w(1-w')+(1-w)w'\big]f(k-l).
\end{split}
\label{eq:Psi}
\end{equation}
Let $\tau=\tanh(\pi k)$ and $\tau'=\tanh(\pi l)$. Since $w=\tfrac12(1+\tau)$, the two brackets are equal to $\tfrac12(1+\tau\tau')$ and $\tfrac12(1-\tau\tau')$. The addition formula $\tanh\pi(k\pm l)=(\tau\pm\tau')/(1\pm\tau\tau')$ then gives
\begin{equation}
\begin{split}
\Psi(k,l)&=\frac{(\tau+\tau')^{2}}{2(1+\tau\tau')}+\frac{(\tau-\tau')^{2}}{2(1-\tau\tau')}\\
&=\frac{\tau^{2}+\tau'^{2}-2\tau^{2}\tau'^{2}}{1-\tau^{2}\tau'^{2}}.
\end{split}
\label{eq:A5}
\end{equation}
The denominators are positive because $0\le\tau,\tau'<1$. Writing $a=\tau^{2}$ and $b=\tau'^{2}$, the right-hand side of Eq. \eqref{eq:A5} is $(a+b-2ab)/(1-ab)=g(a,b)$. Since $\nu_h$ is the image of $\rho_h$ under $k\mapsto\tanh^{2}(\pi k)$, Eq. \eqref{eq:A4} becomes Eq. \eqref{eq:jensenRegional}. All integrands are bounded and measurable, and no interchange of limits is involved. We note for later use that the argument relies only on three facts, namely that $\HW$ is standard, that $\Delta_1=e^{-2\pi K}$ with $J_1KJ_1=-K$, and that $K$ has no kernel. The Bisognano-Wichmann theorem enters only through the identification of $K$ with the boost generator.

\paragraph{Realization of spectral profiles.} Every finite measure $\rho$ on $(0,\infty)$ that is absolutely continuous with respect to the Lebesgue measure is the folded measure $\rho_h$ of some $h\in\HW$. To see this, let $v\in\Hone$ have spectral measure $d\mu^{v}=w\,d\rho$ supported in $(0,\infty)$, with $w$ as in Eq. \eqref{eq:A3}. Such a vector exists because, by Sec. \ref{subsec:local}, $K$ is unitarily equivalent to a multiplication operator with absolutely continuous spectrum of infinite multiplicity. On the positive spectral subspace of $K$ the operator $\Delta_1^{1/2}=e^{-\pi K}$ is bounded, so that $v$ belongs to the domain of the Tomita operator $S_1=J_1\Delta_1^{1/2}$. Since $S_1$ is an involution, the vector $h=v+S_1v$ satisfies $S_1h=h$, that is, $h\in\HW$. By $J_1E_K(B)J_1=E_K(-B)$, the vector $S_1v$ has spectral support in $(-\infty,0)$ with $\|E_K(-B)S_1v\|^{2}=\int_B e^{-2\pi k}\,d\mu^{v}(k)$, and therefore $\rho_h=(1+e^{-2\pi k})\,\mu^{v}=\rho$. The spectral profiles used in the figures are thus realized by vectors of $\HW$, although not necessarily by test functions of compact support.

\subsection{Finite-mode subalgebras}
\label{app:jensen:modal}

Let $V\subset\HW$ be finite-dimensional and symplectic, with $h\in V$. We first decompose $V$ into normal modes and discard those that do not interact with the excitation. We then give two derivations of Eq. \eqref{eq:jensenModal}. The first one is a direct Gaussian computation, which also provides the symmetric logarithmic derivative explicitly. The second one applies the modular formula of Eq. \eqref{eq:modularQFI} and repeats the computation of Appendix \ref{app:jensen:regional}. The second derivation is the one that establishes Eq. \eqref{eq:jensenModal} for the definition of Eq. \eqref{eq:QFIdef}. Indeed, the identification of Eq. \eqref{eq:QFIdef} with the Gaussian formula is established in Ref. \cite{FrobMuch2026} for faithful density operators on a full matrix algebra, while $\R(V)$ is a factor of type I$_\infty$, and the modular derivation avoids extending that argument. The Gaussian computation is then an independent check.

\paragraph{Normal-mode decomposition.} The operator $A_V$ of Eq. \eqref{eq:AV} is antisymmetric with respect to $\mu$, so that $-A_V^{2}$ is symmetric and positive. Its eigenspaces $E_j$, for distinct eigenvalues $s_j^{2}$, are $\mu$-orthogonal and invariant under $A_V$. By Sec. \ref{subsec:modal}, $0<s_j<1$, since $A_V$ is invertible and $\HW\cap i\HW=\{0\}$. On each $E_j$ the operator $A_V/s_j$ is a $\mu$-orthogonal complex structure. If the projection $P_jh$ of $h$ onto $E_j$ does not vanish, we set $H_j=\|P_jh\|^{2}$, $e_j=P_jh/\sqrt{H_j}$ and $f_j=A_Ve_j/s_j$. Then $\|f_j\|^{2}=-\mu(A_V^{2}e_j,e_j)/s_j^{2}=1$, $\mu(e_j,f_j)=0$ by antisymmetry, $A_Ve_j=s_jf_j$, $A_Vf_j=A_V^{2}e_j/s_j=-s_je_j$, and $h=\sum_j\sqrt{H_j}\,e_j$. Let $F=\operatorname{span}_{\mathbb{R}}\{e_j,f_j\}$ and let $V'$ be the $\mu$-orthogonal complement of $F$ in $V$. Both subspaces are invariant under $A_V$, and since $\sigma(v,w)=2\mu(A_Vv,w)$, the decomposition $V=F\oplus V'$ is orthogonal for both $\mu$ and $\sigma$.

\paragraph{Reduction to $F$.} Since $\sigma(v,v')=0$ for $v\in F$ and $v'\in V'$, the Weyl relations give $W(v+v')=W(v)W(v')$, and $\R(V)=\R(F)\vee\R(V')$ with $\R(F)$ and $\R(V')$ commuting type I factors. Since $\mu(v,v')=0$, the vacuum characteristic function of Eq. \eqref{eq:vacuumchar} factorizes, $e^{-\|v+v'\|^{2}/2}=e^{-\|v\|^{2}/2}e^{-\|v'\|^{2}/2}$, so that the restricted vacuum is a product state. Moreover, by Eq. \eqref{eq:heisenberg}, the family acts on $F$ through $v\mapsto v+\theta\sigma(h,v)h$, which stays in $F$, and leaves $V'$ invariant because $\sigma(h,v')=0$. The restricted family is therefore a product of a $\theta$-dependent state on $\R(F)$ and a $\theta$-independent state on $\R(V')$. Uhlmann's transition probability is multiplicative on product states of type I factors, and Eq. \eqref{eq:QFIdef} yields $\FQ_{\R(V)}(h)=\FQ_{\R(F)}(h)$.

\paragraph{Canonical coordinates.} On $F$ we introduce $q_j=e_j/\sqrt{2s_j}$ and $p_j=f_j/\sqrt{2s_j}$. Using $\sigma(v,w)=2\mu(A_Vv,w)$ one checks that $\sigma(q_j,p_k)=\delta_{jk}$ and $\sigma(q_j,q_k)=\sigma(p_j,p_k)=0$. With $R=(\phi(q_1),\dots,\phi(q_r),\phi(p_1),\dots,\phi(p_r))$, Eq. \eqref{eq:covariance} gives $[R_a,R_b]=i\Lambda_{ab}$ with $\Lambda=\begin{pmatrix}0&\mathds{1}\\-\mathds{1}&0\end{pmatrix}$, and a covariance matrix $\gamma=N\oplus N$ with $N=\operatorname{diag}(\nu_1,\dots,\nu_r)$ and $\nu_j=\mu(q_j,q_j)=1/(2s_j)>1/2$. The state is therefore faithful, and the $\nu_j$ are its symplectic eigenvalues, as stated in Sec. \ref{subsec:modal}. To compute the derivative of the covariance matrix, we use that $\mu(h,q_i)=\sqrt{H_i/(2s_i)}$, $\mu(h,p_i)=0$, $\sigma(h,q_i)=0$ and $\sigma(h,p_i)=\sqrt{2s_iH_i}$, which follow from $h=\sum_j\sqrt{H_j}\,e_j$ and $A_Vh=\sum_j\sqrt{H_j}\,s_jf_j$. Inserting these values in Eq. \eqref{eq:covderivative}, we find
\begin{equation}
\dot\gamma=\begin{pmatrix}0&M\\M^{T}&0\end{pmatrix},\qquad M_{ij}=\sqrt{H_iH_j}\,\sqrt{s_j/s_i}.
\label{eq:A6}
\end{equation}

\paragraph{Gaussian computation.} For a faithful centered Gaussian state the quantum Fisher information is $\operatorname{Tr}(\dot\gamma Y)$, where $Y$ is the unique symmetric solution of
\begin{equation}
2\gamma Y\gamma-\tfrac12\Lambda Y\Lambda^{T}=\dot\gamma
\label{eq:A7}
\end{equation}
\cite{Monras2013,Banchi2015}. In the notation of Ref. \cite{Monras2013}, where the covariance matrix is $\Gamma=2\gamma$ and the symplectic matrix is $\omega=\Lambda$, Eq. \eqref{eq:A7} is the equation $\Gamma L\Gamma-\omega L\omega^{T}=\partial\Gamma$ for the quadratic part $L=Y$ of the symmetric logarithmic derivative, and $\operatorname{Tr}(\dot\gamma Y)$ is the quantum Fisher information of that reference for vanishing first moments. Since $\Lambda^{T}=-\Lambda$, Eq. \eqref{eq:A7} is also equivalent to $(4\mathcal{L}_\gamma+\mathcal{L}_\Lambda)Y=2\dot\gamma$ with $\mathcal{L}_XZ=XZX$, which is the form given in Ref. \cite{Banchi2015}. The superoperator $4\mathcal{L}_\gamma+\mathcal{L}_\Lambda$ is invertible because all symplectic eigenvalues exceed $1/2$ \cite{Monras2013}.

To solve Eq. \eqref{eq:A7}, we use the ansatz
\begin{equation*}
Y=\begin{pmatrix}0&B\\B^{T}&0\end{pmatrix},\qquad2\gamma Y\gamma=\begin{pmatrix}0&2NBN\\2NB^{T}N&0\end{pmatrix},\qquad-\tfrac12\Lambda Y\Lambda^{T}=\begin{pmatrix}0&\tfrac12B^{T}\\\tfrac12B&0\end{pmatrix}.
\end{equation*} Equation \eqref{eq:A7} thus reduces to $2NBN+\tfrac12B^{T}=M$, and by uniqueness the solution of this equation is the solution of Eq. \eqref{eq:A7}. Its diagonal entries are
\begin{equation}
B_{jj}=\frac{H_j}{2\nu_j^{2}+\tfrac12}=\frac{2s_j^{2}H_j}{1+s_j^{2}}.
\label{eq:Bjj}
\end{equation}
For $i\neq j$ and $c_{ij}=2\nu_i\nu_j=1/(2s_is_j)>1/2$, the pair $(B_{ij},B_{ji})$ solves $c_{ij}B_{ij}+\tfrac12B_{ji}=M_{ij}$ and $c_{ij}B_{ji}+\tfrac12B_{ij}=M_{ji}$, whose determinant $c_{ij}^{2}-\tfrac14$ is positive. Hence
\begin{equation}
\begin{split}
2\big(M_{ij}B_{ij}+M_{ji}B_{ji}\big)&=\frac{2\big[c_{ij}(M_{ij}^{2}+M_{ji}^{2})-M_{ij}M_{ji}\big]}{c_{ij}^{2}-\tfrac14}\\
&=4H_iH_j\,g(s_i^{2},s_j^{2}),
\end{split}
\label{eq:A8}
\end{equation}
where the last equality follows from $M_{ij}^{2}+M_{ji}^{2}=H_iH_j(s_i^{2}+s_j^{2})/(s_is_j)$ and $M_{ij}M_{ji}=H_iH_j$. The diagonal contribution is $2M_{jj}B_{jj}=4s_j^{2}H_j^{2}/(1+s_j^{2})=2H_j^{2}g(s_j^{2},s_j^{2})$. Summing over all entries of $\operatorname{Tr}(\dot\gamma Y)=2\operatorname{Tr}(M^{T}B)$, we obtain
\begin{equation}
\FQ_{\R(V)}(h)=2\sum_{i,j}H_iH_j\,g(s_i^{2},s_j^{2}),
\label{eq:A9}
\end{equation}
which is Eq. \eqref{eq:jensenModal}.

\paragraph{Modular derivation.} Let $\mathcal{K}_V=V+iV$, a finite-dimensional complex subspace of $\Hone$. Since $V\cap iV\subset\HW\cap i\HW=\{0\}$, the subspace $V$ is a standard subspace of $\mathcal{K}_V$. The Fock space $\Gamma(\mathcal{K}_V)\subset\Gamma(\Hone)$ contains $\R(V)\Omega$, and by the one-particle structure recalled in Sec. \ref{subsec:local} \cite{Araki1963,EckmannOsterwalder1973,BrunettiGuidoLongo2002}, $\Omega$ is cyclic and separating for $\R(V)$ on $\Gamma(\mathcal{K}_V)$, with modular operator given by the second quantization of the one-particle modular operator $\Delta_V$ of $V$ in $\mathcal{K}_V$. We write $\Delta_V=e^{-2\pi K_V}$, which defines a self-adjoint operator $K_V$ on $\mathcal{K}_V$ with $J_VK_VJ_V=-K_V$, where $J_V$ is the one-particle modular conjugation. The transition probability does not depend on the representation, so that Eq. \eqref{eq:modularQFI} can be applied to $\R(V)$ on $\Gamma(\mathcal{K}_V)$, with $G_h$ affiliated with $\R(V)$, $\Omega$ in its domain and $G_h\Omega=2^{-1/2}h\otimes h\in\Gamma(\mathcal{K}_V)$. The polarizer formula of Ref. \cite[Proposition~2.4]{Longo2022}, applied to $V$ in $\mathcal{K}_V$, gives $A_V=i\tanh(\pi K_V)|_V$, because the real-orthogonal projection onto $V$ of a vector of $\mathcal{K}_V$ is the same in $\mathcal{K}_V$ and in $\Hone$. Since $A_V$ is invertible, $K_V$ has no kernel. Its spectrum therefore consists of pairs $\pm k_j$ with $k_j>0$, and $-A_V^{2}=\tanh^{2}(\pi K_V)|_V$ shows that $\tanh(\pi k_j)=s_j$ and that the spectral projection of $K_V$ onto $\{k_j,-k_j\}$ maps $V$ onto the eigenspace of $-A_V^{2}$ with eigenvalue $s_j^{2}$. We can now repeat the computation of Appendix \ref{app:jensen:regional}, which relied only on the three facts listed at its end, with $\mathcal{K}_V$, $V$ and $K_V$ in place of $\Hone$, $\HW$ and $K$. The folded spectral measure of $K_V$ in $h$ is mapped by $k\mapsto\tanh^{2}(\pi k)$ onto $\nu_{V,h}=\sum_jH_j\delta_{s_j^{2}}$, and Eq. \eqref{eq:A4} gives Eq. \eqref{eq:jensenModal} directly, in agreement with the Gaussian computation. \qed

\subsection{One-mode subalgebra}
\label{app:jensen:onemode}

We now prove Corollary \ref{cor:onemode}. On $\HW$ one has $A=i\tanh(\pi K)$ by Eq. \eqref{eq:polarizer}, hence $A^{2}=-\tanh^{2}(\pi K)$. Then $\mu(h,Ah)=0$ by antisymmetry of $A$, and $\|Ah\|^{2}=\int\tanh^{2}(\pi k)\,d\mu^{h}(k)=\bar u\|h\|^{2}$, where $\bar u$ is given by Eq. \eqref{eq:ubar}. This norm is positive because $\mu^{h}$ has no atom at $0$, and $\bar u<1$ because $\tanh^{2}<1$. Hence $\{h,Ah\}$ is a $\mu$-orthogonal basis of the two-dimensional subspace $V_1$. Since $V_1\subset\HW$ and $E_W$ is the $\mu$-orthogonal projection onto $\HW$, the compression satisfies $A_{V_1}=P_{V_1}A|_{V_1}$, so that $A_{V_1}h=Ah$. For the second basis vector, $\mu(h,A^{2}h)=-\|Ah\|^{2}=-\bar u\|h\|^{2}$ and $\mu(Ah,A^{2}h)=0$ by antisymmetry, so that $A_{V_1}Ah=-\bar u\,h$. Thus $A_{V_1}^{2}=-\bar u\,\mathds{1}$, and $V_1$ is a single mode with $s^{2}=\bar u$ and weight $H=\|h\|^{2}$. Equation \eqref{eq:jensenModal} with $g(a,a)=2a/(1+a)$ gives Eq. \eqref{eq:onemode}.

For the second part, let $V\subset\HW$ be two-dimensional and symplectic, with $h\in V$. Since $V\subset\HW$, the $\mu$-orthogonal projections satisfy $P_V=P_VE_W$, so that $A_V=P_Vi|_V=P_VA|_V$. The operator $A_V$ is antisymmetric on the two-dimensional real space $V$ and invertible, hence $A_V^{2}=-s_V^{2}\mathds{1}$ with $s_V>0$. Therefore $s_V^{2}\|h\|^{2}=\|A_Vh\|^{2}=\|P_VAh\|^{2}\le\|Ah\|^{2}=\bar u\|h\|^{2}$. Equality holds if and only if $Ah\in V$. Since $Ah\neq0$ and $\mu(h,Ah)=0$, this happens if and only if $V=\operatorname{span}_{\mathbb{R}}\{h,Ah\}=V_1$. By Eq. \eqref{eq:jensenModal}, $V$ is a single mode with weight $\|h\|^{2}$, and $\FQ_{\R(V)}(h)=4\|h\|^{4}s_V^{2}/(1+s_V^{2})$, which is strictly increasing in $s_V^{2}$. This proves $\FQ_{\R(V)}(h)\le\FQ_{\R(V_1)}(h)$, with equality only for $V=V_1$.

Finally, we show that the condition $h\in V$ is not a restriction within the finite-mode Weyl subalgebras that contain the encoding unitaries. Let $V\subset\Hone$ be finite-dimensional and symplectic with $e^{i\theta G_h}\in\R(V)$ for all $\theta$, and let $V'$ be the symplectic complement of $V$ in $\Hone$. For $w\in V'$ the Weyl operator $W(w)$ commutes with $\R(V)$, so that $W(w)G_hW(w)^{*}=G_h$. By Eq. \eqref{eq:Bshift}, $W(w)G_hW(w)^{*}=G_h+\sigma(h,w)\phi(h)+\tfrac12\sigma(h,w)^{2}$, so that $\sigma(h,w)=0$ for every $w\in V'$. Hence $h$ belongs to the symplectic complement of $V'$, which is $V$ because $V$ is finite-dimensional. \qed

\section{Proofs of the measurement results of Secs. \ref{subsec:homodyne} to \ref{subsec:generaldyne}}
\label{app:homodyne}

In this appendix we prove Eq. \eqref{eq:heisenberg}, compute the Fisher information of a single-field measurement, discuss its dependence on the working point, and compare it with the regional value. We then establish a property of symmetric spectral projections of $K$, which is also used in Appendices \ref{app:bands} and \ref{app:exactmodes}, show that the constants of Proposition \ref{prop:homodyne} are optimal, and prove Corollaries \ref{cor:eightninths} and \ref{cor:heterodyne} and Proposition \ref{prop:generaldyne}.

\subsection{Action of the excitation on the fields}
\label{app:homodyne:heisenberg}

We first show how the unitaries $e^{i\theta G_h}$ act on the Weyl operators. The argument uses only bounded operators and the functional calculus of $\phi(h)$. With the convention $W(g)=e^{i\phi(g)}$, the commutation relations of Eq. \eqref{eq:CCR} take the Weyl form
\begin{equation}
W(f)W(g)=e^{-i\sigma(f,g)/2}\,W(f+g),
\label{eq:Bweyl}
\end{equation}
with $\sigma(f,g)=2\im\langle f,g\rangle$. Applying Eq. \eqref{eq:Bweyl} twice, one finds
\begin{equation*}
W(g)W(th)W(g)^{*}=e^{it\sigma(h,g)}W(th),\qquad t\in\mathbb{R}.
\end{equation*} The left-hand side is the unitary group generated by $W(g)\phi(h)W(g)^{*}$, and the right-hand side is the unitary group generated by $\phi(h)+\sigma(h,g)\mathds{1}$. By the uniqueness of the generator in Stone's theorem, $W(g)\phi(h)W(g)^{*}=\phi(h)+\sigma(h,g)\mathds{1}$, and the functional calculus gives
\begin{equation}
W(g)\,F\big(\phi(h)\big)\,W(g)^{*}=F\big(\phi(h)+\sigma(h,g)\big)
\label{eq:Bshift}
\end{equation}
for every Borel function $F$. In words, the Weyl operator $W(g)$ translates the spectrum of $\phi(h)$ by $\sigma(h,g)$.

Let $c=\sigma(h,g)$. Since $W(g)^{*}=W(-g)$ and $\sigma(h,-g)=-c$, Eq. \eqref{eq:Bshift} and the definition of $G_h$ in Eq. \eqref{eq:generator} give
\begin{equation*}
W(g)^{*}e^{-i\theta G_h}W(g)=\exp\Big\{-\tfrac{i\theta}{2}\big[(\phi(h)-c)^{2}-\|h\|^{2}\big]\Big\}.
\end{equation*}
This operator commutes with $e^{i\theta G_h}$, since both are functions of $\phi(h)$, and their product is $\exp\{-\tfrac{i\theta}{2}[(\phi(h)-c)^{2}-\phi(h)^{2}]\}=e^{-i\theta c^{2}/2}\,W(\theta c\,h)$. Therefore
\begin{equation}
\begin{split}
e^{-i\theta G_h}W(g)e^{i\theta G_h}&=W(g)\big[W(g)^{*}e^{-i\theta G_h}W(g)\big]e^{i\theta G_h}\\
&=e^{-i\theta c^{2}/2}\,W(g)W(\theta c\,h).
\end{split}
\label{eq:Bconj}
\end{equation}
Finally, Eq. \eqref{eq:Bweyl} with $\sigma(g,\theta c\,h)=-\theta c^{2}$ gives $W(g)W(\theta c\,h)=e^{i\theta c^{2}/2}W(g+\theta c\,h)$, and the two phases cancel. Writing $T_\theta g=g+\theta\,\sigma(h,g)h$, we obtain
\begin{equation}
e^{-i\theta G_h}W(g)e^{i\theta G_h}=W(T_\theta g)\qquad\text{for all }g\in\Hone.
\label{eq:Bheis}
\end{equation}
Since $T_\theta$ is real linear, replacing $g$ by $tg$ in Eq. \eqref{eq:Bheis} and identifying the generators of the two unitary groups in $t$ yields $e^{-i\theta G_h}\phi(g)e^{i\theta G_h}=\phi(T_\theta g)$, which is Eq. \eqref{eq:heisenberg}. The map $T_\theta$ preserves the symplectic form, because $\sigma(h,h)=0$, and it preserves $\HW$, because $h\in\HW$.

\subsection{Single-field Fisher information}
\label{app:homodyne:single}

Let $g\in\HW$ and consider a sharp measurement of $\phi(g)$ in the state $\xi_\theta$. By Eq. \eqref{eq:Bheis}, its outcome has the same distribution as $\phi(T_\theta g)$ in the vacuum, namely a centered Gaussian distribution with variance $V(\theta)=\|g+\theta\sigma(h,g)h\|^{2}$. The classical Fisher information of a centered Gaussian family is $\tfrac12(\partial_\theta V/V)^{2}$, and since $\partial_\theta V(0)=2\sigma(h,g)\mu(h,g)$ we obtain
\begin{equation}
F_g=\frac{2\,\sigma(h,g)^{2}\mu(h,g)^{2}}{\|g\|^{4}}.
\label{eq:B2}
\end{equation}
To optimize over $g$, we express $\sigma(h,g)$ through the operator $A$. Since $\im\langle h,g\rangle=\re\langle ih,g\rangle$, we have $\sigma(h,g)=2\mu(ih,g)$, and since $E_W$ is the $\mu$-orthogonal projection onto $\HW$ and $g\in\HW$, $\mu(ih,g)=\mu(E_Wih,g)=\mu(Ah,g)$. Moreover $\mu(h,Ah)=0$ by antisymmetry of $A$. Writing $g=\alpha\hat h+\beta\widehat{Ah}+g_\perp$, with $\hat h=h/\|h\|$, $\widehat{Ah}=Ah/\|Ah\|$ and $g_\perp$ $\mu$-orthogonal to both, Eq. \eqref{eq:B2} becomes
\begin{equation}
\begin{split}
F_g&=8\|h\|^{2}\|Ah\|^{2}\frac{\alpha^{2}\beta^{2}}{\big(\alpha^{2}+\beta^{2}+\|g_\perp\|^{2}\big)^{2}}\\
&\le2\|h\|^{2}\|Ah\|^{2},
\end{split}
\label{eq:B3}
\end{equation}
where we used $\alpha^{2}\beta^{2}\le\tfrac14(\alpha^{2}+\beta^{2})^{2}$. Equality holds for $g_\perp=0$ and $\alpha=\pm\beta$, and the maximizing smearing functions $\hat h\pm\widehat{Ah}$ belong to $\HW$. By Eq. \eqref{eq:polarizer}, $\|Ah\|=\|\tanh(\pi K)h\|$, which proves $F_{\mathrm{hom}}(h)=2\|h\|^{2}\|\tanh(\pi K)h\|^{2}$.

\subsection{Working point}
\label{app:homodyne:workingpoint}

Since the quantum Fisher information does not depend on $\theta$, the optimization of Appendix \ref{app:homodyne:single} has been carried out at $\theta=0$. At another working point $\theta_0$ the optimal field is $\phi(T_{-\theta_0}g)$, with $T_\theta$ as in Eq. \eqref{eq:Bheis} and $g$ as above, so that, as usual in local estimation, the optimal measurement depends on the working point while its Fisher information does not. More generally, if a measurement with effects $E_x$ in a subalgebra that contains the unitaries $e^{i\theta G_h}$ has classical Fisher information $F$ at $\theta=0$, the measurement with effects $e^{i\theta_0G_h}E_xe^{-i\theta_0G_h}$ belongs to the same subalgebra and has the same classical Fisher information at $\theta_0$. All the classical Fisher informations of measurements given in the main text, including those of heterodyne and general-dyne detection, refer to measurements adapted in this way to the working point. A measurement that is kept fixed while $\theta$ varies has in general a Fisher information that depends on $\theta$. For a single field $\phi(g)$ with $\sigma(h,g)\neq0$ it even vanishes as $|\theta|\to\infty$, since the variance of the outcome grows as $\theta^{2}$.

\subsection{Comparison with the regional value}
\label{app:homodyne:bounds}

Since $\tanh^{2}(\pi k)$ is even, $\|\tanh(\pi K)h\|^{2}=\int u\,d\nu_h(u)$, and since $\nu_h$ has mass $\|h\|^{2}$, the single-field value can be written in the same form as Eq. \eqref{eq:jensenRegional},
\begin{equation}
F_{\mathrm{hom}}(h)=2\iint\frac{a+b}{2}\,d\nu_h(a)\,d\nu_h(b).
\label{eq:B4}
\end{equation}
The comparison is thus reduced to a comparison between $g(a,b)$ and $(a+b)/2$. For $a,b\in[0,1)$, a direct computation gives the two identities
\begin{align}
g(a,b)-\frac{a+b}{2}&=\frac{a(1-b)^{2}+b(1-a)^{2}}{2(1-ab)},\label{eq:B5}\\
a+b-g(a,b)&=\frac{ab\,(2-a-b)}{1-ab}.\label{eq:B6}
\end{align}
Both right-hand sides are non-negative. Integrating them against $\nu_h\otimes\nu_h$ and using Eqs. \eqref{eq:jensenRegional} and \eqref{eq:B4} yields Eq. \eqref{eq:homodyneBounds}.

For the strictness of the inequalities, note that the right-hand side of Eq. \eqref{eq:B5} vanishes only at $a=b=0$, and that of Eq. \eqref{eq:B6} only when $ab=0$. Equality in either inequality would therefore require $\nu_h\otimes\nu_h$ to be concentrated on $\{ab=0\}$, that is, $\nu_h$ to be concentrated at $u=0$. This is impossible for $h\neq0$, since $\nu_h$ is the image of $\rho_h$, which lives on $(0,\infty)$ and is mapped into $(0,1)$.

\subsection{Symmetric spectral projections}
\label{app:homodyne:projections}

The following property is used to show that the constants are optimal, and also in Appendices \ref{app:bands} and \ref{app:exactmodes}. Let $S=I\cup(-I)$ with $I\subset(0,\infty)$ a Borel set. The projection $E_K(S)$ is an even real function of $K$. It therefore commutes with $\Delta_1^{1/2}$ and, by $J_1E_K(B)J_1=E_K(-B)$, with $J_1$, hence with the Tomita operator $S_1=J_1\Delta_1^{1/2}$ on its domain. Since $\HW=\{v\in D(S_1):S_1v=v\}$, it follows that $E_K(S)\HW\subset\HW$. Moreover $E_K(S)(\HW+i\HW)=E_K(S)\HW+iE_K(S)\HW$ is dense in $E_K(S)\Hone$, so that $E_K(S)\HW\neq\{0\}$ whenever $E_K(S)\neq0$. By Sec. \ref{subsec:local}, $E_K(S)\neq0$ for every non-empty open interval $I\subset(0,\infty)$, and therefore $E_K(S)\HW\neq\{0\}$ for every such interval.

\subsection{Optimality of the constants}
\label{app:homodyne:constants}

Let $u_0\in(0,1)$ and $\delta>0$ with $[u_0-\delta,u_0+\delta]\subset(0,1)$, and let $I\subset(0,\infty)$ be the open interval mapped by $k\mapsto\tanh^{2}(\pi k)$ onto $(u_0-\delta,u_0+\delta)$. By Appendix \ref{app:homodyne:projections}, there is a normalized $h\in E_K(I\cup-I)\HW$, and its measure $\nu_h$ is supported in $[u_0-\delta,u_0+\delta]$. By Eqs. \eqref{eq:jensenRegional} and \eqref{eq:B4} and the continuity of $g$, the ratio $F_{\mathrm{hom}}/\FQ_{\M(W)}$ tends to $u_0/g(u_0,u_0)=(1+u_0)/2$ as $\delta\to0$. Letting $u_0\to0$ and $u_0\to1$ shows that the ratio takes values arbitrarily close to $1/2$ and to $1$. The constants in Eq. \eqref{eq:homodyneBounds} therefore cannot be improved, and by Appendix \ref{app:homodyne:bounds} they are not attained for $h\neq0$. \qed

\subsection{Proof of Corollary \ref{cor:eightninths}}
\label{app:homodyne:eightninths}

For $a,b\in[0,1)$ we have $1-ab\le1$ and $(1-a)(1-b)\ge0$, so that $(1-a)(1-b)/(1-ab)\ge(1-a)(1-b)$. Hence $g(a,b)\le1-(1-a)(1-b)=a+b-ab$, and explicitly
\begin{equation}
a+b-ab-g(a,b)=\frac{ab\,(1-a)(1-b)}{1-ab},
\label{eq:B7}
\end{equation}
which is non-negative and vanishes on $[0,1)^{2}$ only when $ab=0$. Integrating $a+b-ab$ against $p_h\otimes p_h$ gives $2\bar u-\bar u^{2}$, and Eq. \eqref{eq:jensenNormalized} yields $\FQ_{\M(W)}\le2\|h\|^{4}\bar u(2-\bar u)$. For $h\neq0$ the measure $p_h$ is concentrated on $(0,1)$, as shown in Appendix \ref{app:homodyne:bounds}, so that the right-hand side of Eq. \eqref{eq:B7} is positive $p_h\otimes p_h$-almost everywhere and the inequality is strict. Since $F_{\mathrm{hom}}=2\|h\|^{4}\bar u$, this proves Eq. \eqref{eq:upperubar}. Dividing Eq. \eqref{eq:onemode} by this bound gives
\begin{equation*}
\frac{\FQ_{\R(V_1)}}{\FQ_{\M(W)}}>\frac{4\bar u/(1+\bar u)}{2\bar u(2-\bar u)}=\frac{2}{(1+\bar u)(2-\bar u)}.
\end{equation*}
The function $(1+x)(2-x)=2+x-x^{2}$ takes its maximum $9/4$ on $[0,1]$ at $x=\tfrac12$, which gives the lower bound $8/9$.

To show that the constant cannot be improved, we note first that $g$ extends continuously to $[0,1]^{2}$, with $g(a,1)=g(1,b)=1$. Indeed, $1-ab\ge1-a$ and $1-ab\ge1-b$, so that $0\le(1-a)(1-b)/(1-ab)\le\min\{1-a,1-b\}$. Let $0<\epsilon<\tfrac12$ and let $I_0,I_1\subset(0,\infty)$ be open intervals with $T(I_0)\subset(0,\epsilon)$ and $T(I_1)\subset(1-\epsilon,1)$, where $T(k)=\tanh^{2}(\pi k)$. By Appendix \ref{app:homodyne:projections} there are unit vectors $h_0\in E_K(I_0\cup-I_0)\HW$ and $h_1\in E_K(I_1\cup-I_1)\HW$, which lie in orthogonal spectral subspaces of $K$. The vector $h=(h_0+h_1)/\sqrt2\in\HW$ is normalized, and $p_h$ assigns weight $\tfrac12$ to each of the intervals $(0,\epsilon)$ and $(1-\epsilon,1)$. As $\epsilon\to0$, $p_h$ converges weakly to $\tfrac12\delta_0+\tfrac12\delta_1$, so that $\bar u\to\tfrac12$ and, by the continuity of the extended $g$, $\iint g\,dp_h\,dp_h\to\tfrac14g(0,0)+\tfrac12g(0,1)+\tfrac14g(1,1)=\tfrac34$. Hence $\FQ_{\M(W)}\to\tfrac32$ and $\FQ_{\R(V_1)}=4\bar u/(1+\bar u)\to\tfrac43$, and their ratio tends to $8/9$. \qed

\subsection{Proof of Corollary \ref{cor:heterodyne}}
\label{app:homodyne:heterodyne}

\paragraph{Fisher information of heterodyne detection.} By Appendix \ref{app:jensen:onemode}, $V_1$ is a single mode with $s=\sqrt{\bar u}$. In the canonical coordinates $q=e/\sqrt{2s}$ and $p=f/\sqrt{2s}$ of Appendix \ref{app:jensen:modal}, with $e=h/\|h\|$ and $f=Ah/(s\|h\|)$, the restricted vacuum has covariance $\gamma=\nu\mathds{1}_2$ with $\nu=1/(2s)$, and Eq. \eqref{eq:A6} gives
\begin{equation*}
\dot\gamma=\|h\|^{2}\begin{pmatrix}0&1\\1&0\end{pmatrix}.
\end{equation*}
Heterodyne detection of this mode is the Gaussian measurement whose effects are proportional to the projections onto the coherent states of the mode. It belongs to $\R(V_1)$, and it can be implemented by mixing the mode with a vacuum ancilla on a balanced beam splitter and measuring conjugate quadratures of the two outputs by homodyne detection \cite{Weedbrook2012,Serafini2017}. For a centered Gaussian state with covariance $\gamma$, its outcome is a centered Gaussian random vector with covariance $\Sigma=\gamma+\tfrac12\mathds{1}_2$ in our normalization, in which the vacuum has covariance $\tfrac12\mathds{1}_2$ \cite{Weedbrook2012,Serafini2017}. Since the added noise does not depend on $\theta$, $\dot\Sigma=\dot\gamma$, and the classical Fisher information of a centered Gaussian family gives
\begin{equation*}
F_{\mathrm{het}}=\tfrac12\operatorname{Tr}\big[(\Sigma^{-1}\dot\Sigma)^{2}\big]=\frac{\|h\|^{4}}{(\nu+\tfrac12)^{2}}=\frac{4s^{2}\|h\|^{4}}{(1+s)^{2}},
\end{equation*}
which is Eq. \eqref{eq:heterodyne}. Comparing with $F_{\mathrm{hom}}=2\|h\|^{4}\bar u$, we find $F_{\mathrm{het}}>F_{\mathrm{hom}}$ if and only if $(1+\sqrt{\bar u})^{2}<2$, that is, $\bar u<(\sqrt2-1)^{2}$.

\paragraph{Bounds.} Equation \eqref{eq:upperubar} gives $\FQ_{\M(W)}<2\|h\|^{4}\bar u(2-\bar u)$, so that $F_{\mathrm{het}}/\FQ_{\M(W)}>\varphi_{\mathrm{het}}(\bar u)$ and $F_{\mathrm{hom}}/\FQ_{\M(W)}>\varphi_{\mathrm{hom}}(\bar u)$, with $\varphi_{\mathrm{het}}(x)=2/[(1+\sqrt x)^{2}(2-x)]$ and $\varphi_{\mathrm{hom}}(x)=1/(2-x)$. Let $x_*=(\sqrt2-1)^{2}$. The function $\varphi_{\mathrm{hom}}$ is increasing, so that $\varphi_{\mathrm{hom}}(x)\ge\varphi_{\mathrm{hom}}(x_*)$ for $x\ge x_*$. For $x\le x_*$ we write $y=\sqrt x\in[0,\sqrt2-1]$ and consider $\psi(y)=(1+y)^{2}(2-y^{2})$, for which $\psi'(y)=2(1+y)(2-y-2y^{2})$. The quadratic factor is positive for $0\le y<(\sqrt{17}-1)/4\approx0.78$, an interval that contains $[0,\sqrt2-1]$, so that $\psi$ is increasing and $\varphi_{\mathrm{het}}$ is decreasing on $[0,x_*]$. Hence $\varphi_{\mathrm{het}}(x)\ge\varphi_{\mathrm{het}}(x_*)$ for $x\le x_*$. Since $(1+\sqrt{x_*})^{2}=2$, both functions take the value $1/(2-x_*)=1/(2\sqrt2-1)$ at $x_*$, and the second bound of Eq. \eqref{eq:heterodyneBounds} follows. Finally, $\varphi_{\mathrm{het}}(x)\to1$ as $x\to0$, while $F_{\mathrm{het}}\le\FQ_{\R(V_1)}\le\FQ_{\M(W)}$ by monotonicity, which proves the last statement.

\paragraph{Sharpness.} To show that the constant $1/(2\sqrt2-1)$ cannot be improved, we repeat the construction of Appendix \ref{app:homodyne:eightninths} with unequal weights. With $\epsilon$, $h_0$ and $h_1$ as there, let $h=\sqrt{1-x_*}\,h_0+\sqrt{x_*}\,h_1$, which is normalized. The measure $p_h$ assigns the weight $1-x_*$ to $(0,\epsilon)$ and the weight $x_*$ to $(1-\epsilon,1)$, and as $\epsilon\to0$ it converges weakly to $(1-x_*)\delta_0+x_*\delta_1$. Hence $\bar u\to x_*$ and, by the continuity of the extended $g$,
\begin{equation*}
\iint g\,dp_h\,dp_h\to(1-x_*)^{2}g(0,0)+2x_*(1-x_*)g(0,1)+x_*^{2}g(1,1)=x_*(2-x_*),
\end{equation*}
so that $\FQ_{\M(W)}\to2x_*(2-x_*)$. Since $F_{\mathrm{hom}}=2\bar u$ and $F_{\mathrm{het}}=4\bar u/(1+\sqrt{\bar u})^{2}$ for $\|h\|=1$, and $(1+\sqrt{x_*})^{2}=2$, both $F_{\mathrm{hom}}/\FQ_{\M(W)}$ and $F_{\mathrm{het}}/\FQ_{\M(W)}$ tend to $1/(2-x_*)=1/(2\sqrt2-1)$. \qed

\subsection{Proof of Proposition \ref{prop:generaldyne}}
\label{app:homodyne:generaldyne}

Since all the Fisher informations involved scale as $\|h\|^{4}$, we take $\|h\|=1$. By Appendix \ref{app:homodyne:heterodyne}, in canonical coordinates of the mode the restricted vacuum has covariance $\gamma=\nu\mathds{1}_2$, with $\nu=1/(2s)$ and $s=\sqrt{\bar u}$, and $\dot\gamma$ has zero diagonal and unit off-diagonal entries. A rotation of phase space by $\pi/4$ is symplectic and orthogonal, leaves $\gamma$ invariant, maps general-dyne measurements to general-dyne measurements, and brings $\dot\gamma$ to $D=\operatorname{diag}(1,-1)$. We may therefore work with $\gamma$ and $D$.

A general-dyne measurement with seed covariance $\gamma_{\mathrm{s}}$ produces a centered Gaussian outcome with covariance $\Sigma=\gamma+\gamma_{\mathrm{s}}$ \cite{Weedbrook2012,Serafini2017}, and since $\gamma_{\mathrm{s}}$ does not depend on $\theta$, $\dot\Sigma=D$. Its classical Fisher information is $F=\tfrac12\operatorname{Tr}[(\Sigma^{-1}D)^{2}]$. The optimization over seeds proceeds in three steps.

First, mixed seeds cannot help. Every covariance matrix of a Gaussian state can be written as $\gamma_{\mathrm{s}}=\gamma_{\mathrm{p}}+\xi$, with $\gamma_{\mathrm{p}}$ the covariance matrix of a pure Gaussian state and $\xi\ge0$ \cite{Serafini2017}. The outcome of the seed $\gamma_{\mathrm{s}}$ then has the same law as the outcome of the seed $\gamma_{\mathrm{p}}$ plus independent Gaussian noise of covariance $\xi$, which is a classical post-processing and cannot increase the classical Fisher information. It is therefore enough to consider pure seeds.

Second, the seed should be squeezed along the eigenvectors of $D$. A pure seed has eigenvalues $t/2$ and $1/(2t)$, with $t>0$, along two orthogonal directions that form an angle $\psi$ with the eigenvectors of $D$, and the limits $t\to0$ and $t\to\infty$ give homodyne detection. The matrix $\Sigma$ has eigenvalues $\lambda_1=\nu+t/2$ and $\lambda_2=\nu+1/(2t)$, and in its eigenbasis $D$ has diagonal entries $\pm\cos2\psi$ and off-diagonal entries $\sin2\psi$. A direct computation gives
\begin{equation}
F=\frac12\Big[\cos^{2}2\psi\,\big(\lambda_1^{-2}+\lambda_2^{-2}\big)+\frac{2\sin^{2}2\psi}{\lambda_1\lambda_2}\Big]\le\frac12\big(\lambda_1^{-2}+\lambda_2^{-2}\big),
\label{eq:B8}
\end{equation}
since $\lambda_1^{-2}+\lambda_2^{-2}\ge2/(\lambda_1\lambda_2)$.

Third, along this one-parameter family the Fisher information has no interior maximum. With $F_{\mathrm{hom}}=2s^{2}$ and $\nu+t/2=(1+st)/(2s)$, the right-hand side of Eq. \eqref{eq:B8} equals $F_{\mathrm{hom}}R$, with
\begin{equation*}
R=\frac{1}{(1+st)^{2}}+\frac{1}{(1+s/t)^{2}}.
\end{equation*}
In the variable $x=t+1/t\ge2$ a direct computation gives
\begin{equation}
R=\frac{s^{2}x^{2}+2sx+2-2s^{2}}{(1+sx+s^{2})^{2}},\qquad\frac{dR}{dx}=\frac{2s\,(s^{3}x+3s^{2}-1)}{(1+sx+s^{2})^{3}}.
\label{eq:B9}
\end{equation}
The numerator of $dR/dx$ is increasing in $x$, so that $dR/dx$ changes sign at most once, from negative to positive. Hence $R$ has no interior maximum on $[2,\infty)$, and its supremum is attained at $x=2$ or approached as $x\to\infty$. At $x=2$, that is, $t=1$, the seed is the vacuum, the measurement is heterodyne detection, and $R=2/(1+s)^{2}$, which gives $F_{\mathrm{het}}$ of Eq. \eqref{eq:heterodyne}. As $x\to\infty$, $R\to1$, which is the value $F_{\mathrm{hom}}$ of the optimal homodyne measurement, attained by the sharp measurement of the field $\phi(g)$ with $g\propto\hat h\pm\widehat{Ah}\in V_1$ of Appendix \ref{app:homodyne:single}. Therefore $F\le\max\{F_{\mathrm{hom}},F_{\mathrm{het}}\}$, and by Corollary \ref{cor:heterodyne} the maximum is $F_{\mathrm{het}}$ for $\bar u\le(\sqrt2-1)^{2}$ and $F_{\mathrm{hom}}$ for $\bar u\ge(\sqrt2-1)^{2}$. \qed

\section{Proof of Theorems \ref{thm:bands} and \ref{thm:purity}, Corollary \ref{cor:nested} and Proposition \ref{prop:lowerbound}}
\label{app:bands}

The proof of Theorem \ref{thm:bands} relies on a few elementary properties of the function $g$, which we establish first. We then construct the band subspaces, write the gap as a Jensen gap, bound it, and prove its strict positivity. Next we derive the relative bound of Theorem \ref{thm:bands} and the dyadic refinement of Corollary \ref{cor:nested}. Finally we prove Theorem \ref{thm:purity} and Proposition \ref{prop:lowerbound}. Appendices \ref{app:bands:subspaces}, \ref{app:bands:jensen} and \ref{app:bands:strict} apply to every partition of $[0,\infty)$ into finitely many intervals of positive length, and they are used for both constructions.

\subsection{Properties of $g$}
\label{app:bands:g}

The function $g(a,b)=(a+b-2ab)/(1-ab)$ is symmetric in its arguments. It satisfies $0\le g\le1$ on $[0,1)^{2}$. The upper bound follows from $(1-a)(1-b)\ge0$, and the lower bound from $(1-a)(1-b)\le1-ab$, which is equivalent to $a+b\ge2ab$ and holds because $a\ge ab$ and $b\ge ab$. Its derivatives are
\begin{equation}
\begin{split}
\partial_ag(a,b)&=\frac{(1-b)^{2}}{(1-ab)^{2}},\\
\partial_a^{2}g(a,b)&=\frac{2b(1-b)^{2}}{(1-ab)^{3}}.
\end{split}
\label{eq:C1}
\end{equation}
Since $1-b\le1-ab$, we have $0\le\partial_ag\le1$, so that $g$ is non-decreasing and $1$-Lipschitz in each argument. The same inequality gives $\partial_a^{2}g\le2b/(1-ab)$, and since $b(1-a)\le1-ab$ we obtain
\begin{equation}
0\le\partial_a^{2}g(a,b)\le\frac{2}{1-a}\qquad\text{for all }b\in[0,1).
\label{eq:C2}
\end{equation}
For $b\in(0,1)$ the second derivative is strictly positive, so that $g(\cdot,b)$ is strictly convex. By symmetry, the same statements hold in the second argument.

\subsection{Band subspaces}
\label{app:bands:subspaces}

Let $T(k)=\tanh^{2}(\pi k)$, which maps $[0,\infty)$ increasingly onto $[0,1)$. For a band $I\subset[0,\infty)$ with $\nu_h(T(I))>0$ we set $S_I=I\cup(-I)$, $H_I=\|E_K(S_I)h\|^{2}=\nu_h(T(I))$ and $e_I=E_K(S_I)h/\sqrt{H_I}$, which is the vector of Eq. \eqref{eq:bandvector}. By Appendix \ref{app:homodyne:projections}, $e_I\in\HW$. The operator $A=i\tanh(\pi K)$ commutes with $E_K(S_I)$ and preserves $\HW$, and
\begin{equation}
s_I^{2}=\|Ae_I\|^{2}=\langle e_I,\tanh^{2}(\pi K)e_I\rangle
\label{eq:C3a}
\end{equation}
is the conditional mean of $u$ on $T(I)$, as stated in Eq. \eqref{eq:condmean}. Indeed, by the definition of $\nu_h$ as the image of the folded measure, $\langle e_I,\tanh^{2}(\pi K)e_I\rangle=H_I^{-1}\int_{S_I}\tanh^{2}(\pi k)\,d\mu^{h}(k)=H_I^{-1}\int_{T(I)}u\,d\nu_h(u)$. The value $s_I^{2}$ is strictly positive because $\nu_h$ has no atom at $0$, and smaller than $1$. We set $f_I=Ae_I/s_I\in\HW$.

We now show that these vectors define one independent mode per band. Vectors associated with different bands lie in mutually orthogonal spectral subspaces of $K$, which are invariant under $A$, and they are therefore $\mu$-orthogonal. Within a band, $\mu(e_I,f_I)=0$ by antisymmetry of $A$. Hence $\{e_I,f_I\}_I$ is $\mu$-orthonormal and spans a subspace $V\subset\HW$ with $h=\sum_I\sqrt{H_I}\,e_I\in V$. Since $V\subset\HW$, the compression satisfies $A_V=P_VA|_V$, and $A_Ve_I=s_If_I$. Moreover $Af_I=-\tanh^{2}(\pi K)e_I/s_I$ lies in the spectral subspace of the band $I$, so that its components along the vectors of the other bands vanish. Its component along $e_I$ is $-s_I$, by Eq. \eqref{eq:C3a}, and its component along $f_I$ is $\mu(f_I,Af_I)=0$, by antisymmetry of $A$. Therefore $A_Vf_I=-s_Ie_I$. In particular $A_V$ is invertible, so that $\sigma$ is non-degenerate on $V$, and Theorem \ref{thm:jensen} gives $\FQ_{\R(V)}(h)=2\iint g\,d\nu_V\,d\nu_V$ with
\begin{equation}
\nu_V=\sum_IH_I\,\delta_{s_I^{2}}.
\label{eq:C4}
\end{equation}
Bands with equal values of $s_I$ merge into a single eigenspace of $-A_V^{2}$, and Eq. \eqref{eq:C4} remains valid. The measure $\nu_V$ is obtained from $\nu_h$ by replacing its restriction to each $T(I)$ with a point mass of the same weight at the conditional mean. Equivalently, $p_{V,h}=\nu_V/\|h\|^{2}$ is the law of the conditional mean, given the band, of a random variable with law $p_h$.

\subsection{Jensen decomposition}
\label{app:bands:jensen}

Let $h\neq0$ and let $U,U'$ be independent random variables with law $p_h$. Denote by $\mathsf{M}U$ the conditional mean of $U$ given the band that contains it, so that $\mathsf{M}U$ has law $p_{V,h}$, and $\mathsf{M}U$ and $U'$ are independent. By Eq. \eqref{eq:jensenNormalized}, the gap can be written as a telescopic sum,
\begin{equation}
\FQ_{\M(W)}-\FQ_{\R(V)}=2\|h\|^{4}\big(\mathcal{T}_1+\mathcal{T}_2\big),
\label{eq:C5}
\end{equation}
with $\mathcal{T}_1=\mathbb{E}[g(U,U')-g(\mathsf{M}U,U')]$ and $\mathcal{T}_2=\mathbb{E}[g(\mathsf{M}U,U')-g(\mathsf{M}U,\mathsf{M}U')]$. Conditioning $\mathcal{T}_1$ on $U'=b$, and $\mathcal{T}_2$ on $\mathsf{M}U=b$ after using the symmetry of $g$, both terms become averages over $b\in[0,1)$ of
\begin{equation}
D(b)=\sum_IP_I\,\mathbb{E}\big[g(U,b)-g(m_I,b)\,\big|\,U\in T(I)\big],
\label{eq:C6}
\end{equation}
where $P_I=H_I/\|h\|^{2}$ and $m_I=s_I^{2}$. Each conditional expectation in Eq. \eqref{eq:C6} is non-negative by Jensen's inequality, because $g(\cdot,b)$ is convex and $m_I$ is the conditional mean of $U$ on $T(I)$. This proves the left inequality in Eq. \eqref{eq:bandBound}.

\subsection{Upper bound}
\label{app:bands:upper}

We bound each conditional expectation in Eq. \eqref{eq:C6}, treating separately the bulk bands and the tail. Consider first a bulk band $I=[k_-,k_+)$ with $k_+\le\kappa$ and $k_+-k_-=\delta$. Taylor's formula with Lagrange remainder, together with Eq. \eqref{eq:C2} and the vanishing of the conditional expectation of the linear term, gives
\begin{equation}
\mathbb{E}\big[g(U,b)-g(m_I,b)\,\big|\,I\big]\le\frac{\operatorname{Var}(U\,|\,I)}{1-T(k_+)},
\label{eq:C7}
\end{equation}
where we used that the intermediate point lies in $T(I)\subset[T(k_-),T(k_+))$. A random variable with values in an interval of length $\ell$ has variance at most $\ell^{2}/4$. Since $T'(k)=2\pi\tanh(\pi k)\operatorname{sech}^{2}(\pi k)\le2\pi\operatorname{sech}^{2}(\pi k_-)$ on $I$, we have $\ell\le2\pi\delta\operatorname{sech}^{2}(\pi k_-)$. With $1-T(k_+)=\operatorname{sech}^{2}(\pi k_+)$ and $\cosh(x+\pi\delta)\le e^{\pi\delta}\cosh x$ for $x\ge0$, we obtain
\begin{equation}
\begin{split}
\frac{\operatorname{Var}(U\,|\,I)}{1-T(k_+)}&\le\pi^{2}\delta^{2}\operatorname{sech}^{2}(\pi k_-)\frac{\cosh^{2}(\pi k_+)}{\cosh^{2}(\pi k_-)}\\
&\le\pi^{2}\delta^{2}e^{2\pi\delta}.
\end{split}
\label{eq:C8}
\end{equation}
On the tail band we use the Lipschitz property instead. Both $U$ and $m_I$ lie in $T([\kappa,\infty))=[T(\kappa),1)$, an interval of length $1-T(\kappa)=\operatorname{sech}^{2}(\pi\kappa)\le4e^{-2\pi\kappa}$, so that the conditional expectation is at most $4e^{-2\pi\kappa}$. Summing over bands, and using $\sum_{I\,\mathrm{bulk}}P_I\le1$, we obtain
\begin{equation}
0\le D(b)\le\pi^{2}\delta^{2}e^{2\pi\delta}+4e^{-2\pi\kappa}P_{\mathrm{tail}},
\label{eq:C9}
\end{equation}
with $P_{\mathrm{tail}}=\|E_K(|K|\ge\kappa)h\|^{2}/\|h\|^{2}$. Since $\mathcal{T}_1$ and $\mathcal{T}_2$ are averages of $D$, each of them obeys the same bound, and Eq. \eqref{eq:C5} gives the right inequality in Eq. \eqref{eq:bandBound}.

\subsection{Strict positivity}
\label{app:bands:strict}

Since $K$ has purely absolutely continuous spectrum, $\mu^{h}$ and $\rho_h$ are absolutely continuous. The map $T$ is a $C^{1}$ diffeomorphism of $(0,\infty)$ onto $(0,1)$ with positive derivative, so that $\nu_h$ is absolutely continuous as well. Every band with positive mass therefore carries a conditional law of $U$ that is not concentrated at a single point, and $U'\in(0,1)$ almost surely. For $b\in(0,1)$, strict convexity of $g(\cdot,b)$ makes each conditional expectation in Eq. \eqref{eq:C6} strictly positive, so that $D(b)>0$. Hence $\mathcal{T}_1=\mathbb{E}[D(U')]>0$, and the gap is strictly positive for $h\neq0$.

\subsection{Relative error}
\label{app:bands:relative}

We now prove Eq. \eqref{eq:bandBoundRel}. The key observation is that the curvature of $g(\cdot,b)$ is proportional to $b$. From Eq. \eqref{eq:C1} and $1-b\le1-ab$ we have
\begin{equation}
0\le\partial_a^{2}g(a,b)\le\frac{2b}{1-ab}\le\frac{2b}{1-a},
\label{eq:C11}
\end{equation}
which refines Eq. \eqref{eq:C2}. Repeating the estimate of Eq. \eqref{eq:C7} for a bulk band with Eq. \eqref{eq:C11} in place of Eq. \eqref{eq:C2} multiplies the right-hand side of Eq. \eqref{eq:C8} by $b$. For the tail we use the first derivative. Since $\partial_ag(\cdot,b)$ is non-decreasing, it ranges between its value $(1-b)^{2}$ at $a=0$ and its limit $1$ as $a\to1$. Subtracting the linear function $(1-b)^{2}a$, which does not change the Jensen gap, leaves a function whose derivative lies in $[0,1-(1-b)^{2}]\subset[0,2b]$. Its conditional expectation on the tail is therefore at most $2b$ times the length $\operatorname{sech}^{2}(\pi\kappa)\le4e^{-2\pi\kappa}$ of $T([\kappa,\infty))$. Summing over bands, we obtain
\begin{equation}
0\le D(b)\le b\Big[\pi^{2}\delta^{2}e^{2\pi\delta}+8e^{-2\pi\kappa}P_{\mathrm{tail}}\Big].
\label{eq:C12}
\end{equation}
In Eq. \eqref{eq:C5}, $\mathcal{T}_1=\mathbb{E}[D(U')]$ and $\mathcal{T}_2=\mathbb{E}[D(\mathsf{M}U)]$, and both $U'$ and $\mathsf{M}U$ have mean $\bar u$, because the conditional mean preserves the mean. Hence
\begin{equation}
\FQ_{\M(W)}-\FQ_{\R(V)}\le4\|h\|^{4}\bar u\Big[\pi^{2}\delta^{2}e^{2\pi\delta}+8e^{-2\pi\kappa}P_{\mathrm{tail}}\Big].
\label{eq:C13}
\end{equation}
By Proposition \ref{prop:homodyne}, $\FQ_{\M(W)}\ge F_{\mathrm{hom}}=2\|h\|^{4}\bar u$. Dividing Eq. \eqref{eq:C13} by this lower bound and using $P_{\mathrm{tail}}\le1$ gives Eq. \eqref{eq:bandBoundRel}.

\subsection{Dyadic refinement}
\label{app:bands:dyadic}

For $\delta_m=\ln2/(\pi2^{m})$ and $\kappa_m=m\ln2/\pi$, the number of bulk bands at level $m$ is $\kappa_m/\delta_m=m2^{m}$. We first show that the subspaces are nested. Since $\delta_{m+1}=\delta_m/2$, every bulk band of level $m$ is the union of two bulk bands of level $m+1$. Since $\kappa_m/\delta_{m+1}=m2^{m+1}$ and $\kappa_{m+1}/\delta_{m+1}=(m+1)2^{m+1}$ are integers, the tail of level $m$ is the union of the bulk bands of level $m+1$ contained in $[\kappa_m,\kappa_{m+1})$ and of the tail of level $m+1$. If a band $I$ of level $m$ is the union of bands $I'_k$ of level $m+1$, then $E_K(S_I)h=\sum_kE_K(S_{I'_k})h$, so that $e_I$ lies in the span of the $e_{I'_k}$. Since $Ae_{I'_k}=s_{I'_k}f_{I'_k}$, the vector $f_I=Ae_I/s_I$ lies in the span of the $f_{I'_k}$. Therefore $V_m\subset V_{m+1}$ and $\N_m\subset\N_{m+1}$, and the quantum Fisher information is non-decreasing in $m$ by monotonicity under inclusion.

Next, we specialize the bound. For $m\ge1$ we have $2\pi\delta_m=2\ln2/2^{m}\le\ln2$, so that $e^{2\pi\delta_m}\le2$, while $4\pi^{2}\delta_m^{2}=4\ln^{2}2/4^{m}$ and $e^{-2\pi\kappa_m}=4^{-m}$. With $\|E_K(|K|\ge\kappa_m)h\|\le\|h\|$, Eq. \eqref{eq:bandBound} gives the absolute bound in Eq. \eqref{eq:nestedBound}, and the left inequality is strict by Appendix \ref{app:bands:strict}. Similarly, $2\pi^{2}\delta_m^{2}e^{2\pi\delta_m}\le4\ln^{2}2/4^{m}$, and Eq. \eqref{eq:bandBoundRel} gives the relative bound.

Finally, we express the bound in terms of the number of modes. For $N\ge3$ let $m(N)$ be the largest $m\ge1$ with $m2^{m}+1\le N$, which exists because $1\cdot2^{1}+1=3$, and set $\N_{(N)}=\N_{m(N)}$. This family is nested, $\N_{(N)}$ has at most $N$ modes, and its quantum Fisher information is non-decreasing in $N$. Maximality of $m=m(N)$ gives $N-1<(m+1)2^{m+1}$, hence $4^{-m}<4(m+1)^{2}/(N-1)^{2}$. Since $N\ge m2^{m}+1>2^{m}$, we have $m<\log_2N$, so that $m+1<\log_2N+1\le2\log_2N$. Using also $N-1\ge N/2$, we obtain $4^{-m}<64(\ln N)^{2}/(N^{2}\ln^{2}2)$, and Eq. \eqref{eq:nestedBound} yields
\begin{equation}
\begin{split}
0&<\FQ_{\M(W)}(h)-\FQ_{\N_{(N)}}(h)\le C\,\frac{(\ln N)^{2}}{N^{2}}\,\|h\|^{4},\\
C&=512+\frac{1024}{\ln^{2}2}.
\end{split}
\label{eq:C10}
\end{equation}
The numerical value is $C\approx2.64\times10^{3}$. \qed

\subsection{Purity-adapted bands}
\label{app:bands:purity}

We now prove Theorem \ref{thm:purity}. Let $N\ge1$ and let $I_j=[\kappa_{j-1},\kappa_j)$, $j=1,\dots,N$, be the bands of the theorem. In the variable $t=\operatorname{sech}(\pi k)=(1-u)^{1/2}$, the band $I_j$ corresponds to $t\in(1-j/N,1-(j-1)/N]$. Writing $i=N-j\in\{0,\dots,N-1\}$, its image $T(I_j)$ is therefore the set of $u$ with $1-u\in(i^{2}/N^{2},(i+1)^{2}/N^{2}]$, an interval of length
\begin{equation}
\ell_i=\frac{2i+1}{N^{2}},
\label{eq:C14}
\end{equation}
whose points satisfy $1-u>i^{2}/N^{2}$. Every band has positive length, so that Appendices \ref{app:bands:subspaces} and \ref{app:bands:jensen} apply. The subspace $V^{\mathrm{p}}_N$ is symplectic, contains $h$, and has one mode for each band with positive mass, hence at most $N$ modes. The gap has the form of Eq. \eqref{eq:C5}, with $D(b)$ given by Eq. \eqref{eq:C6}.

For $i\ge1$, Taylor's formula with Eq. \eqref{eq:C11} gives, as in Eq. \eqref{eq:C7},
\begin{equation}
\mathbb{E}\big[g(U,b)-g(m_I,b)\,\big|\,I\big]\le\frac{b\operatorname{Var}(U\,|\,I)}{i^{2}/N^{2}}\le\frac{b\,\ell_i^{2}N^{2}}{4i^{2}}=\frac{(2i+1)^{2}}{4i^{2}}\,\frac{b}{N^{2}}\le\frac{9b}{4N^{2}},
\label{eq:C15}
\end{equation}
since $(2i+1)/i\le3$. For $i=0$, that is, for the band $I_N=[\kappa_{N-1},\infty)$ that contains the highest frequencies, the argument of Appendix \ref{app:bands:relative} for the tail applies with the length $\ell_0=1/N^{2}$, and the conditional expectation is at most $2b/N^{2}$. Summing over bands gives $D(b)\le9b/(4N^{2})$. As in Eq. \eqref{eq:C13}, the two terms of Eq. \eqref{eq:C5} are then bounded by $9\bar u/(4N^{2})$ each, and
\begin{equation}
\FQ_{\M(W)}-\FQ_{\R(V^{\mathrm{p}}_N)}\le\frac{9\,\bar u\,\|h\|^{4}}{N^{2}}.
\label{eq:C16}
\end{equation}
Since $\bar u<1$ and $\FQ_{\M(W)}\ge2\|h\|^{4}\bar u$ by Proposition \ref{prop:homodyne}, this gives the two bounds of Eq. \eqref{eq:purityBound}. The left inequality is strict by Appendix \ref{app:bands:strict}.

For the nesting, let $N=2^{m}$. The edges of level $m$ are the points $\operatorname{sech}(\pi\kappa_j)=1-j/2^{m}$, and they are also edges of level $m+1$, with $j$ replaced by $2j$. Each band of level $m$ is therefore the union of two bands of level $m+1$, and the argument of Appendix \ref{app:bands:dyadic} gives $V^{\mathrm{p}}_{2^{m}}\subset V^{\mathrm{p}}_{2^{m+1}}$, hence $\mathcal{P}_m\subset\mathcal{P}_{m+1}$. For $m=0$ there is a single band $[0,\infty)$, so that $e_I=h/\|h\|$, $f_I=Ah/\|Ah\|$, and $V^{\mathrm{p}}_1=V_1$. Finally, for $N\ge1$ let $m$ satisfy $2^{m}\le N<2^{m+1}$, so that $4^{-m}<4/N^{2}$. Equation \eqref{eq:purityBound} with $2^{m}$ in place of $N$ gives the bounds $36\|h\|^{4}/N^{2}$ and $18/N^{2}$ of Eq. \eqref{eq:purityNested}. Since $\mathcal{P}_0=\R(V_1)\subset\mathcal{P}_{(N)}$, monotonicity and Corollary \ref{cor:eightninths} give the relative bound $1/9$. \qed

\subsection{Lower bound for purity-adapted bands}
\label{app:bands:lower}

We now prove Proposition \ref{prop:lowerbound}. The vectors used below concentrate the excitation near the two ends of a single purity-adapted band, either the lowest band $I_1$ or the band $I_{N-1}$, in which $1-u$ lies between $1/N^{2}$ and $4/N^{2}$. In the first case the absolute gap is only of order $N^{-3}$, but the regional value is small as well, and the relative error is of order $N^{-2}$. In the second case the regional value is close to the global one, and the absolute gap is of order $N^{-2}$, with $N^{2}$ times the gap tending to $9/20$ for $\|h\|=1$.

\paragraph{Relative error.} Let $N\ge1$. By Appendix \ref{app:bands:purity}, the lowest band $I_1=[0,\kappa_1)$ has image $T(I_1)=[0,\ell_N)$, with $\ell_N=(2N-1)/N^{2}$, which is the length $\ell_{N-1}$ of Eq. \eqref{eq:C14}. Let $0<\epsilon<\ell_N/2$ and choose open intervals $J_0,J_1\subset I_1\setminus\{0\}$ with $T(J_0)\subset(0,\epsilon)$ and $T(J_1)\subset(\ell_N-\epsilon,\ell_N)$. By Appendix \ref{app:homodyne:projections} there are unit vectors $h_0\in E_K(J_0\cup-J_0)\HW$ and $h_1\in E_K(J_1\cup-J_1)\HW$, which lie in orthogonal spectral subspaces of $K$, and $h=(h_0+h_1)/\sqrt2\in\HW$ is normalized. Its measure $p_h$ is supported in $T(I_1)$ and assigns weight $\tfrac12$ to each of the intervals $(0,\epsilon)$ and $(\ell_N-\epsilon,\ell_N)$. Only the band $I_1$ has positive mass, so that $V^{\mathrm{p}}_N=V_1$ and, by Eq. \eqref{eq:jensenModal}, $\FQ_{\R(V^{\mathrm{p}}_N)}=2g(\bar u,\bar u)$. As $\epsilon\to0$, $p_h$ converges weakly to $\tfrac12\delta_0+\tfrac12\delta_{\ell_N}$, and $\bar u\to\ell_N/2$. Since $g$ is continuous on $[0,\ell_N]^{2}$, with $\ell_N\le1$ and the continuous extension of Appendix \ref{app:homodyne:eightninths} when $\ell_N=1$, we obtain
\begin{equation*}
\begin{split}
\frac{\FQ_{\M(W)}}{2}&\to\tfrac14\big[g(0,0)+2g(0,\ell_N)+g(\ell_N,\ell_N)\big]=\frac{\ell_N(2+\ell_N)}{2(1+\ell_N)},\\
\frac{\FQ_{\R(V^{\mathrm{p}}_N)}}{2}&\to g\big(\tfrac{\ell_N}{2},\tfrac{\ell_N}{2}\big)=\frac{2\ell_N}{2+\ell_N},
\end{split}
\end{equation*}
where we used $g(a,0)=a$ and $g(a,a)=2a/(1+a)$. The difference of the two limits is $\ell_N^{3}/[2(1+\ell_N)(2+\ell_N)]$, and the relative gap therefore tends to $\ell_N^{2}/(2+\ell_N)^{2}$. This proves the first inequality of Eq. \eqref{eq:lowerbound}. For the second one, $\ell_N/(2+\ell_N)=(2N-1)/(2N^{2}+2N-1)$, and $(2N-1)(2N+1)-(2N^{2}+2N-1)=2N(N-1)\ge0$, so that $\ell_N/(2+\ell_N)\ge1/(2N+1)$, with equality for $N=1$.

\paragraph{Absolute error.} For Eq. \eqref{eq:lowerboundAbs}, let $N\ge2$ and consider the band $I_{N-1}$, which corresponds to $i=1$ in Appendix \ref{app:bands:purity}, so that $T(I_{N-1})$ is the set of $u$ with $1-u\in(1/N^{2},4/N^{2}]$. Let $c=1/N^{2}\le\tfrac14$, $a=1-c$ and $b=1-4c$. As above, there are normalized vectors $h\in\HW$ whose measure $p_h$ is supported in $T(I_{N-1})$ and converges weakly to $\tfrac12\delta_a+\tfrac12\delta_b$, so that $V^{\mathrm{p}}_N=V_1$ and $\bar u\to(a+b)/2$. Using $1-g(x,y)=(1-x)(1-y)/(1-xy)$, the two limits give
\begin{equation*}
\begin{split}
\FQ_{\M(W)}-\FQ_{\R(V^{\mathrm{p}}_N)}&\to2\Big[\frac{5c}{4-5c}-\frac14\Big(\frac{c}{2-c}+\frac{8c}{5-4c}+\frac{4c}{2-4c}\Big)\Big]=2c\,q(c),\\
q(c)&=\frac{9\,(8c^{2}-15c+4)}{4\,(2-c)(1-2c)(5-4c)(4-5c)}.
\end{split}
\end{equation*}
The function $q$ is positive on $(0,\tfrac14]$, tends to $9/40$ as $c\to0$, and equals $27/154$ at $c=\tfrac14$. A direct computation shows that its derivative vanishes only once in this interval, at $c\approx0.111$, where it changes sign from positive to negative, so that $q\ge27/154$ on $(0,\tfrac14]$. Hence the absolute gap tends to a value of at least $54c/154=27/(77N^{2})$, which proves Eq. \eqref{eq:lowerboundAbs}. As $N\to\infty$, $N^{2}$ times this limit tends to $9/20$. \qed

\section{Approximation by test functions}
\label{app:testfunctions}

In this appendix we prove Lemma \ref{lem:testfunctions} and show that the sharp constants of Sec. \ref{sec:results} remain sharp on the class of test functions. The idea of the proof of the lemma is to approximate the band vectors by vectors of test functions, while keeping $h$ exactly inside the approximating subspace, and then to use the continuity of the Gaussian quantum Fisher information.

\subsection{Proof of Lemma \ref{lem:testfunctions}}
\label{app:testfunctions:proof}

Let $h=[f]$ with $f\in C_c^{\infty}(W,\mathbb{R})$, let $V\subset\HW$ be one of the band subspaces of Theorem \ref{thm:bands} or Theorem \ref{thm:purity} with $\mu$-orthonormal basis $\{e_I,f_I\}_{I=1}^{r}$ as in Appendix \ref{app:bands:subspaces}, and let $\epsilon>0$. Since $V$ is built only from bands with positive mass, all the weights $H_I$ are positive.

\paragraph{Approximating subspace.} The vectors $[\varphi]$ with $\varphi\in C_c^{\infty}(W,\mathbb{R})$ are dense in $\HW$, by the definition of $\HW$. For $\eta>0$ we choose such vectors $\tilde e_I$, $I=2,\dots,r$, and $\tilde f_I$, $I=1,\dots,r$, within distance $\eta$ of $e_I$ and $f_I$, and we set
\begin{equation}
\tilde e_1=\frac{1}{\sqrt{H_1}}\Big(h-\sum_{I=2}^{r}\sqrt{H_I}\,\tilde e_I\Big).
\label{eq:D1}
\end{equation}
Since $h$ and the $\tilde e_I$ are vectors of real test functions supported in $W$, so is $\tilde e_1$, and since $h=\sum_I\sqrt{H_I}\,e_I$, we have $\|\tilde e_1-e_1\|\le\eta\sum_{I\ge2}\sqrt{H_I/H_1}$. Let $\widetilde V$ be the real span of the $2r$ vectors $\{\tilde e_I,\tilde f_I\}$. By construction $h\in\widetilde V$, so that $G_h$ is affiliated with $\R(\widetilde V)$.

\paragraph{Continuity.} In the basis $\{\tilde v_a\}=\{\tilde e_I,\tilde f_I\}$ we define the Gram matrices $\tilde\gamma_{ab}=\mu(\tilde v_a,\tilde v_b)$ and $\tilde\Lambda_{ab}=\sigma(\tilde v_a,\tilde v_b)$, and, following Eq. \eqref{eq:covderivative}, the tangent $\dot{\tilde\gamma}_{ab}=\sigma(h,\tilde v_a)\mu(h,\tilde v_b)+\sigma(h,\tilde v_b)\mu(h,\tilde v_a)$. These matrices depend continuously on the basis vectors, and they converge to the corresponding matrices of $V$ in the basis $\{e_I,f_I\}$ as $\eta\to0$. In particular $\tilde\gamma$ converges to the identity, so that for $\eta$ small enough the $2r$ vectors are linearly independent and $\dim\widetilde V=2r$. Non-degeneracy of $\tilde\Lambda$ is an open condition, so that it also holds for $\eta$ small enough, and all symplectic eigenvalues of $\tilde\gamma$ then exceed $1/2$ by Sec. \ref{subsec:modal}, since $\widetilde V\subset\HW$.

By Appendix \ref{app:jensen:modal}, the quantum Fisher information of $\R(V)$ equals $\operatorname{Tr}(\dot\gamma Y)$ for every finite-dimensional symplectic $V\subset\HW$ containing $h$, with $Y$ the solution of Eq. \eqref{eq:A7} in a canonical basis. Equation \eqref{eq:A7} is covariant under linear changes of basis. If $\tilde R=TR$, then $\tilde\gamma=T\gamma T^{T}$, $\tilde\Lambda=T\Lambda T^{T}$ and $\dot{\tilde\gamma}=T\dot\gamma T^{T}$, the solutions are related by $Y=T^{T}\tilde YT$, and $\operatorname{Tr}(\dot{\tilde\gamma}\tilde Y)=\operatorname{Tr}(\dot\gamma Y)$. The quantum Fisher information of $\R(\widetilde V)$ can therefore be computed as $\operatorname{Tr}(\dot{\tilde\gamma}\tilde Y)$ in the non-canonical basis $\{\tilde v_a\}$. On the open set of faithful and non-degenerate data, the solution $\tilde Y$ of the linear equation \eqref{eq:A7} depends continuously on $(\tilde\gamma,\tilde\Lambda,\dot{\tilde\gamma})$. Hence $|\FQ_{\R(\widetilde V)}(h)-\FQ_{\R(V)}(h)|<\epsilon$ for $\eta$ small enough. \qed

\subsection{Sharpness of the constants on test functions}
\label{app:testfunctions:sharpness}

We show that the quantities whose constants are discussed in Sec. \ref{subsec:testfunctions} are continuous functions of $h$ on $\HW\setminus\{0\}$. By Eq. \eqref{eq:A1}, $\FQ_{\M(W)}(h)=2\|\tanh(\pi K^{(2)})h\otimes h\|^{2}$ is a continuous function of $h$, since the filter is bounded, and so is $F_{\mathrm{hom}}(h)=2\|h\|^{2}\|Ah\|^{2}$. The quantities $\FQ_{\R(V_1)}(h)$ and $F_{\mathrm{het}}(h)$ are continuous functions of $\|h\|^{2}$ and $\bar u=\|Ah\|^{2}/\|h\|^{2}$ away from $h=0$. For a fixed partition into bands, Eq. \eqref{eq:C4} gives $\FQ_{\R(V^{\mathrm{p}}_N)}(h)=2\sum_{I,J}H_IH_J\,g(M_I/H_I,M_J/H_J)$, where $H_I=\|E_K(S_I)h\|^{2}$, $M_I=\|AE_K(S_I)h\|^{2}$, and only bands with $H_I>0$ contribute. The weights $H_I$ and moments $M_I$ are continuous in $h$, and $g$ is continuous on $[0,1]^{2}$ by Appendix \ref{app:homodyne:eightninths}. A band whose weight tends to zero appears in the terms with $I$ or $J$ equal to it, which contribute at most $4H_I\|h\|^{2}\to0$, since $0\le g\le1$. All the ratios considered in Sec. \ref{subsec:testfunctions} are therefore continuous on $\HW\setminus\{0\}$, and since $\mathcal{D}_W$ is dense in $\HW$, their infima and suprema over $\mathcal{D}_W\setminus\{0\}$ coincide with those over $\HW\setminus\{0\}$. \qed

\section{Subspaces with prescribed singular values}
\label{app:exactmodes}

The example of Sec. \ref{subsec:multioutput} requires modes with prescribed singular values. In this appendix we show that such modes can always be constructed inside $\HW$, and we give the computation behind the example. The idea of the construction is to mix two spectral components of $K$, one with values of $u$ below the prescribed value and one with values above it, in the right proportion.

\begin{lemma}
\label{lem:exactmodes}
Let $s_1,\dots,s_n\in(0,1)$ and $c_1,\dots,c_n>0$. There are a $2n$-dimensional subspace $V\subset\HW$, a $\mu$-orthonormal basis $\{e_j,f_j\}_{j=1}^{n}$ of $V$ with $A_Ve_j=s_jf_j$ and $A_Vf_j=-s_je_j$, and the vector $h=\sum_j\sqrt{c_j}\,e_j\in V$, whose weight on the $j$th mode is $c_j$.
\end{lemma}

\begin{proof}
By Appendix \ref{app:homodyne:projections}, which uses that the spectrum of $K$ is $\mathbb{R}$, we have $E_K(I\cup-I)\HW\neq\{0\}$ for every non-empty open interval $I\subset(0,\infty)$. The function $T(k)=\tanh^{2}(\pi k)$ is even, continuous and increasing on $(0,\infty)$, with range $(0,1)$. We choose $2n$ pairwise disjoint open intervals $I_j^{a},I_j^{b}\subset(0,\infty)$ with $\sup_{I_j^{a}}T<s_j^{2}<\inf_{I_j^{b}}T$, and unit vectors $e_j^{a}\in E_K(I_j^{a}\cup-I_j^{a})\HW$ and $e_j^{b}\in E_K(I_j^{b}\cup-I_j^{b})\HW$. Let $\bar u_j^{a}=\langle e_j^{a},T(K)e_j^{a}\rangle$ and $\bar u_j^{b}=\langle e_j^{b},T(K)e_j^{b}\rangle$, so that $\bar u_j^{a}<s_j^{2}<\bar u_j^{b}$. We put $e_j(\theta)=\cos\theta\,e_j^{a}+\sin\theta\,e_j^{b}$, which lies in $\HW$ because $\HW$ is a real subspace. Spectral subspaces of $K$ for disjoint sets are orthogonal and invariant under $T(K)$, so that $\|e_j(\theta)\|=1$ and
\begin{equation}
\langle e_j(\theta),T(K)e_j(\theta)\rangle=\cos^{2}\theta\,\bar u_j^{a}+\sin^{2}\theta\,\bar u_j^{b}.
\label{eq:E1}
\end{equation}
By continuity there is $\theta_j\in(0,\pi/2)$ at which Eq. \eqref{eq:E1} equals $s_j^{2}$. We set $e_j=e_j(\theta_j)$ and $f_j=Ae_j/s_j$. By Eq. \eqref{eq:polarizer}, $\|Ae_j\|^{2}=\langle e_j,T(K)e_j\rangle=s_j^{2}$, so that $f_j\in\HW$ is a unit vector. The pairs $\{e_j,f_j\}$ lie in mutually orthogonal spectral subspaces of $K$, and $\mu(e_j,f_j)=0$ by antisymmetry of $A$. Hence they form a $\mu$-orthonormal basis of $V=\operatorname{span}_{\mathbb{R}}\{e_j,f_j\}_{j=1}^{n}$. Since $V\subset\HW$, we have $A_V=P_VA|_V$, and $A_Ve_j=s_jf_j$. Moreover $Af_j=-T(K)e_j/s_j$ lies in the spectral subspace of the $j$th pair, so that its components along the other pairs vanish. Its component along $e_j$ is $-s_j$, and its component along $f_j$ is $\mu(f_j,Af_j)=0$, by antisymmetry of $A$. Therefore $A_Vf_j=-s_je_j$. Finally, $h=\sum_j\sqrt{c_j}\,e_j$ has projection $\sqrt{c_j}\,e_j$ onto the $j$th mode.
\end{proof}

When the $s_j$ are distinct, the weights $H_j$ of Theorem \ref{thm:jensen} are $H_j=c_j$. The example of Sec. \ref{subsec:multioutput} corresponds to $n=2$, $s_1=4/5$, $s_2=1/5$ and $c_1=c_2=1/2$.

\subsection{Computation of the two-mode example}
\label{app:exactmodes:example}

We give here the computation behind Eq. \eqref{eq:collectiveExample}. With $s_1=4/5$, $s_2=1/5$ and $c_1=c_2=1/2$, the canonical coordinates $q_j=e_j/\sqrt{2s_j}$ and $p_j=f_j/\sqrt{2s_j}$ of Appendix \ref{app:jensen:modal} satisfy $\sigma(q_j,p_k)=\delta_{jk}$ and $\sigma(q_j,q_k)=\sigma(p_j,p_k)=0$, and the vacuum covariance is diagonal, with $\mu(q_j,q_j)=\mu(p_j,p_j)=\nu_j=1/(2s_j)$, so that $\nu_1=5/8$ and $\nu_2=5/2$. The excitation reads $h=\sqrt{s_1}\,q_1+\sqrt{s_2}\,q_2$. For the fields of Eq. \eqref{eq:twofields} one finds $\sigma(h,g_1)=\sqrt{3s_1}$, $\sigma(h,g_2)=0$, $\mu(h,g_1)=1/(2\sqrt{s_1})$ and $\mu(h,g_2)=1/(2\sqrt{s_2})$. The outcome variances are $\mu(g_1,g_1)=4\nu_1=5/2$ and $\mu(g_2,g_2)=\nu_2=5/2$, and $\mu(g_1,g_2)=0$, so that the outcome covariance is $\Sigma=\tfrac52\mathds{1}$. Equation \eqref{eq:covderivative} then gives
\begin{equation}
\dot\Sigma=\sqrt3\begin{pmatrix}1&1\\1&0\end{pmatrix}.
\label{eq:Sigmadot}
\end{equation}
For centered Gaussian outcomes the classical Fisher information is $\tfrac12\operatorname{Tr}(\Sigma^{-1}\dot\Sigma\Sigma^{-1}\dot\Sigma)$ \cite{Monras2013}, which gives $\tfrac12\big(\tfrac25\big)^{2}\cdot3\cdot3=18/25$. For the field $\phi(g_1)$ alone, the Fisher information is $\tfrac12(\dot\Sigma_{11}/\Sigma_{11})^{2}=6/25$, and for $\phi(g_2)$ alone it vanishes, since $\dot\Sigma_{22}=0$. Finally, Eq. \eqref{eq:A9} with $H_1=H_2=1/2$, $s_1^{2}=16/25$ and $s_2^{2}=1/25$, together with $g(a,a)=2a/(1+a)$ and $g(16/25,1/25)=131/203$, gives $\FQ_{\R(V)}=16/41+131/203+1/26\approx1.074$.

\section{Proofs for Secs. \ref{subsec:mechanism} and Sec. \ref{subsec:hierarchies}}
\label{app:sufficiency}

In this appendix we prove Eq. \eqref{eq:sufficiency}, show that no finite-mode subalgebra of the wedge is invariant under the modular flow, and sketch the proof of Remark \ref{rem:generating}.

\subsection{Proof of Eq.~(\ref{eq:sufficiency})}
\label{app:sufficiency:proof}

We evaluate Eq. \eqref{eq:variational} at $\theta=0$, where $\omega_\theta=\omega$, and write $\dot\omega(x)=\partial_\theta\omega_\theta(x)|_{\theta=0}$. This is no restriction, since $u_\theta\in\N\subset\M$ and the transition probability is invariant under the inner automorphism $\operatorname{Ad}u_\theta$, so that neither $\FQ_{\N}$ nor $\FQ_{\M}$ depends on $\theta$. The idea is to show that, for every observable of $\M$, its conditional expectation onto $\N$ has the same signal and at most the same noise, so that it is at least as good in the sense of Eq. \eqref{eq:variational}.

Since $\Omega$ is cyclic and separating for $\M$, the state $\omega=\langle\Omega,\cdot\,\Omega\rangle$ is faithful and normal. By Takesaki's theorem \cite{Takesaki1972}, the invariance of $\N$ under the modular flow of $(\M,\Omega)$ implies the existence of a projection of norm one $E:\M\to\N$ with $\omega\circ E=\omega$. By Theorem~1 of Ref. \cite{Tomiyama1957}, $E$ is order preserving, satisfies $E(axb)=aE(x)b$ for $a,b\in\N$, and obeys the Schwarz inequality $E(x)^{*}E(x)\le E(x^{*}x)$. In particular $E$ maps self-adjoint elements to self-adjoint elements. Moreover, $E$ is normal. Indeed, if $(x_\alpha)$ is a bounded increasing net in $\M$ with supremum $x$, then $(E(x_\alpha))$ is increasing with a supremum $y\le E(x)$, and the normality of $\omega$ together with $\omega\circ E=\omega$ gives $\omega(E(x)-y)=\omega(x)-\lim_\alpha\omega(x_\alpha)=0$. Since $\omega$ is faithful, $y=E(x)$. Since $u_\theta\in\N$, the bimodule property gives
\begin{equation}
\omega_\theta(E(x))=\omega\big(E(u_\theta^{*}xu_\theta)\big)=\omega_\theta(x)
\label{eq:F1}
\end{equation}
for every $x\in\M$, hence $\dot\omega(E(x))=\dot\omega(x)$. For self-adjoint $x$, the Schwarz inequality and $\omega\circ E=\omega$ give
\begin{equation}
\begin{split}
\operatorname{Var}(E(x))&=\omega(E(x)^{2})-\omega(x)^{2}\\
&\le\omega(x^{2})-\omega(x)^{2}=\operatorname{Var}(x).
\end{split}
\label{eq:F2}
\end{equation}

The vector $\Omega$ is separating for $\N$ and cyclic for $\N$ on the subspace $[\N\Omega]$, which contains the vectors $u_\theta\Omega$. Equation \eqref{eq:variational} therefore applies to $\N$ in this representation as well as to $\M$. The inclusion $\N\subset\M$ gives $\FQ_{\N}\le\FQ_{\M}<\infty$, and Eq. \eqref{eq:variational} applied to $\N$ gives $\dot\omega(y)^{2}\le\FQ_{\N}\operatorname{Var}(y)$ for every self-adjoint $y\in\N$. Now let $x\in\M$ be self-adjoint with $\operatorname{Var}(x)>0$. If $\operatorname{Var}(E(x))=0$, the last inequality gives $\dot\omega(x)=\dot\omega(E(x))=0$, and $x$ does not contribute to the supremum in Eq. \eqref{eq:variational}. Otherwise, Eqs. \eqref{eq:F1} and \eqref{eq:F2} give
\begin{equation}
\frac{\dot\omega(x)^{2}}{\operatorname{Var}(x)}\le\frac{\dot\omega(E(x))^{2}}{\operatorname{Var}(E(x))}\le\FQ_{\N}.
\label{eq:F3}
\end{equation}
Taking the supremum over $x$ yields $\FQ_{\M}\le\FQ_{\N}$, and together with $\FQ_{\N}\le\FQ_{\M}$ this proves Eq. \eqref{eq:sufficiency}. \qed

A shorter argument is also available. By Eq. \eqref{eq:F1}, $\omega_\theta|_{\N}\circ E=\omega_\theta$ on $\M$ for every $\theta$. Since $E$ is a normal unital completely positive map, as shown above, the monotonicity of the transition probability \cite[Corollary~4]{Alberti1983} gives $P(\omega_\theta,\omega_{\theta'})\ge P(\omega_\theta|_{\N},\omega_{\theta'}|_{\N})$, while restriction gives the opposite inequality. The transition probabilities on $\M$ and on $\N$ therefore coincide for all $\theta,\theta'$, and Eq. \eqref{eq:QFIdef} yields Eq. \eqref{eq:sufficiency} directly.

\subsection{No finite-mode subalgebra is modular invariant}
\label{app:sufficiency:finite}

Suppose that $\R(V)$, with $V\subset\HW$ finite-dimensional and non-zero, is invariant under the modular flow of $(\M(W),\Omega)$. Since $\Delta^{it}\Omega=\Omega$ and $\Delta^{it}$ is the second quantization of $\Delta_1^{it}$, the unitary $\Delta^{it}$ preserves the closed subspace $[\R(V)\Omega]$ and commutes with the projection $P_1$ onto the one-particle subspace. The one-particle component of $[\R(V)\Omega]$ is $V+iV$. Indeed, $\R(V)\Omega$ lies in the Fock space over $V+iV$, and for $v\in V$ the vector $\frac{d}{dt}W(tv)\Omega|_{t=0}=iv$ belongs to $[\R(V)\Omega]$, so that $P_1[\R(V)\Omega]$ is a complex subspace of $V+iV$ containing $iV$, hence equal to $V+iV$. Therefore $V+iV$ is a non-zero finite-dimensional subspace invariant under the unitary group $\Delta_1^{it}=e^{-2\pi itK}$. The restriction of $K$ to this subspace is a self-adjoint operator on a finite-dimensional space, and it has an eigenvector, which is then an eigenvector of $K$. This contradicts the absence of point spectrum of $K$ established in Sec. \ref{subsec:local}. \qed

\subsection{Generating hierarchies}
\label{app:sufficiency:generating}

We sketch the proof of Remark \ref{rem:generating}. The sequence $\FQ_{\N_n}$ is non-decreasing and bounded by $\FQ_{\M}$ by monotonicity. To identify its limit, we apply Eq. \eqref{eq:variational} to each $\N_n$ in its representation on the subspace $[\N_n\Omega]$. This subspace contains the vectors $u_\theta\Omega$, the vector $\Omega$ is cyclic and separating for $\N_n$ there, and the transition probability of Eq. \eqref{eq:transitionprob} does not depend on the representation. Hence $\FQ_{\N_n}\ge\dot\omega(y)^{2}/\operatorname{Var}(y)$ for every self-adjoint $y\in\N_n$ with non-vanishing variance. By Kaplansky's density theorem \cite{BratteliRobinson1987}, every self-adjoint $x\in\M$ is a strong limit of a net of self-adjoint elements of the algebra $\bigcup_n\N_n$ with norm at most $\|x\|$. Since the Hilbert space on which $\M$ acts is separable here, the strong topology is metrizable on bounded sets, and the net can be replaced by a sequence $y_j$. Along such a sequence $\omega(y_j)\to\omega(x)$ and $\omega(y_j^{2})\to\omega(x^{2})$, because products of uniformly bounded strongly convergent sequences converge strongly, and $\dot\omega(y_j)=2\re\langle iG\Omega,y_j\Omega\rangle\to\dot\omega(x)$. The signal-to-noise ratio of $x$ is therefore a limit of signal-to-noise ratios of elements of the finite-mode subalgebras, so that $\lim_n\FQ_{\N_n}\ge\dot\omega(x)^{2}/\operatorname{Var}(x)$ for every such $x$, and the supremum over $x$ gives the claim. \qed

\bibliographystyle{unsrtnat}
\bibliography{localqfi}

\end{document}